\documentclass[journal]{IEEEtran}

\usepackage{cite}
\usepackage[pdftex]{graphicx}
\graphicspath{figures}
\DeclareGraphicsExtensions{.png}
\usepackage[cmex10]{amsmath}
\usepackage{amssymb}

\usepackage{algorithmic}
\usepackage{array}
\ifCLASSOPTIONcompsoc
  \usepackage[caption=false,font=normalsize,labelfont=sf,textfont=sf]{subfig}
\else
  \usepackage[caption=false,font=footnotesize]{subfig}
\fi
\usepackage{fixltx2e}
\usepackage{subfig}
\usepackage{dblfloatfix}

\ifCLASSOPTIONcaptionsoff
  \usepackage[nomarkers]{endfloat}
 \let\MYoriglatexcaption\caption
 \renewcommand{\caption}[2][\relax]{\MYoriglatexcaption[#2]{#2}}
\fi
\usepackage{url}

\begin{document}
%
\title{Ground Steering of BIOMASS Interferometric Data and its Application to Terrain Topography Retrieval}
%
%
%

\author{Naomi~Petrushevsky,
        Francesco~Salvaterra,
Francesco~Banda, Yue Huang,
Stefano~Tebaldini,~\IEEEmembership{Senior~Member,~IEEE},
        Laurent~Ferro-Famil,~\IEEEmembership{Member,~IEEE},
        Muriel Pinheiro, 
        Matheus Pinheiro Ferreira,
        and Claudio Maria Prati
\thanks{N. Petrushevsky, F. Salvaterra, S. Tebaldini and C.M. Prati are with the Department of Electronics, Information, and Bioengineering (DEIB), Politecnico di Milano, 20133 Milan, Italy (e-mail: naomi.petrushevsky@polimi.it).}
\thanks{F. Banda is with Aresys s.r.l., 20055 Vimodrone, Italy (e-mail: francesco.banda@arasys.it)}
\thanks{Y. Huang is with Météo-France, 31100 Toulouse, France (e-mail: yue.huang@meteo.fr)}
\thanks{L. Ferro-Famil is with the Electronics, Optronics and Signal Processing Department (DEOS), ISAE-SUPAERO, University of Toulouse, 31000 Toulouse, France, and with CESBIO, University of Toulouse, 31000 Toulouse, France (email: Laurent.FERRO-FAMIL@isae-supaero.fr)}
\thanks{M. Pinheiro is with ESA ESRIN, 00044 Frascati, Italy (e-mail: muriel.pinheiro@esa.int)}
\thanks{M. Pinheiro Ferreira is with Dept. of Forest Sciences, University of São Paulo (USP), Piracicaba-SP, Brazil (e-mail: mpferreira@usp.br)}
\thanks{Manuscript received XX; revised XX.}}

\markboth{Journal of \LaTeX\ Class Files,~Vol.~13, No.~9, September~2014}%
{Shell \MakeLowercase{\textit{et al.}}: Bare Demo of IEEEtran.cls for Journals}
%

\maketitle

\begin{abstract}
The scientific exploitation of BIOMASS data requires a reliable vertical reference. Ground steering (GS) establishes this reference by aligning the terrain response to zero height. Therefore, it is a prerequisite for a broad range of BIOMASS products, including above-ground biomass density, forest height, terrain topography, and other applications based on interferometric or tomographic observations.

This article presents and validates a GS approach using BIOMASS P-band tomographic data acquired over forested areas. The method accounts for the volumetric nature of the observed signal and references the data to the underlying terrain. Its performance is assessed through two complementary experiments. First, geocoded tomograms are compared with airborne LiDAR canopy height models, showing that the forest vertical structure is correctly focused and referenced to the ground. Second, the GS phases are exploited to retrieve digital terrain models over limited areas. In this case, residual ionospheric phase contributions are separated from the GS phase, and the resulting DTMs are compared with LiDAR reference data, providing an absolute validation of the terrain reference.

The BIOMASS-derived DTMs achieve standard deviations up to 5.5~m with respect to LiDAR, well below the nominal BIOMASS vertical resolution of approximately 25~m. This result demonstrates the ability of the proposed approach to localize the terrain response with subresolution accuracy. The results confirm that the P-band signal retains sensitivity to the ground beneath the forest canopy. They support the use of GS for BIOMASS forest products and establish a basis for future large-scale DTM retrieval, which will require robust compensation of residual ionospheric effects.
\end{abstract}

\begin{IEEEkeywords}
SAR, BIOMASS, ground steering, DTM, tomography.
\end{IEEEkeywords}

\bstctlcite{bstcontrol} %

\IEEEpeerreviewmaketitle

\section{Introduction}

\IEEEPARstart{B}{IOMASS} is an ESA Earth Explorer mission carrying the first fully polarimetric P-band synthetic aperture radar (SAR) in space. Following its launch in April 2025, the satellite was placed in a Sun-synchronous orbit at an altitude of approximately 666~km, enabling interferometric and tomographic observations \cite{Scipal2026BIOMASS:Mission}. Operating at a center frequency of 435~MHz, the P-band radar signal can penetrate forest canopies and interact with large branches and trunks. Therefore, BIOMASS retains sensitivity to forest structure in dense, high-biomass environments, where shorter wavelength SAR measurements are more strongly affected by leaves and small canopy components.

The primary objective of the mission is to provide information on forest above-ground biomass density (AGBD), forest height, and their evolution over time, thereby improving estimates of global carbon stocks \cite{Quegan2019TheSpace}. At the time of writing, BIOMASS is in its tomographic phase, during which it observes each location seven times at three-day intervals from slightly different observation geometries. This angular diversity supports vertical spectral decomposition, allowing the vertical distribution of scattering to be mapped \cite{Reigber2000FirstData}.

Ground steering (GS) phase-references the ground response to zero height, establishing the common vertical reference required to retrieve forest and terrain information from the complete data stack. In practice, the GS phase contains the elevation difference between the terrain and a reference surface, usually described by a digital elevation model (DEM) together with atmospheric propagation effects. Compensating this phase aligns the stack to the terrain and enables its interpretation in terms of height above ground. GS is therefore required by a broad range of BIOMASS products based on interferometric or tomographic observations \cite{Quegan2019TheSpace,Cazcarra-Bes2017MonitoringTomography,Alonso-Gonzalez2026PolarimetricModel,Zeng2024SeparationInversion}.

Several solutions to the GS problem have been proposed in the literature. The sum of Kronecker products (SKP) method decomposes the multi-baseline polarimetric covariance matrix to identify the dominant scattering components without relying on a parametric model \cite{Tebaldini2009AlgebraicData}. Alternatively, the random volume over ground (RVoG) approach fits a parametric model of the complex coherence to estimate the ground phase \cite{Cloude2003Three-stageInterferometry}. However, the performance of GS algorithms has not yet been systematically assessed using BIOMASS data over forested areas.

This work proposes a two-step GS approach tailored to BIOMASS observations. A small-baseline phase-linking (PL) step first references the stack to a stable phase-center surface. Terrain-locking (TL) then estimates the phase-center-to-terrain separation and brings the terrain response to zero height.

The GS phase can also be exploited to retrieve terrain topography. In forested areas, reference DEMs derived from X-band observations, such as the TanDEM-X DEM, generally represent a scattering phase center near the upper canopy rather than the terrain \cite{Rizzoli2017GenerationModel}. After atmospheric compensation, the GS phase contains the elevation difference between this canopy-referenced surface and the terrain, enabling the generation of an updated DTM.

In this work, DTM estimation serves two purposes: it provides an absolute validation of the GS phases and demonstrates the potential of BIOMASS for terrain retrieval beneath forest canopies. Because DTM retrieval requires the atmospheric phase to be separated from the terrain contribution, the analysis is restricted to small areas, where the residual ionospheric phase can be estimated reliably \cite{Rogers2014ImpactsSAR}. Extending this processing to large-scale DTM retrieval is left for future work. For other applications, such as forest height and AGBD retrieval, the atmospheric and terrain phase terms do not need to be separated explicitly. Their combined contribution can be removed directly during GS, allowing the proposed method to be applied as is.

The remainder of this paper is organized as follows. Section~\ref{sec:data_model} presents the theoretical model of the SAR observations. Section~\ref{sec_GS} describes the GS algorithm, while Section~\ref{sec:DTM} presents the processing required for DTM retrieval over limited areas. Section~\ref{sec:results} presents the experimental results, including validation against LiDAR data provided by the GEO-TREES initiative and the AfriSAR 2016 campaign. Finally, Section~\ref{sec:conclusions} concludes the paper.

\section{Data model}\label{sec:data_model}

Consider a SAR sensor acquiring the same scene repeatedly from slightly different incidence angles. The images are assumed to be focused and coregistered to a common reference acquisition. Phase calibration removes the modeled phase associated with the distance between the satellite and a reference surface, typically represented by a known DEM.

\begin{figure}[!t]
\centering
\includegraphics[width=3.5in]{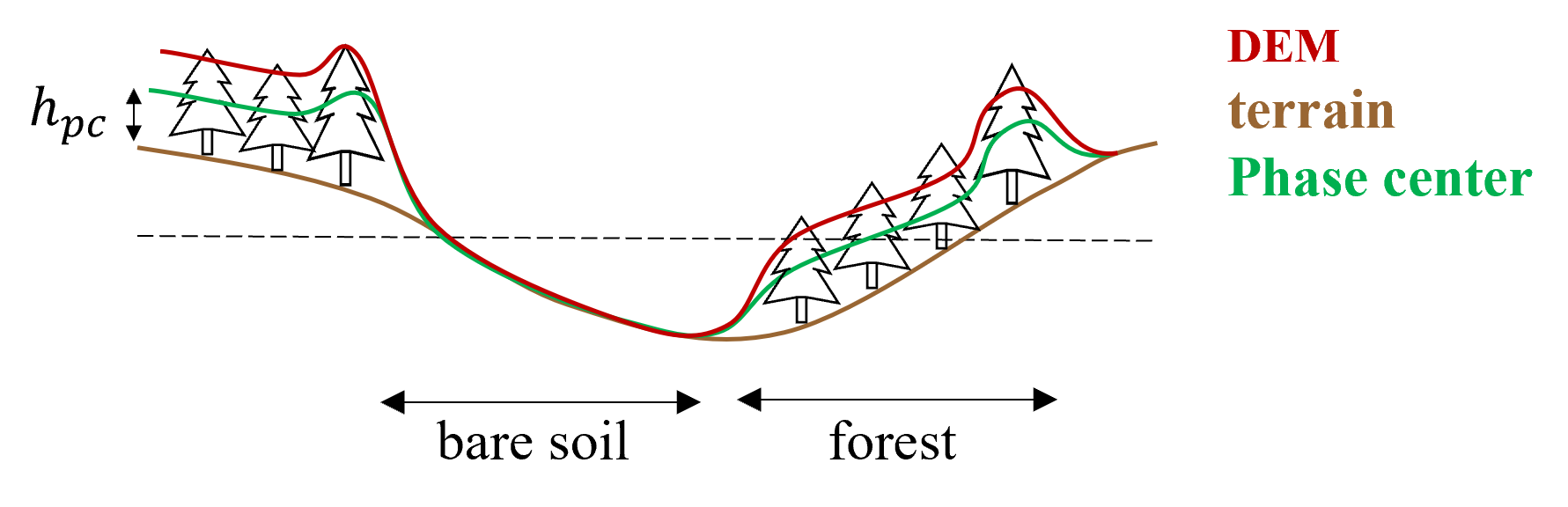}
\caption{Illustration of the reference DEM, terrain, and equivalent phase-center surfaces.}
\label{fig_model1}
\end{figure}

Major ionospheric effects are assumed to be mitigated during calibration. The BIOMASS Processing System (BPS) addresses these effects at two levels: each image is first corrected using the Faraday rotation principle \cite{JunSuKim2015CorrectingScintillation}, and residual effects are then estimated at the stack level through a multi-squint approach \cite{Tebaldini2026MultilayerBIOMASS}. The reference geometry is illustrated in Fig.~\ref{fig_model1}.

The incidence-angle variation \(\Delta\theta\) determines the vertical-wavenumber separation sampled by an interferometric pair:
\begin{equation}
\Delta k_z \approx \frac{4\pi\Delta\theta}{\lambda \sin\left(\theta\right)},
\end{equation}
where \(\lambda\) is the radar wavelength and \(\theta\) is the incidence angle of the reference acquisition.

For a forested scene, the complex coherence can be modeled by assuming a vertical distribution of scatterers above the terrain:
\begin{equation}\label{eq:coh}
    \gamma =
    \frac{\int_{0}^{H} p(z)\exp\left(i\Delta k_z z\right)\,dz}
    {\int_{0}^{H} p(z)\,dz}
    \exp\left[i\left(\Delta k_z h_t+a\right)\right],
\end{equation}
where \(p(z)\) is the vertical scattering power distribution, \(H\) is the height of the scattering volume, and \(a\) is the differential atmospheric phase. The variable \(z\) denotes the height above the terrain, while
\begin{equation}
h_t = z_t-z_{\mathrm{DEM}}
\end{equation}
is the signed height difference between the terrain and reference DEM. The term \(\Delta k_z h_t\) therefore represents the residual geometric phase after calibration.

The interferometric phase, defined as \(\varphi=\angle(\gamma)\), can be expressed as
\begin{equation}\label{eq:ph_center_general}
\varphi = \Delta k_z\left(h^*_{pc}(\Delta k_z)+h_t\right)+a,
\end{equation}
where \(\varphi\) is measured modulo \(2\pi\), and \(h^*_{pc}(\Delta k_z)\) is the equivalent phase-center height above the terrain \cite{Tebaldini2016PhaseLocalization}. Since this quantity depends on the integral in Eq.~\eqref{eq:coh}, it generally varies with the vertical wavenumber. Consequently, the interferometric phases measured by three observations do not satisfy the closure condition around a baseline triangle.

For sufficiently small baselines, the interferometric phase loses sensitivity to the detailed vertical structure of \(p(z)\). The scattering volume can then be represented by an equivalent surface located at the phase-center height \(h_{pc}\), yielding an approximately linear relation with the vertical wavenumber \cite{DeZan2015PhaseInterferometry}:
\begin{equation}\label{eq:ph_center_small}
\varphi = \Delta k_z\left(h_{pc}+h_t\right)+a,
\end{equation}
where \(h_{pc}\) is the mean height of the vertical scattering power distribution \(p(z)\) and can be regarded as independent of \(\Delta k_z\) within the small-baseline regime.

The preceding model describes the phase behavior of the interferometric coherence. Its magnitude is also affected by the acquisition geometry: as the vertical-wavenumber separation increases, spectral overlap decreases, and geometric decorrelation reduces the available coherence \cite{Gatelli1994TheInterferometry}:
\begin{equation}\label{eq:gamma_g}
\gamma_g = \max\left(1-\frac{|\Delta k_z|}{\Delta k_z^{crit}},0\right),
\end{equation}
where the critical vertical wavenumber depends on the system parameters and local terrain slope \(\alpha\):
\begin{equation}
\Delta k_z^{crit} =
\frac{4\pi B }{c}\frac{\tan\left(\theta-\alpha\right)}{
\sin\left(\theta\right)}.
\end{equation}
Here, \(B\) is the SAR signal frequency bandwidth and \(c\) is the speed of light. Complete geometric decorrelation occurs when the magnitude of the vertical-wavenumber separation reaches the critical value.

For a stack of multiple acquisitions, the nominal tomographic vertical resolution is
\begin{equation}\label{eq_tomo_res}
\rho_z = \frac{2\pi}{\Delta k_z^{max}-\Delta k_z^{min}},
\end{equation}
where \(\Delta k_z^{max}\) and \(\Delta k_z^{min}\) are the maximum and minimum vertical wavenumbers available in the stack. For BIOMASS, the nominal design vertical resolution is approximately 25~m. GS and DTM estimation therefore require high-resolution techniques to localize vertical features more accurately than the nominal tomographic resolution.

\section{Ground-steering}\label{sec_GS}

To jointly exploit \(N\) acquisitions in applications requiring a common vertical reference, the stack should be steered to the terrain. This operation is required for retrieving BIOMASS products, such as AGBD and forest height, as well as for secondary applications, including DTM estimation. The terrain provides a natural zero-height datum for the vertical interpretation of the scene. 

The desired ground-steering phase for image $n$ relative to the reference image is defined as
\begin{equation}\label{eq:gs}
\varphi^{n}_{gs} = \Delta k_z^n h_t + a^n.
\end{equation}
Here, \(\Delta k_z^n\) is the vertical wavenumber relative to the reference image, while \(a^n\) denotes the corresponding differential atmospheric phase.

Applying the estimated phase correction to each image removes the combined terrain and atmospheric phase contribution, bringing the terrain response to a common zero-height reference. The resulting stack can then be consistently interpreted through tomographic and polarimetric processing.

\begin{figure}[!t]
\centering
\includegraphics[width=2.5in]{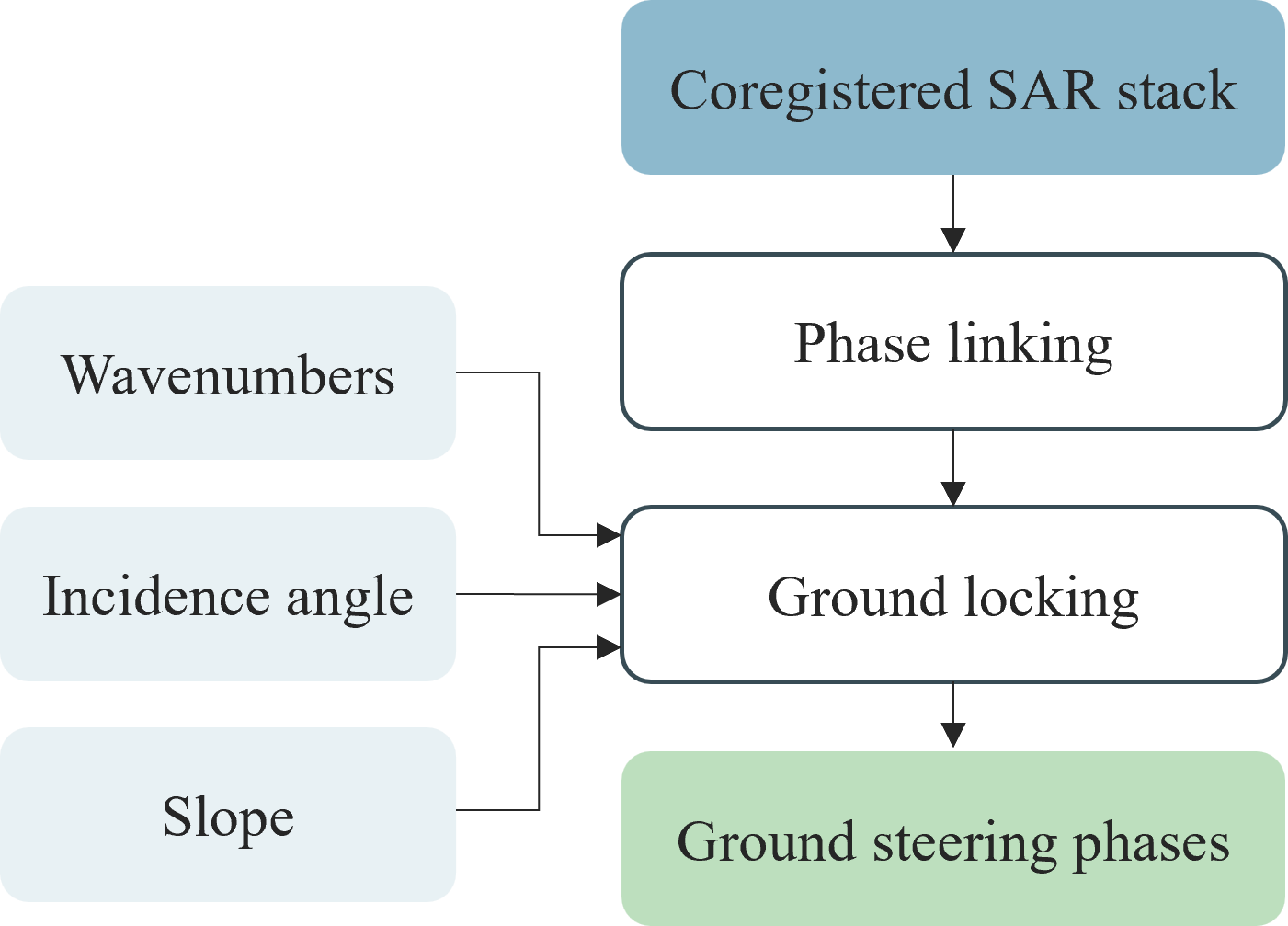}
\caption{Block diagram of the proposed ground-steering procedure.}
\label{fig_ground_steering}
\end{figure}

The sum of Kronecker products (SKP), first introduced in \cite{Tebaldini2009AlgebraicData}, is a well-established ground-steering method. It performs a joint geometric and polarimetric decomposition of the observed data to separate the dominant ground and volume scattering contributions, thereby estimating the phases in Eq.~\eqref{eq:gs}. However, experiments with BIOMASS data over forested scenes revealed suboptimal performance, as discussed in Section~\ref{sec:results}.

Ground-phase retrieval is therefore performed through the two-step approach illustrated in Fig.~\ref{fig_ground_steering}. The following subsections describe the phase-linking and terrain-locking steps. 

\subsection{Phase-linking}\label{sec_PL}

Phase-linking (PL) is a non-parametric method for recovering a phase-triangular representation of a SAR stack \cite{Guarnieri2008OnApplications}. In its conventional formulation, PL exploits the information contained in the coherence matrix to estimate \(N-1\) phases with respect to a common reference acquisition. This compressed representation separates the phase component that satisfies the triangularity condition from random phase fluctuations, improving robustness to noise and decorrelation \cite{Ferretti2011ASqueeSAR,Dong2018MappingChina}.

\begin{figure}[!t]
\centering
\subfloat[]{\includegraphics[width=3.51in]{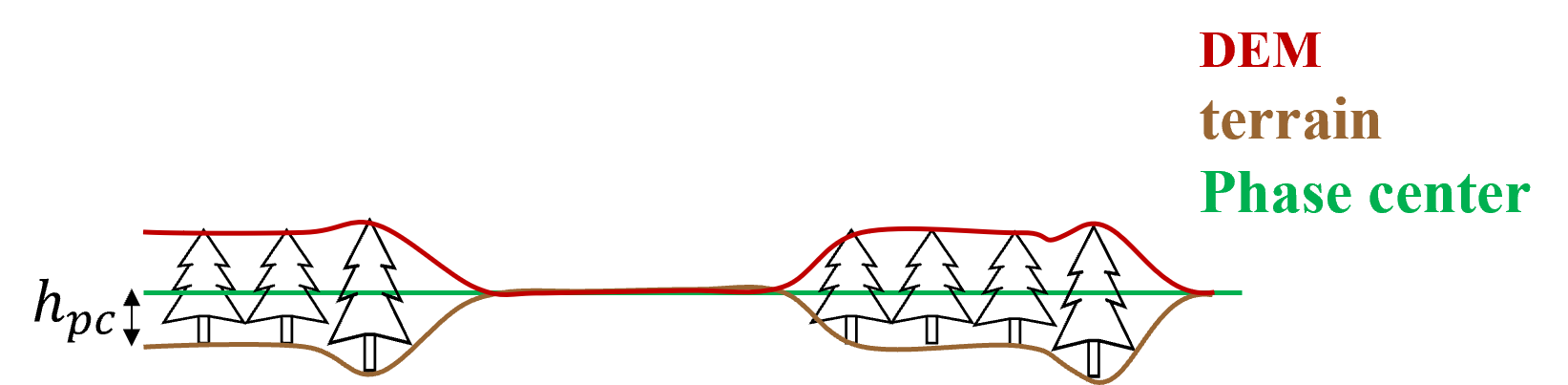}%
\label{fig_model_pl}}
\\
\subfloat[]{\includegraphics[width=3.51in]{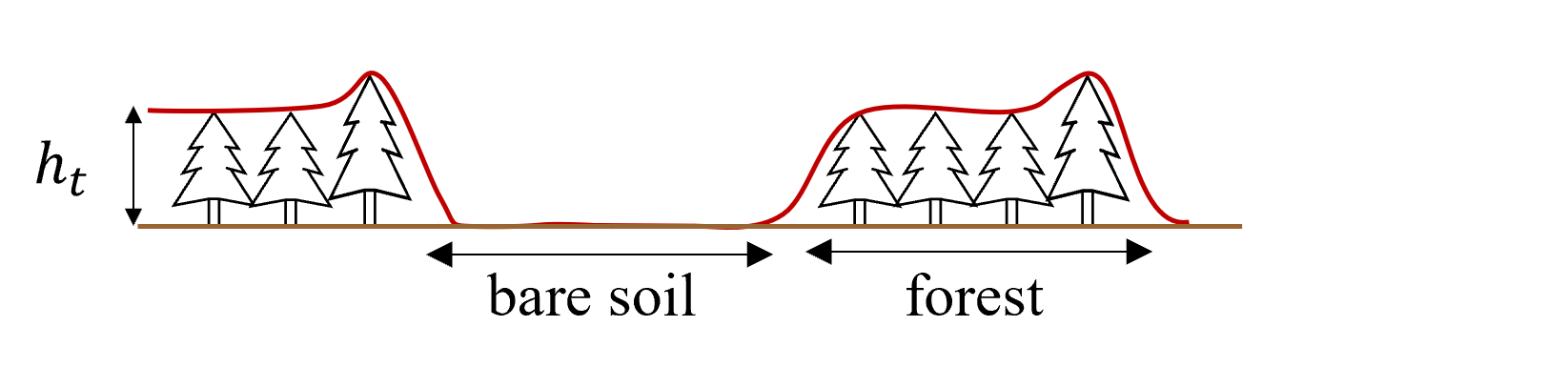}%
\label{fig_model_gl}}
\caption{Illustration of the vertical reference system: (a) after phase-linking and (b) after terrain-locking.}
\label{fig_model}
\end{figure}

The application of PL to P-band data requires particular care. In the presence of volume penetration, the non-triangular component is not solely caused by noise. As described by ~\eqref{eq:ph_center_general}, the interferometric phase depends on both the vertical wavenumber and the vertical distribution of scatterers. Different baselines can therefore observe different equivalent phase centers. These variations are deterministic and cannot be treated as random perturbations. Applying conventional PL to all available baselines can consequently bias the linked phases and introduce distortions in subsequent tomographic processing.

For this reason, the proposed implementation only uses interferograms with small vertical-wavenumber differences. Under the small-baseline approximation in Eq.~\eqref{eq:ph_center_small}, the detailed vertical structure of the scattering volume is no longer resolved, and the scene behaves as an equivalent surface at \(h_{pc}\), corresponding to the mean height of \(p(z)\). The selected coherences belong to the first off-diagonal of the coherence matrix, corresponding to consecutive acquisitions. Their vertical-wavenumber separations are smaller than \(0.05~\mathrm{rad/m}\) by design.

The consecutive coherences are accumulated to obtain \(N-1\) PL phases:
\begin{equation}\label{eq:pl_opt}
\widetilde{\varphi}_{PL}^{n} =
\angle\left(
\prod_{m=1}^{n-1}
\gamma^{m,m+1}
\right),
\qquad n=2,\ldots,N,
\end{equation}
with \(\widetilde{\varphi}_{PL}^{1}=0\). For consistency with the notation used throughout this paper, the PL phase of the reference acquisition is subtracted from all linked phases. 

The PL phases are estimated using the HH channel. Compared with the cross-polarization channels, HH generally provides higher coherence and a stronger ground-scattering contribution \cite{Papathanassiou2001Single-baselineInterferometry,Huang2011PolarimetricP-Band, Bou2025TropicalModels}. These properties improve the stability of the linked phases and support the subsequent terrain-locking step. Once estimated, the final GS phases can be applied to all polarimetric channels.

\begin{figure}[!t]
\centering
\subfloat[]{\includegraphics[width=1.65in]{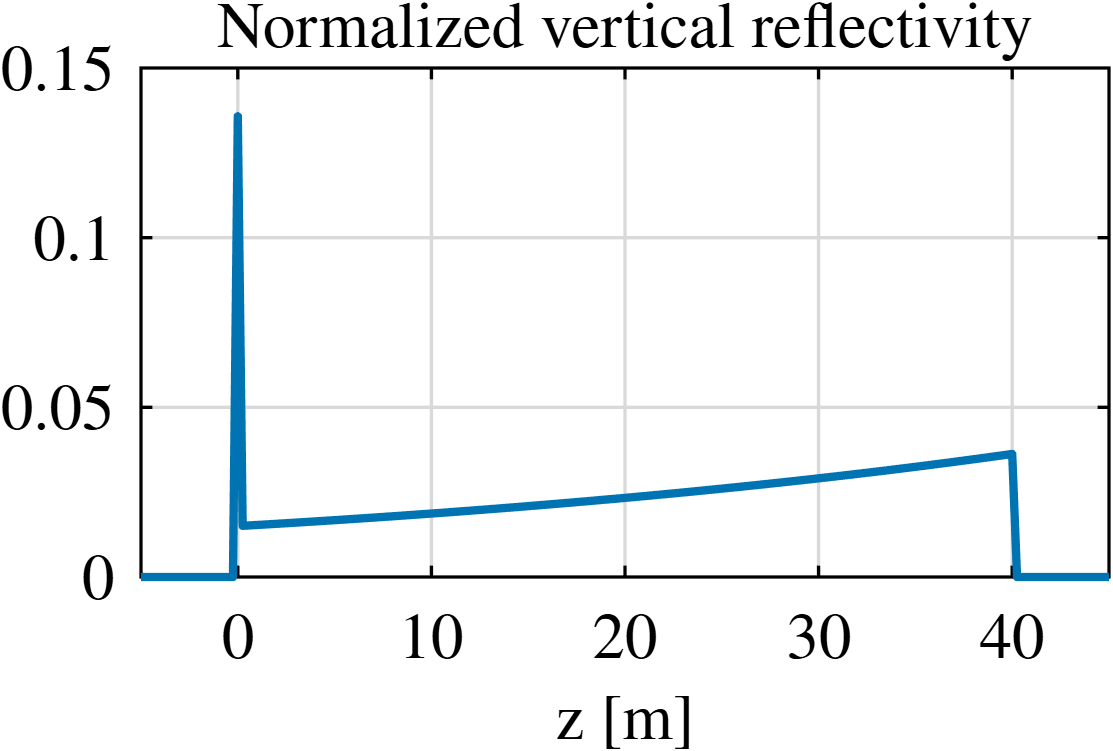}%
\label{fig_sim_vertical}}\hfill
\subfloat[]{\includegraphics[width=1.7in]{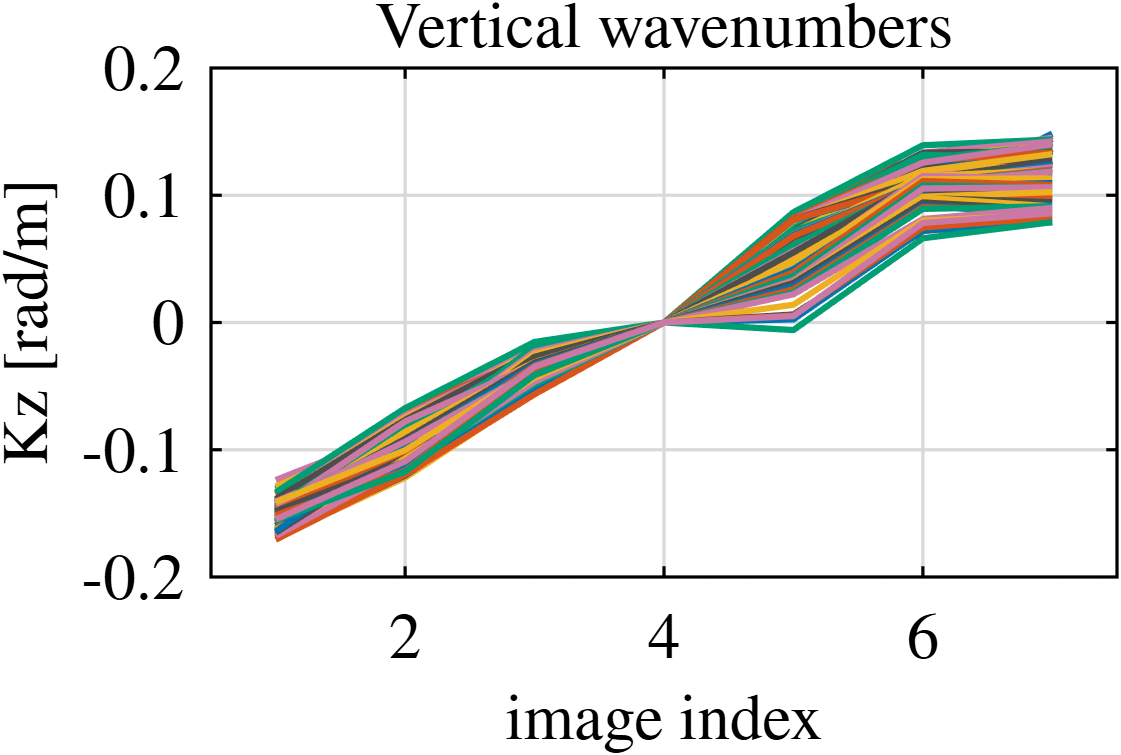}%
\label{fig_sim_kz}}\\
\subfloat[]{\includegraphics[width=1.7in]{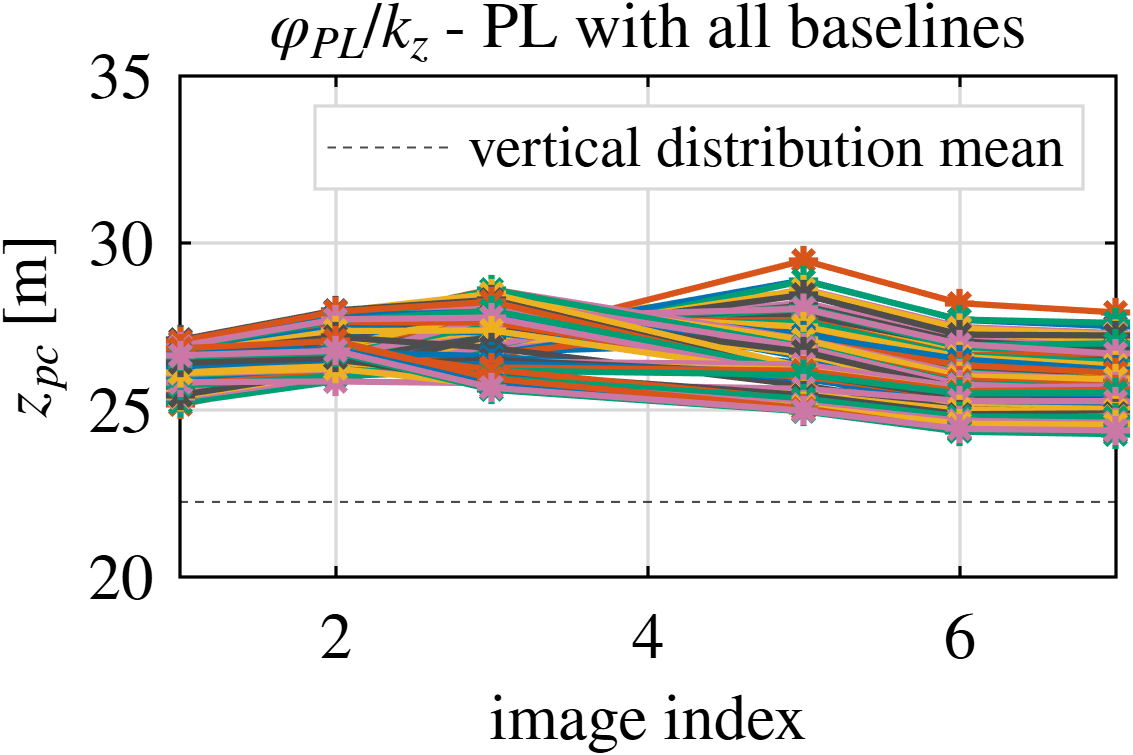}%
\label{fig_sim_all}}\hfill
\subfloat[]{\includegraphics[width=1.7in]{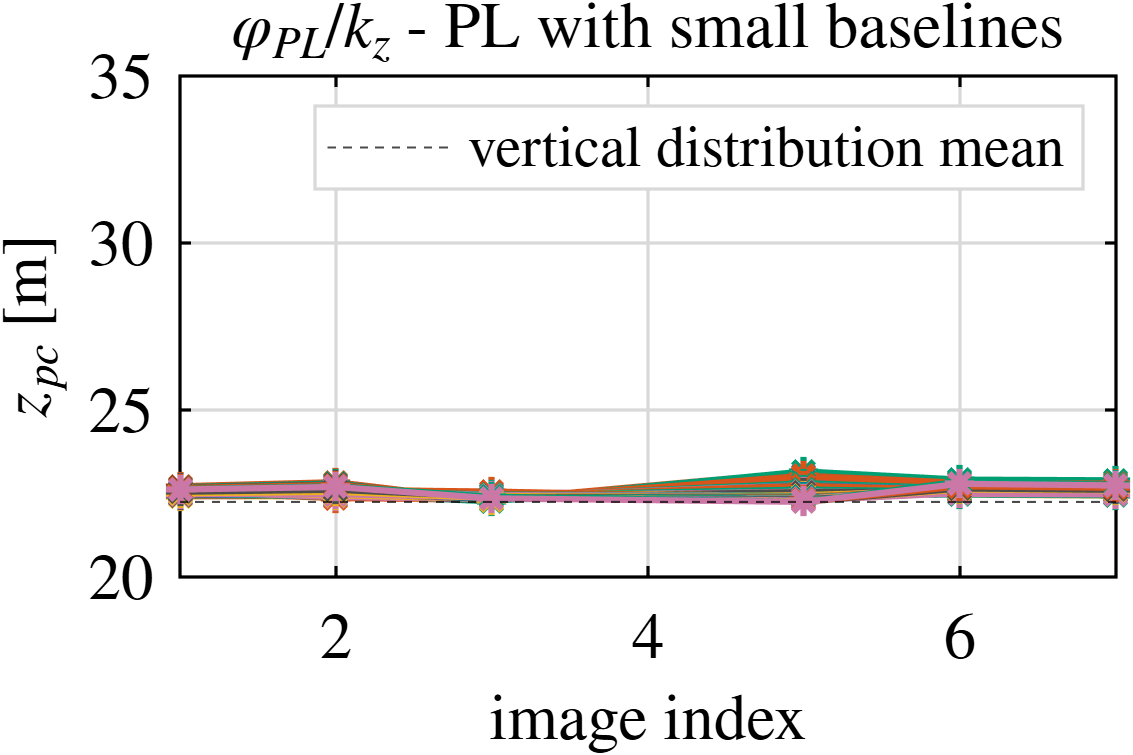}%
\label{fig_sim_small}}
\caption{Phase-linking simulation results. (a) Simulated vertical distribution of scatterers. (b) Vertical wavenumbers. Equivalent phase-center height obtained using PL phases estimated from (c) all baselines and (d) consecutive acquisitions only.}
\label{fig_sim}
\end{figure}

The importance of restricting PL to small baselines is illustrated by the simulation in Fig.~\ref{fig_sim}. A coherence matrix of size \(N\times N\), with \(N = 7\), was simulated using the vertical distribution of scatterers shown in Fig.~\ref{fig_sim_vertical}. One hundred realizations were generated by varying the vertical wavenumbers around their nominal values, as shown in Fig.~\ref{fig_sim_kz}.

PL was first applied using all available baselines. For each non-reference acquisition, the linked phase was divided by the corresponding vertical wavenumber to obtain the equivalent phase-center height. The result, shown in Fig.~\ref{fig_sim_all}, exhibits substantial variations rather than a stable vertical reference. Such variations can distort tomographic products since the acquisitions are not referenced to a unique height.

The simulation was then repeated using only coherences between consecutive acquisitions. The resulting phase-center heights, shown in Fig.~\ref{fig_sim_small}, remain close to the mean height of the vertical scattering distribution, as expected from the small-baseline approximation. Restricting PL to consecutive interferograms therefore preserves a stable and physically meaningful vertical reference.

The PL phase of acquisition \(n\), relative to the reference image, can be expressed as
\begin{equation}\label{eq_PL}
\widetilde{\varphi}_{PL}^{n} =
\Delta k_z^n\left(h_t+h_{pc}\right)
+ a^n + \epsilon_{PL}^{n},
\end{equation}
where \(\Delta k_z^n h_t\) accounts for the elevation difference between the terrain and the reference DEM, while \(\Delta k_z^n h_{pc}\) represents the equivalent phase-center contribution. The residual term \(\epsilon_{PL}^{n}\) includes noise, decorrelation, and departures from the small-baseline approximation.

PL constitutes the first step of the proposed GS procedure. Its correction removes the differential phase terms contained in the linked observations, including the atmosphere-induced contribution, and references the stack to the phase-center surface. At this stage, the data are not yet aligned to the terrain. This intermediate reference system is illustrated in Fig.~\ref{fig_model_pl}. The terrain-locking step then estimates the phase-center-to-terrain separation required to bring the ground response to zero height.

\subsection{Terrain-locking}\label{sec:TL}

Phase-linking references the stack to an equivalent phase-center surface. Terrain-locking (TL) then shifts the phase reference from this surface to the terrain, which requires estimating the phase-center height above the terrain, \(h_{pc}\). For this purpose, we adopt the approach proposed in \cite{Bou2025TropicalModels,Salvaterra2026TomographicBIOMASS}, which exploits a low-rank parametric model to separate the ground and volume contributions and enhance the effective tomographic resolution.

In the PL step, the scattering volume is represented by a single equivalent surface at \(h_{pc}\). By contrast, TL explicitly accounts for the volumetric nature of the signal, thereby enabling the use of interferograms spanning a broader range of vertical wavenumbers. However, strong positive terrain slopes can lead to complete geometric decorrelation, i.e., \(\gamma_g^i=0\). At each pixel, the valid interferograms are therefore defined as \(\Omega=\{i:\gamma_g^i>0\}\), where \(i\) indexes the interferometric combination.

A minimum requirement for reliable terrain-locking is the availability of at least \(K = 2\) coherence off-diagonals with sufficient coherence magnitude. For each off-diagonal \(k\), the mean coherence magnitude is computed over the corresponding interferometric pairs:
\begin{equation}\label{eq_quality}
\begin{aligned}
\overline{\gamma}^{k}(r,x)
&=
\frac{1}{N-k}
\sum_{j=1}^{N-k}
\left|\gamma^{j,j+k}(r,x)\right|,\\
V(r,x)
&=
\sum_{k=1}^{N-1}
\mathbb{I}\left[
\overline{\gamma}^{k}(r,x)>\gamma_t
\right],
\end{aligned}
\end{equation}
where \(\mathbb{I}[\cdot]\) is the indicator function and \(\gamma_t = 0.3\) is the coherence threshold. A pixel is retained for terrain-locking when \(V(r,x)\geq K\).

The vertical scattering distribution is represented by two equivalent Dirac delta functions: one associated with the ground and one with the volume contribution. Let \(\widetilde{\gamma}^{i}\) denote the coherence of interferogram \(i\) after PL. Since the data are referenced to the phase-center surface, the ground component is located at \(-h_{pc}\), while the equivalent volume component is located at \(h_v-h_{pc}\). The theoretical coherence is therefore
\begin{equation}\label{eq:gamma_th}
\begin{aligned}
\gamma_{\mathrm{th}}^{i}\left(h_{pc},h_v,L\right)
&=
\gamma_g^{i}\Bigl[
Le^{-i\Delta k_z^{i}h_{pc}} \\
&\qquad+
\left(1-L\right)
e^{i\Delta k_z^{i}\left(h_v-h_{pc}\right)}
\Bigr].
\end{aligned}
\end{equation}
Here, \(L\in[0,1]\) is the normalized ground contribution. The corresponding conventional ground-to-volume ratio is \(L/(1-L)\). Noise decorrelation is not considered here since only pairs with significant spectral overlap are selected by \eqref{eq_quality}. The parameter \(h_v\) is not interpreted as the physical canopy height; instead, it provides a compact representation of the complete vertical scattering distribution.

The phase-center and equivalent-volume heights are estimated by fitting the model in Eq.~\eqref{eq:gamma_th} to the measured coherences. For a given pair \((h_{pc},h_v)\) and normalized ground contribution \(L\), the fitting error is evaluated through
\begin{equation}\label{eq:deltas}
\widetilde{\epsilon}_{TL}\left(h_{pc},h_v,L\right)
=
\frac{1}{|\Omega|}
\sum_{i\in\Omega}
\left|
\widetilde{\gamma}^{i} -
\gamma_{\mathrm{th}}^{i}\left(h_{pc},h_v,L\right)
\right|,
\end{equation}
where \(|\Omega|\) is the number of valid interferograms.

The normalized ground contribution \(L\) does not need to be included as an additional dimension of the exhaustive search. For each candidate height pair \((h_{pc},h_v)\), the model is linear with respect to \(L\), allowing its optimal value to be obtained directly through least-squares minimization:
\begin{equation}\label{eq:L}
\hat{L}\left(h_{pc},h_v\right)
=
\operatorname*{arg\,min}_{0\leq L\leq 1}
\sum_{i\in\Omega}
\left|
\widetilde{\gamma}^{i} -
\gamma_{\mathrm{th}}^{i}\left(h_{pc},h_v,L\right)
\right|^2.
\end{equation}

An \(L_1\) cost function is used in Eq.~\eqref{eq:deltas} to reduce the influence of outliers caused by noise, residual decorrelation, and unmodeled acquisition effects. The search is performed over the candidate height pairs \((h_{pc},h_v)\). At each pair, \(\hat{L}(h_{pc},h_v)\) is first estimated using Eq.~\eqref{eq:L}, after which the corresponding cost in Eq.~\eqref{eq:deltas} is evaluated. The pair with the minimum cost defines \(\hat{h}_{pc}\) and \(\hat{h}_v\).

The complete set of \(N-1\) GS phases is then obtained as
\begin{equation}\label{eq_phi_gs}
\widetilde{\varphi}_{gs}^{n}
=
\widetilde{\varphi}_{PL}^{n}
-
\Delta k_z^{n}\hat{h}_{pc}.
\end{equation}
Applying these phases references the stack to the terrain surface, as illustrated in Fig.~\ref{fig_model_gl}.

\section{Small-scale DTM estimation}\label{sec:DTM}

\begin{figure}[!t]
\centering
\includegraphics[width=2.5in]{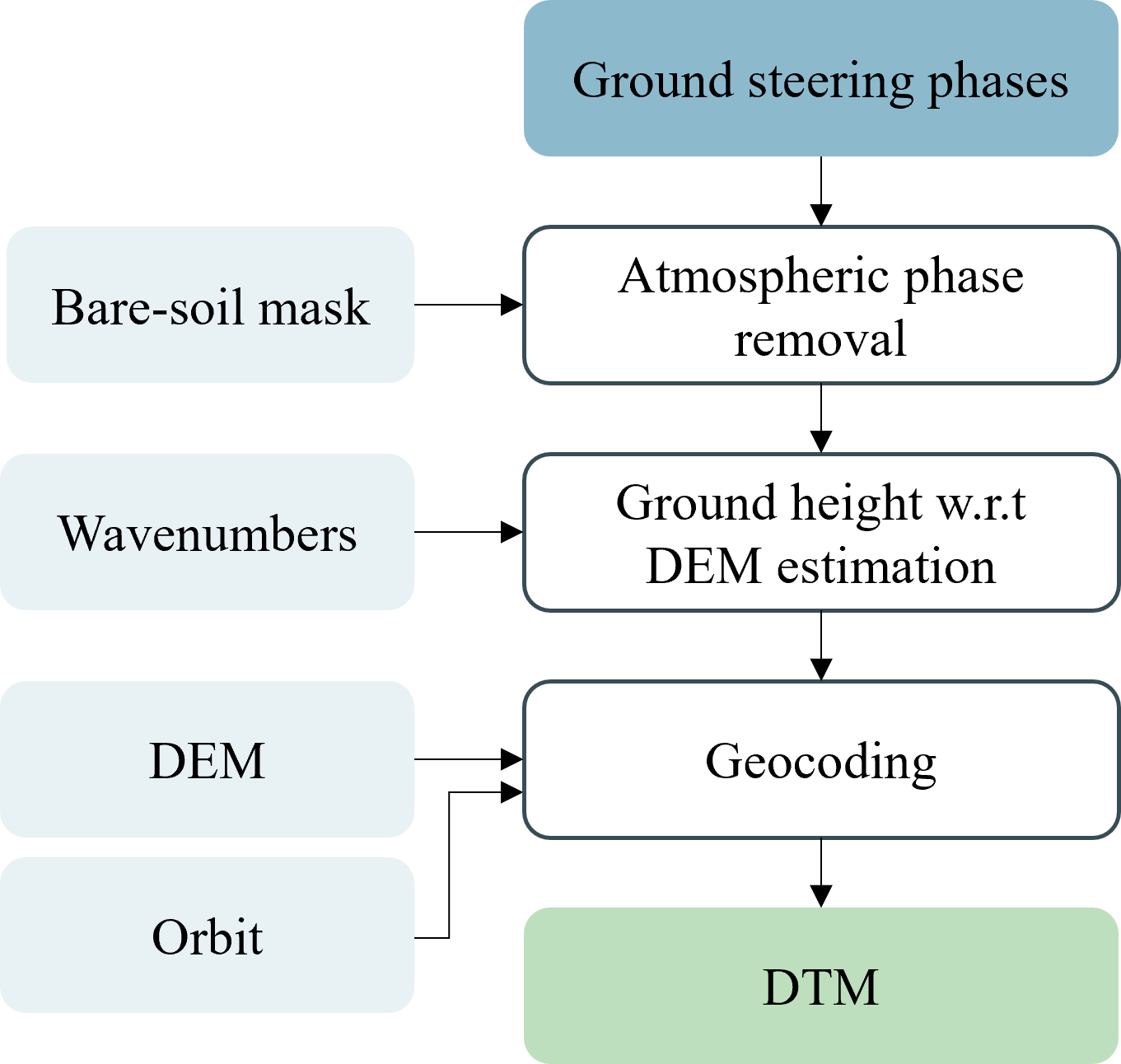}
\caption{Block diagram of the small-scale DTM estimation procedure.}
\label{fig_dtm_algo}
\end{figure}

This section exploits the GS phases to estimate \(h_t\), namely the elevation difference between the reference DEM and the terrain. Once retrieved, this quantity is added to the reference DEM to obtain the terrain elevation. The overall processing scheme is illustrated in Fig.~\ref{fig_dtm_algo}.

The GS phase in Eq.~\eqref{eq:gs} contains the desired height difference, together with the atmospheric phase term \(a^n\). Atmospheric compensation is therefore the first step of DTM estimation. Bare-soil areas provide samples of this term because the terrain and reference DEM are assumed to coincide there, so that \(h_t=0\). The GS phases over bare soil can consequently be expressed as
\begin{equation}
\widetilde{\varphi}_{gs}^{n}(x_{bs},r_{bs})
\simeq
a^{n}(x_{bs},r_{bs}),
\end{equation}
where \(x_{bs}\) and \(r_{bs}\) denote the azimuth and range coordinates of bare-soil pixels, respectively. Bare-soil areas are identified using an external land-cover map derived from Sentinel-2 optical imagery \cite{Karra2021GlobalLearning}. Additional masking based on SAR coherence and intensity is applied to remove false detections.

\begin{table*}[!b]
\caption{Summary of the test areas and BIOMASS acquisitions.}
\label{tab:study_areas}
\centering
\begin{tabular}{lcccccc}
\hline
Study area & Latitude & Longitude & Area (km$^2$) & Acquisition period & Acquisition direction & Vertical resolution [m] \\
\hline
Lopè (Gabon) & -0.2$^\circ$ & 11.6$^\circ$ & 55 & Jan. 2026 & Ascending & 29.2\\
Luki (DRC) & -5.6$^\circ$ & 13.0$^\circ$ & 4 & Jan. 2026 & Descending & 30.6 \\
Nova Xavantina (Brazil) & -14.8$^\circ$ & -52.2$^\circ$ & 10 & Mar.--Apr. 2026 & Ascending & 27.3 \\
Caetetus (Brazil) & -22.4$^\circ$ & -49.7$^\circ$ & 20 & Feb. 2026 & Descending & 23.7\\
Peruaçu (Brazil) & -15.1$^\circ$ & -44.3$^\circ$ & 187 & Apr.--May 2026 & Ascending & 20.8\\
\hline
\end{tabular}
\end{table*}

This work focuses on DTM retrieval over limited areas. Rapidly varying ionospheric effects are assumed to have been compensated during preprocessing, leaving a residual atmospheric phase that varies slowly in space. Within a limited area, this residual can be estimated by spatial interpolation of the atmospheric phase samples extracted from bare-soil pixels. After its removal, the GS phases become
\begin{equation}
\widetilde{\varphi}_{t}^{n}
=
\widetilde{\varphi}_{gs}^{n}
-
\widetilde{a}^{n}
=
\Delta k_z^{n}h_t
+
\epsilon_h^{n},
\end{equation}
where \(\epsilon_h^{n}\) includes residual errors due to imperfect GS estimation and atmospheric-phase interpolation.
\begin{figure*}[!t]
\centering
\subfloat[]{\includegraphics[width=1.35in]{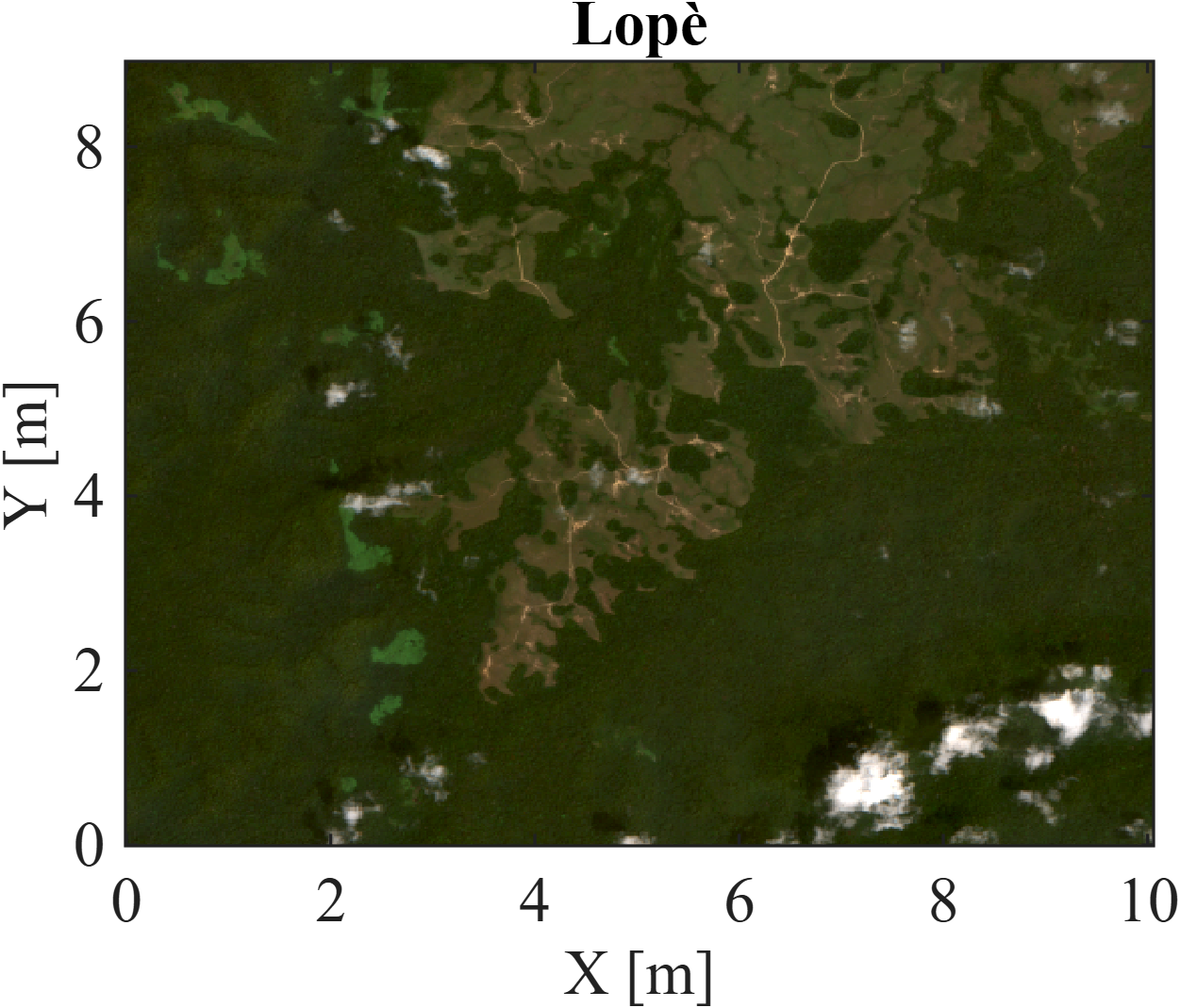}%
\label{fig_Lope_optical}}\hfill
\subfloat[]{\includegraphics[width=1.35in]{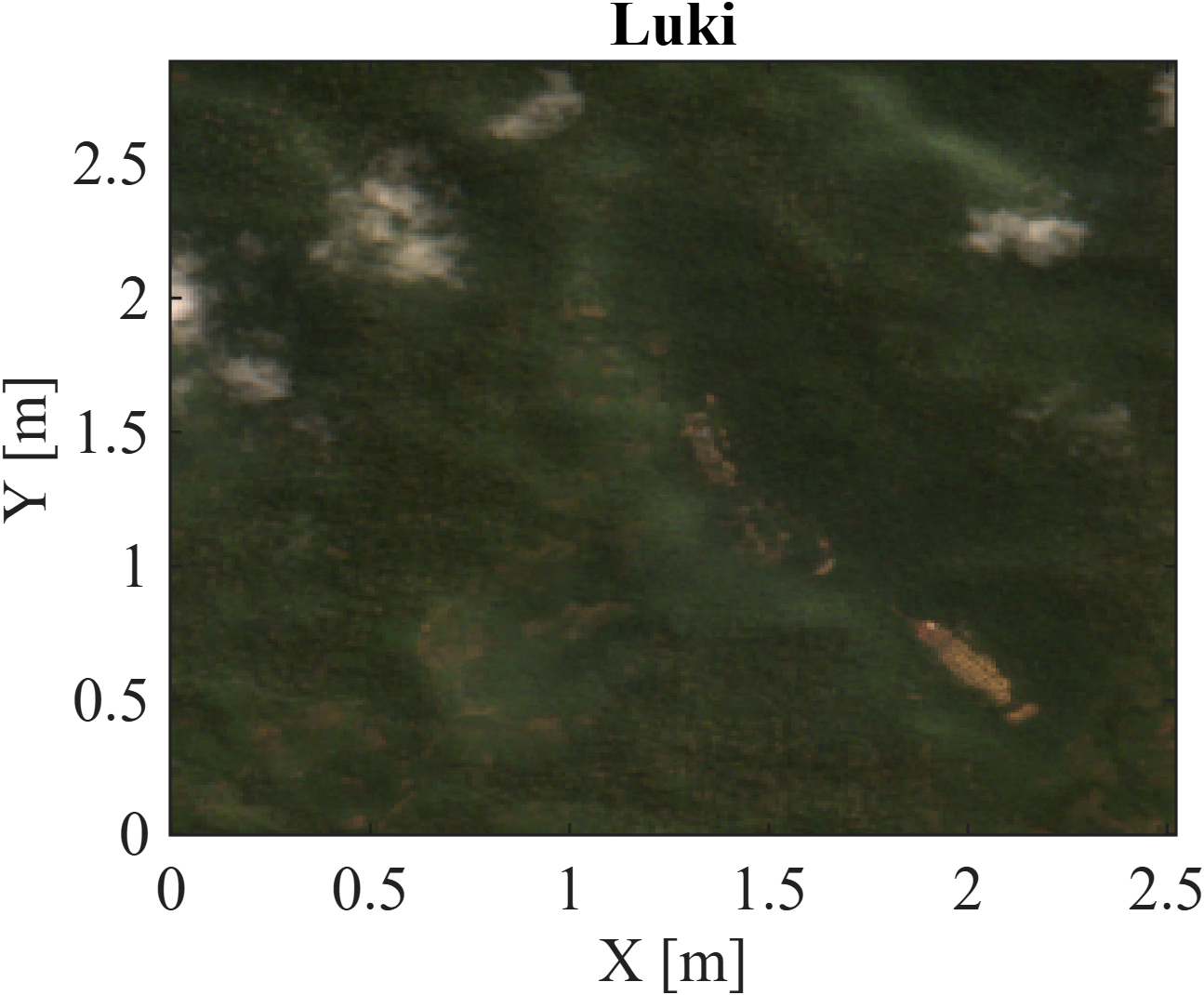}%
\label{fig_Luki_optical}}\hfill
\subfloat[]{\includegraphics[width=1.35in]{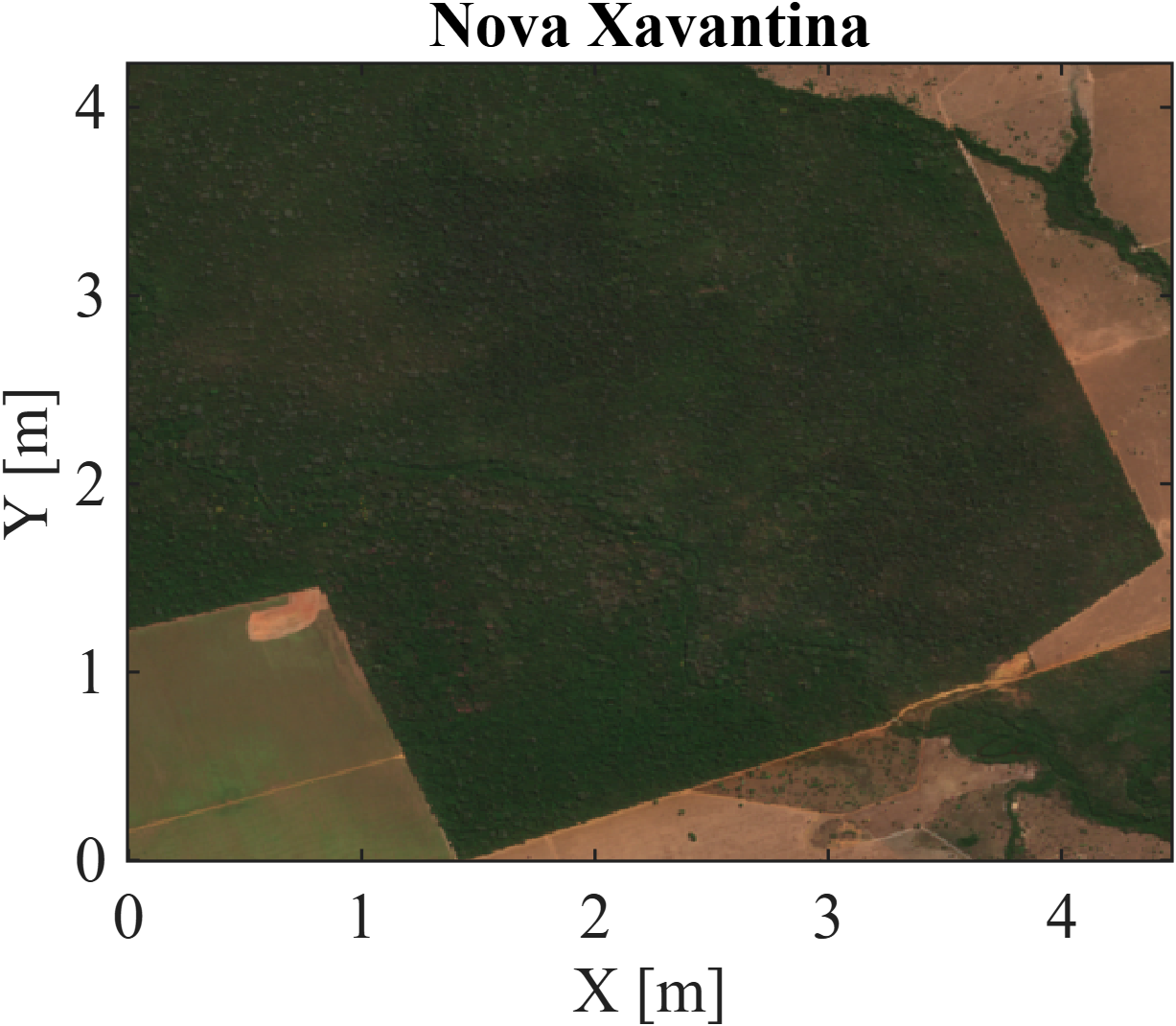}\label{fig_Nova_Xavantina_optical}}\hfill
\subfloat[]{\includegraphics[width=1.35in]{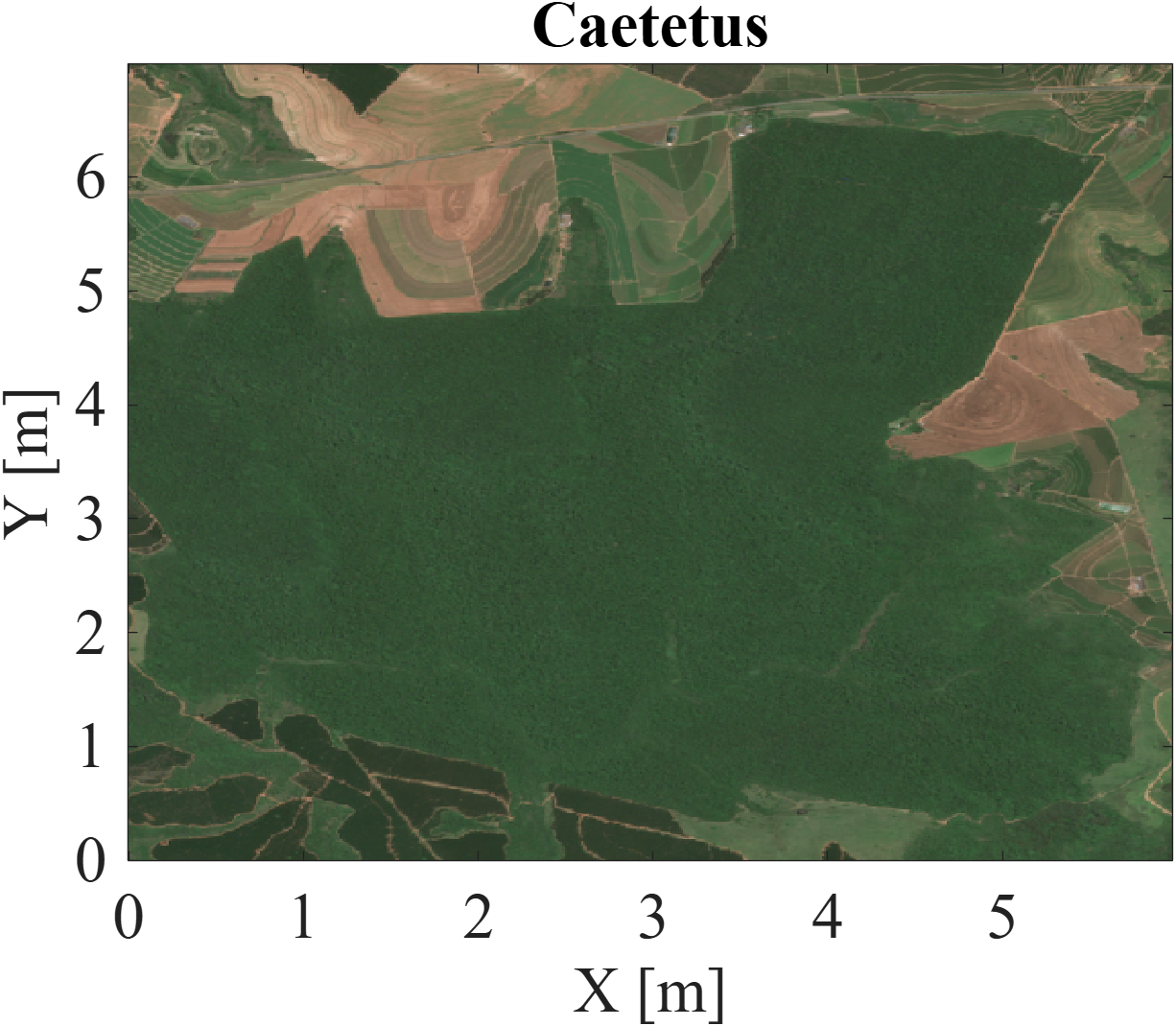}\label{fig_Caetetus_optical}}\hfill
\subfloat[]{\includegraphics[width=1.35in]{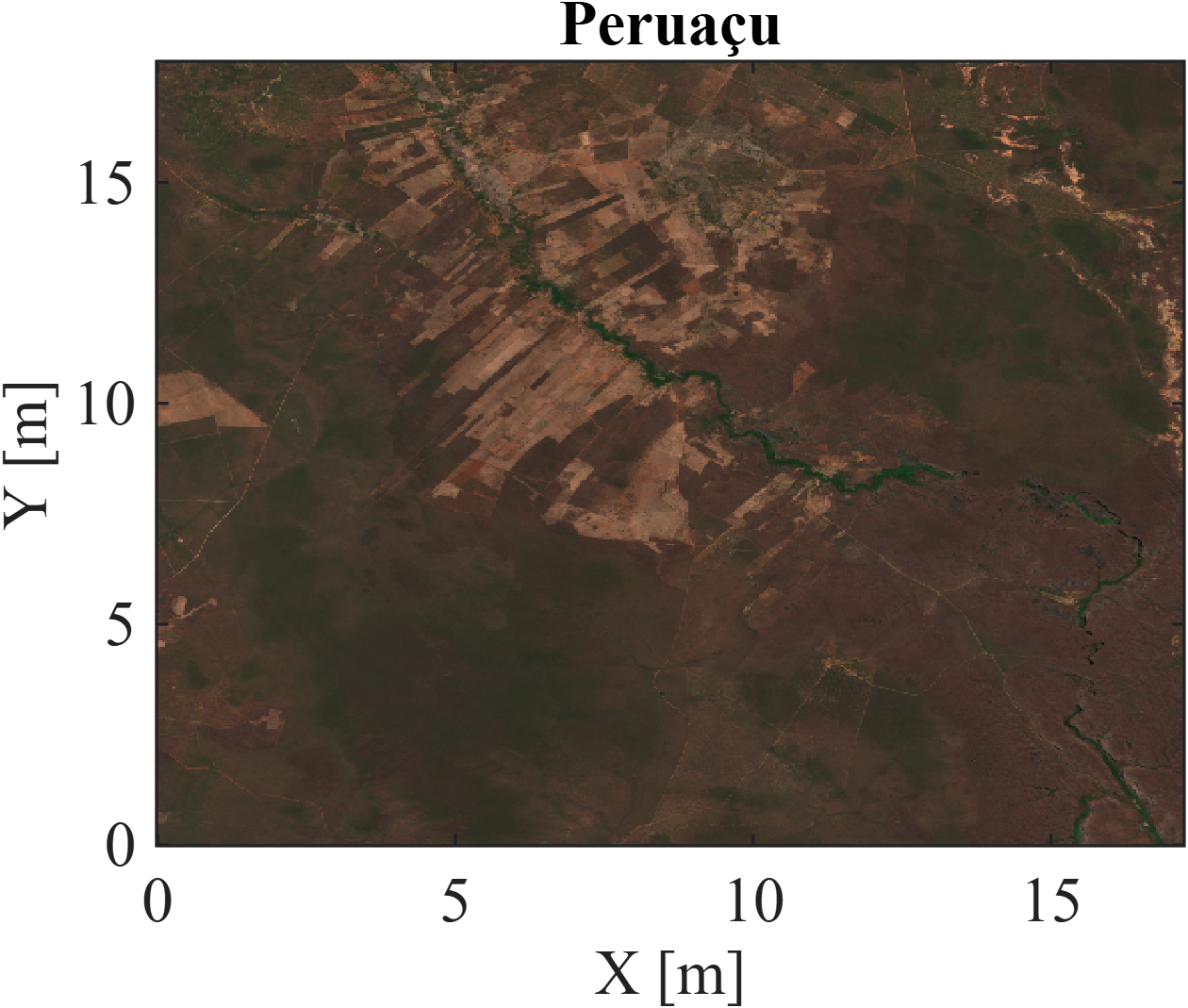}\label{fig_Paracu_brazil_optical}}\\
\subfloat[]{\includegraphics[width=1.35in]{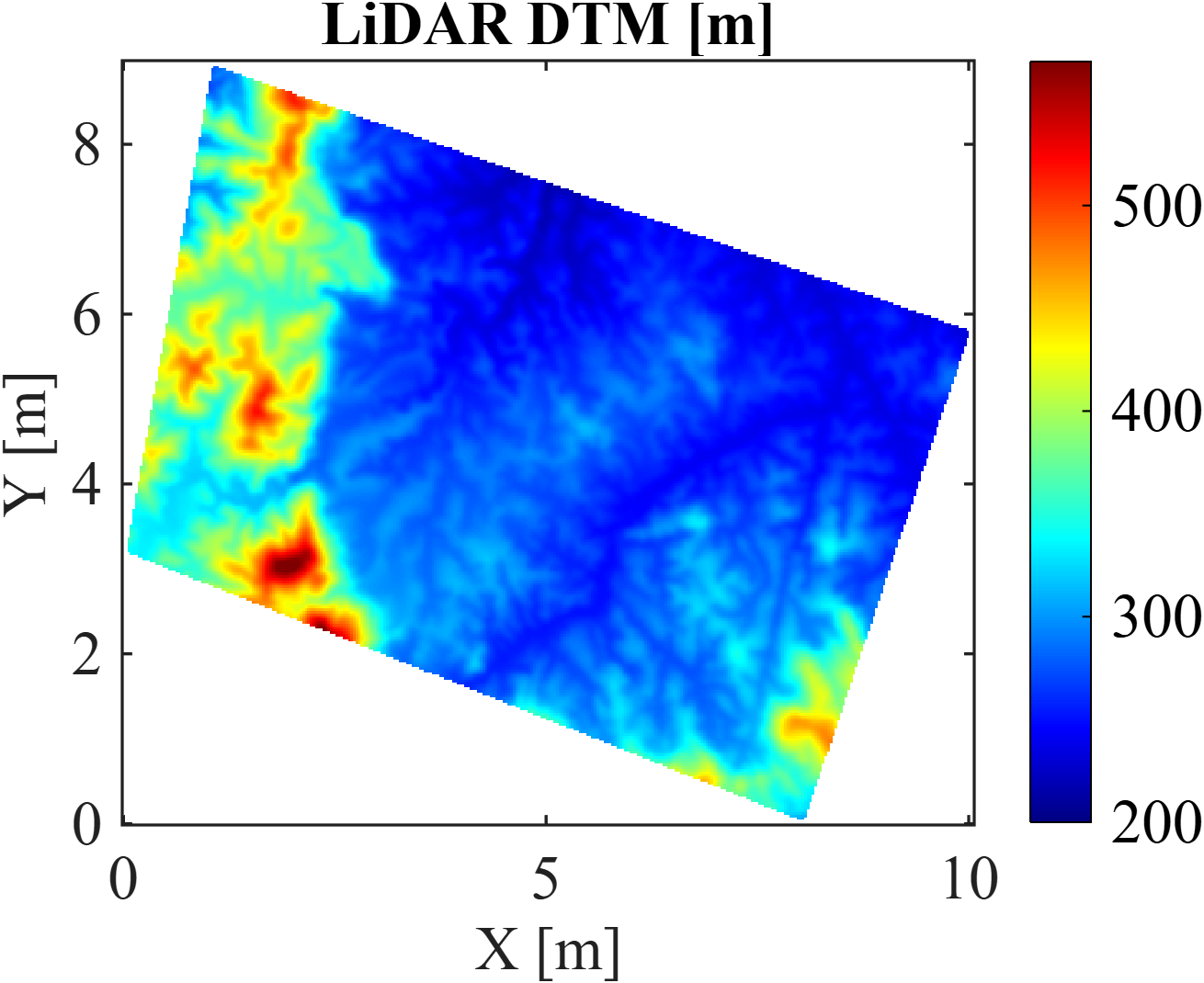}%
\label{fig_Lope_DTM_lidar}}\hfill
\subfloat[]{\includegraphics[width=1.35in]{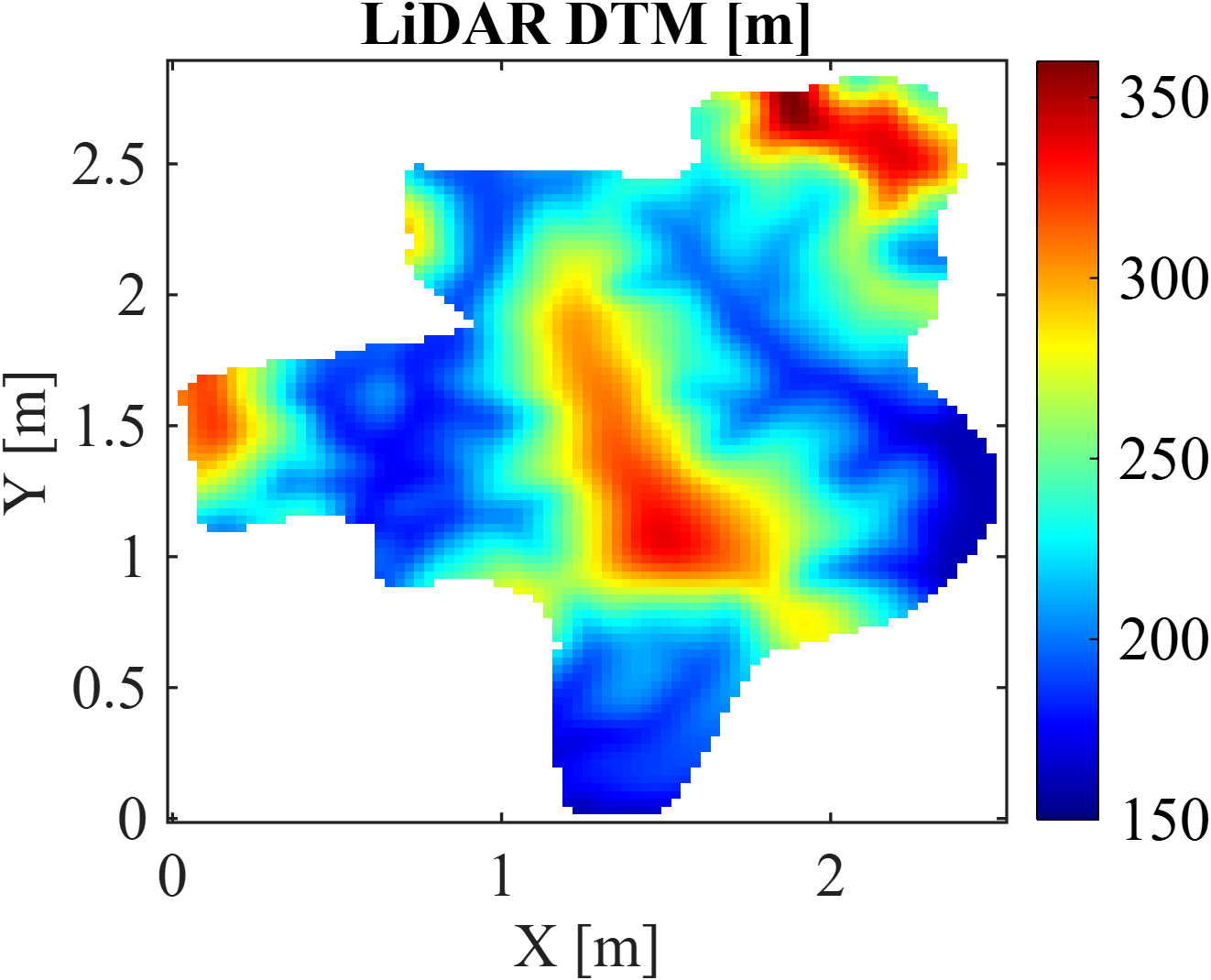}%
\label{fig_Luki_DTM_lidar}}\hfill
\subfloat[]{\includegraphics[width=1.35in]{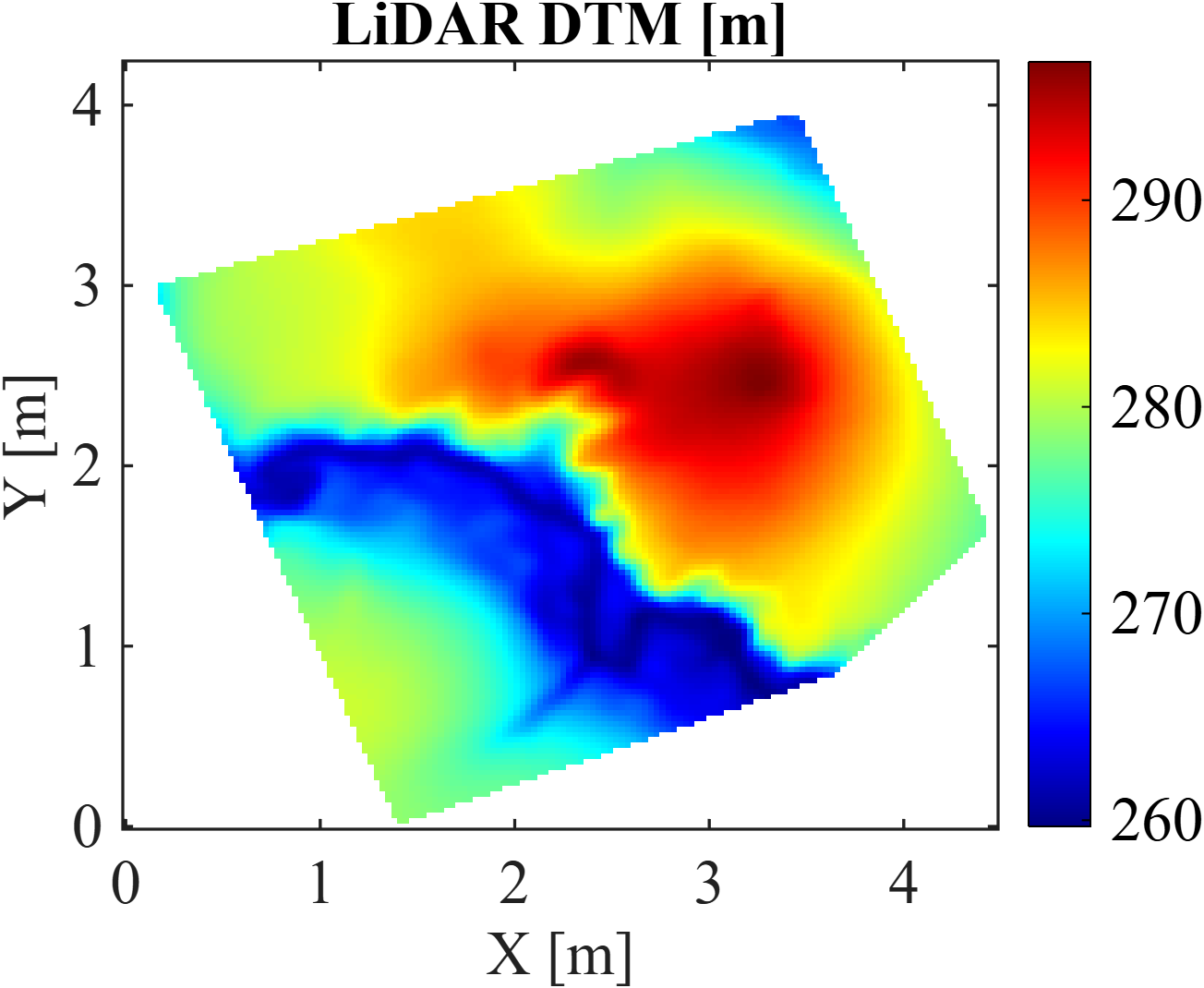}\label{fig_Nova_Xavantina_DTM_lidar}}\hfill
\subfloat[]{\includegraphics[width=1.35in]{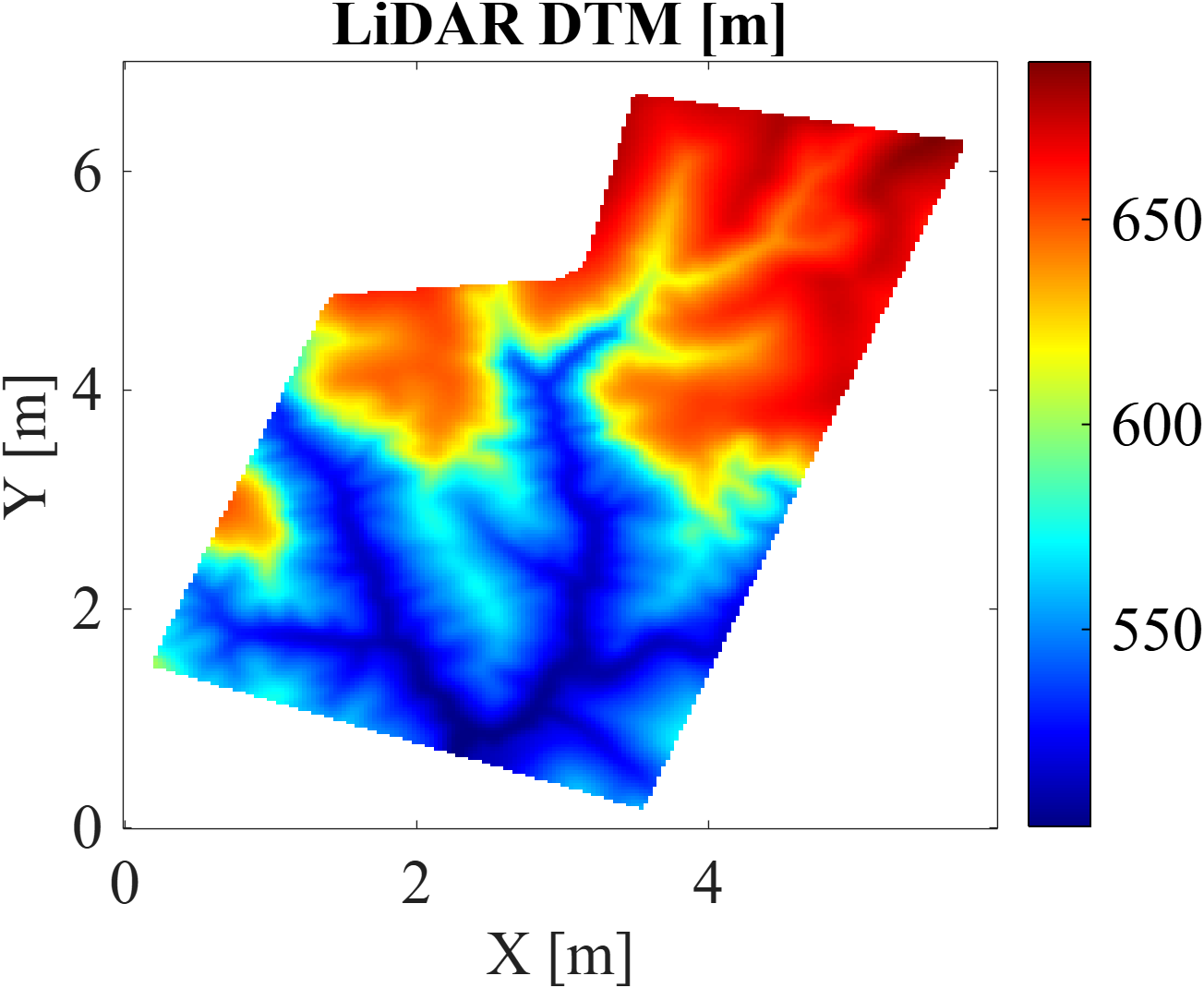}\label{fig_Caetetus_DTM_lidar}}\hfill
\subfloat[]{\includegraphics[width=1.35in]{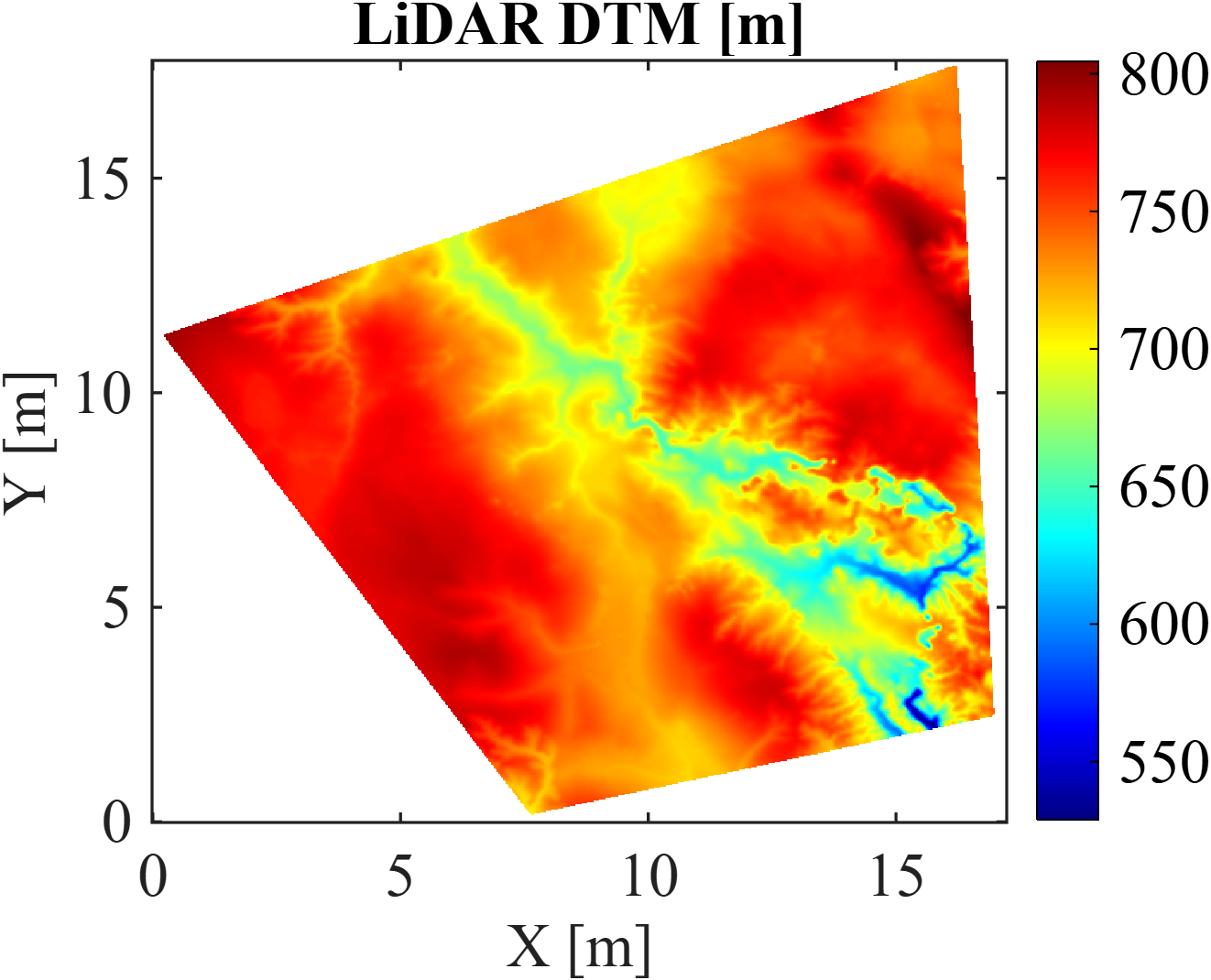}\label{fig_Paracu_brazil_DTM_lidar}}\\
\subfloat[]{\includegraphics[width=1.35in]{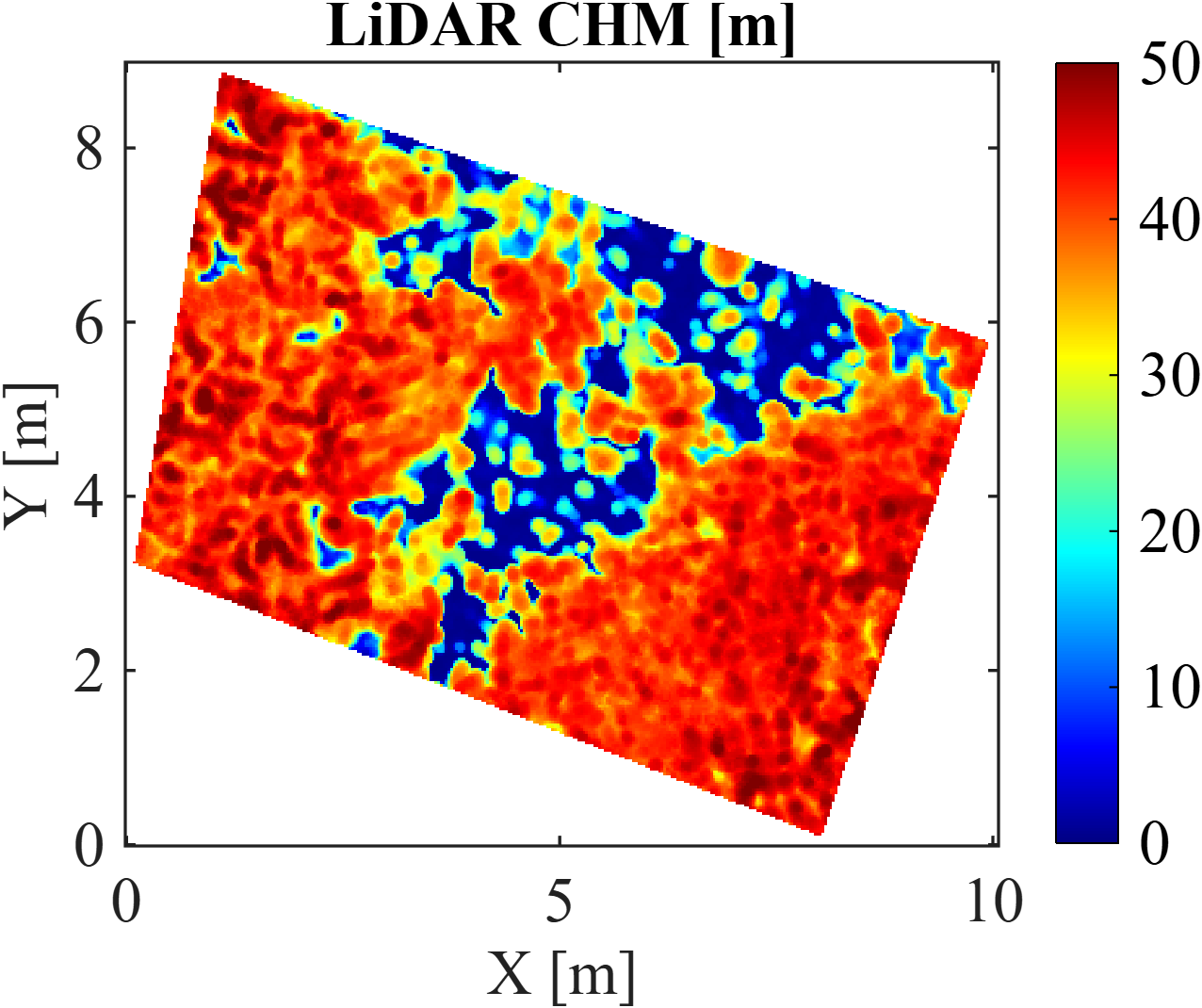}%
\label{fig_Lope_CHM_lidar}}\hfill
\subfloat[]{\includegraphics[width=1.35in]{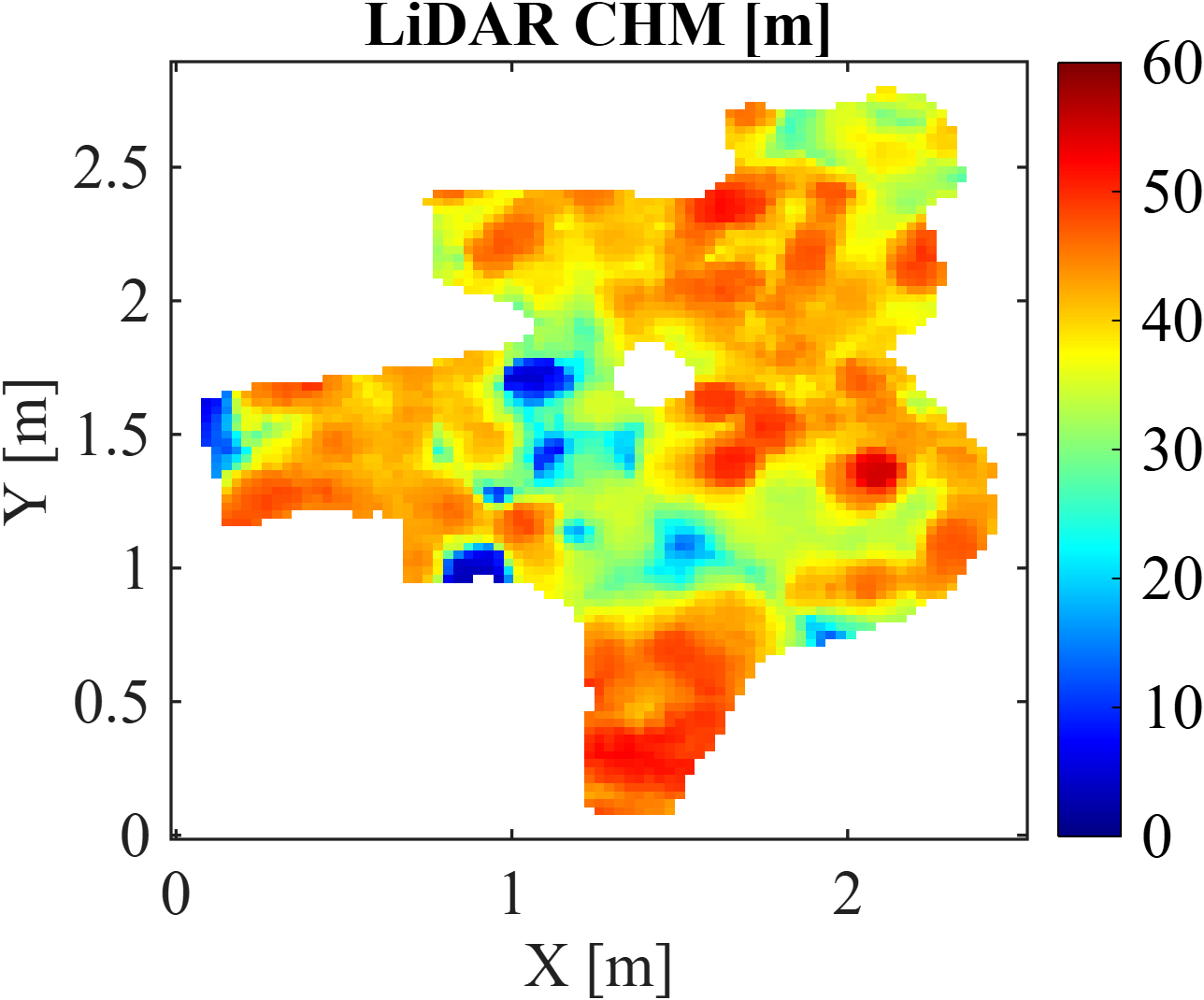}%
\label{fig_Luki_CHM_lidar}}\hfill
\subfloat[]{\includegraphics[width=1.35in]{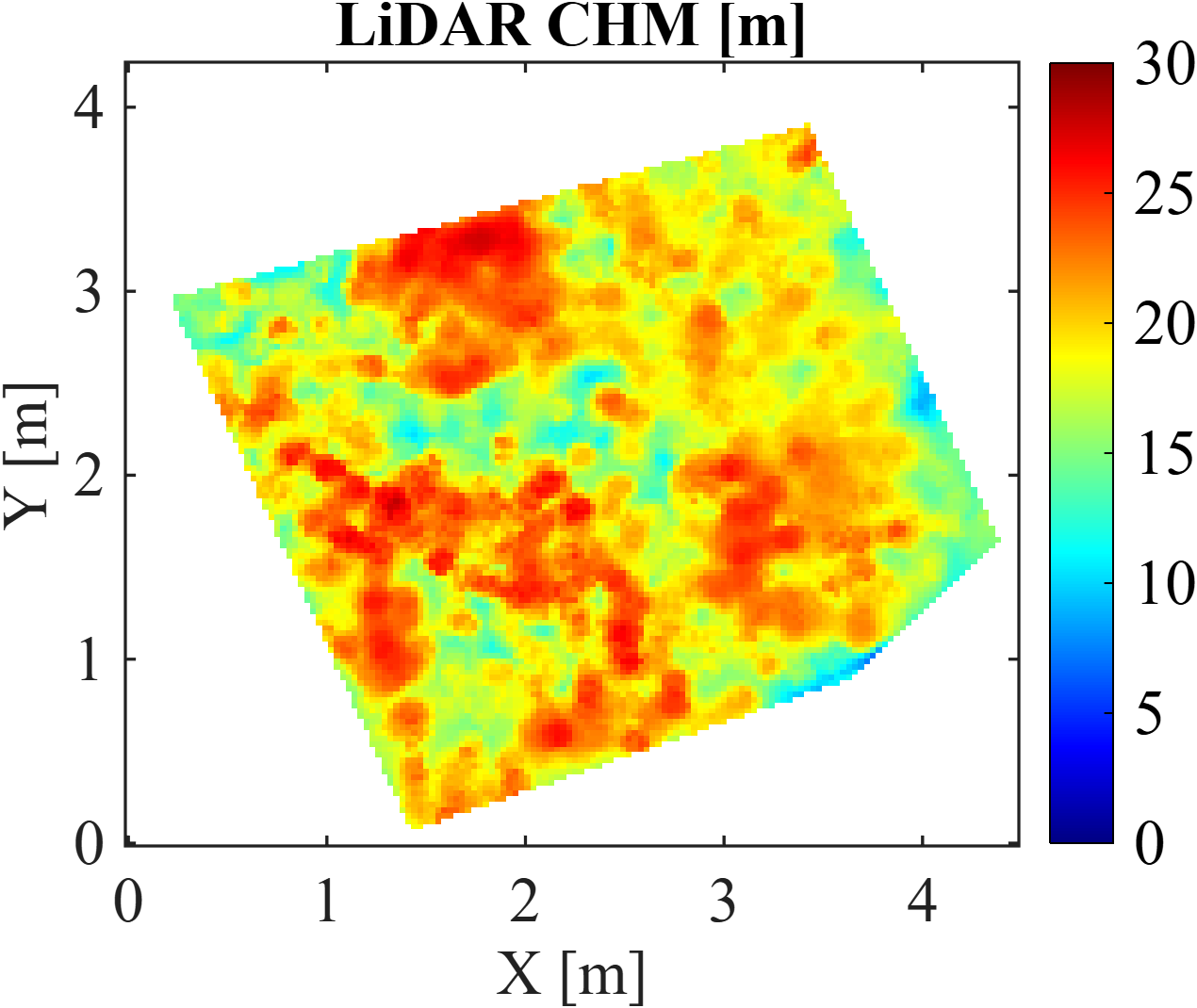}%
\label{fig_Nova_Xavantina_CHM_lidar}}\hfill
\subfloat[]{\includegraphics[width=1.35in]{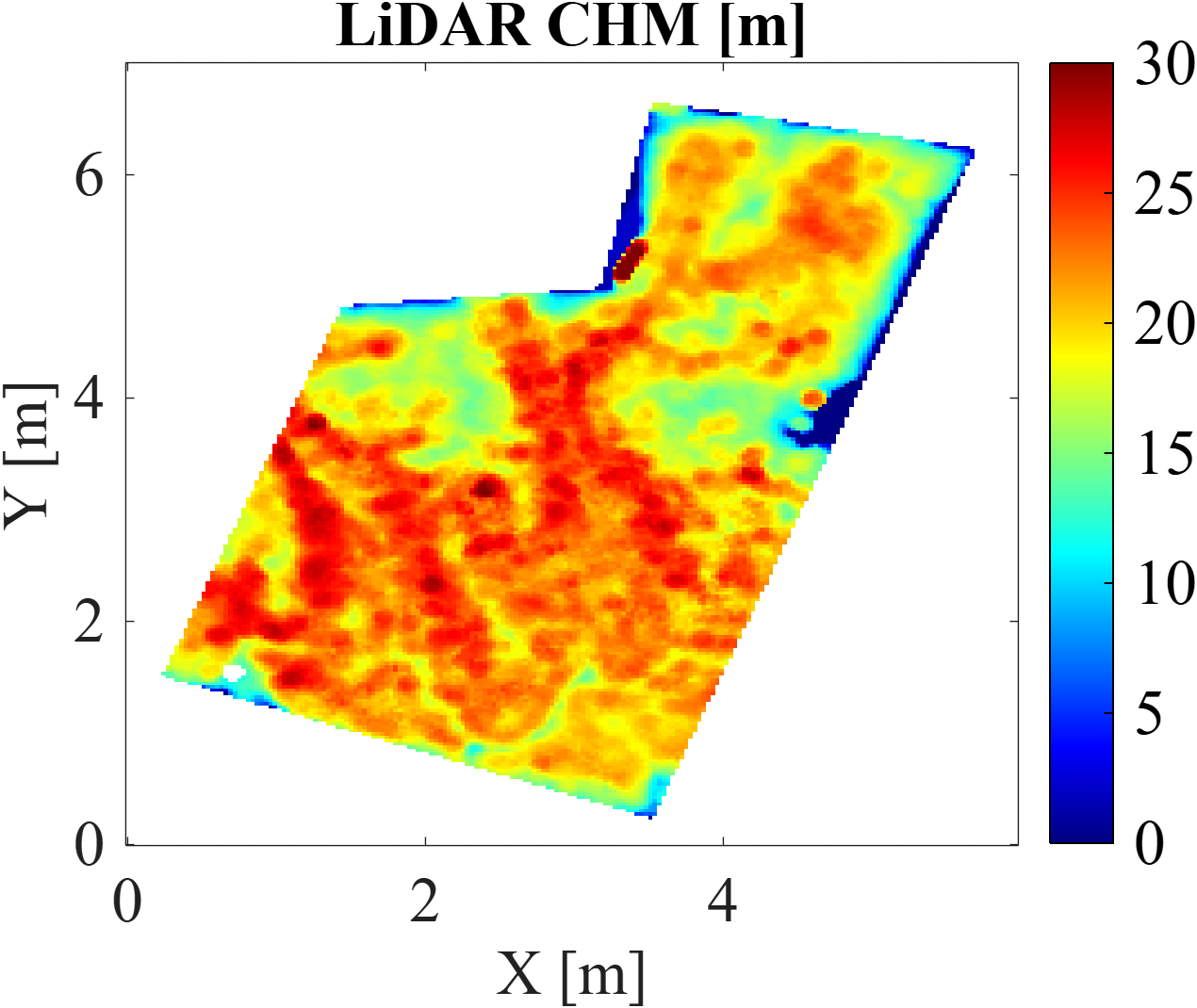}\label{fig_Caetetus_CHM_lidar}}\hfill
\subfloat[]{\includegraphics[width=1.35in]{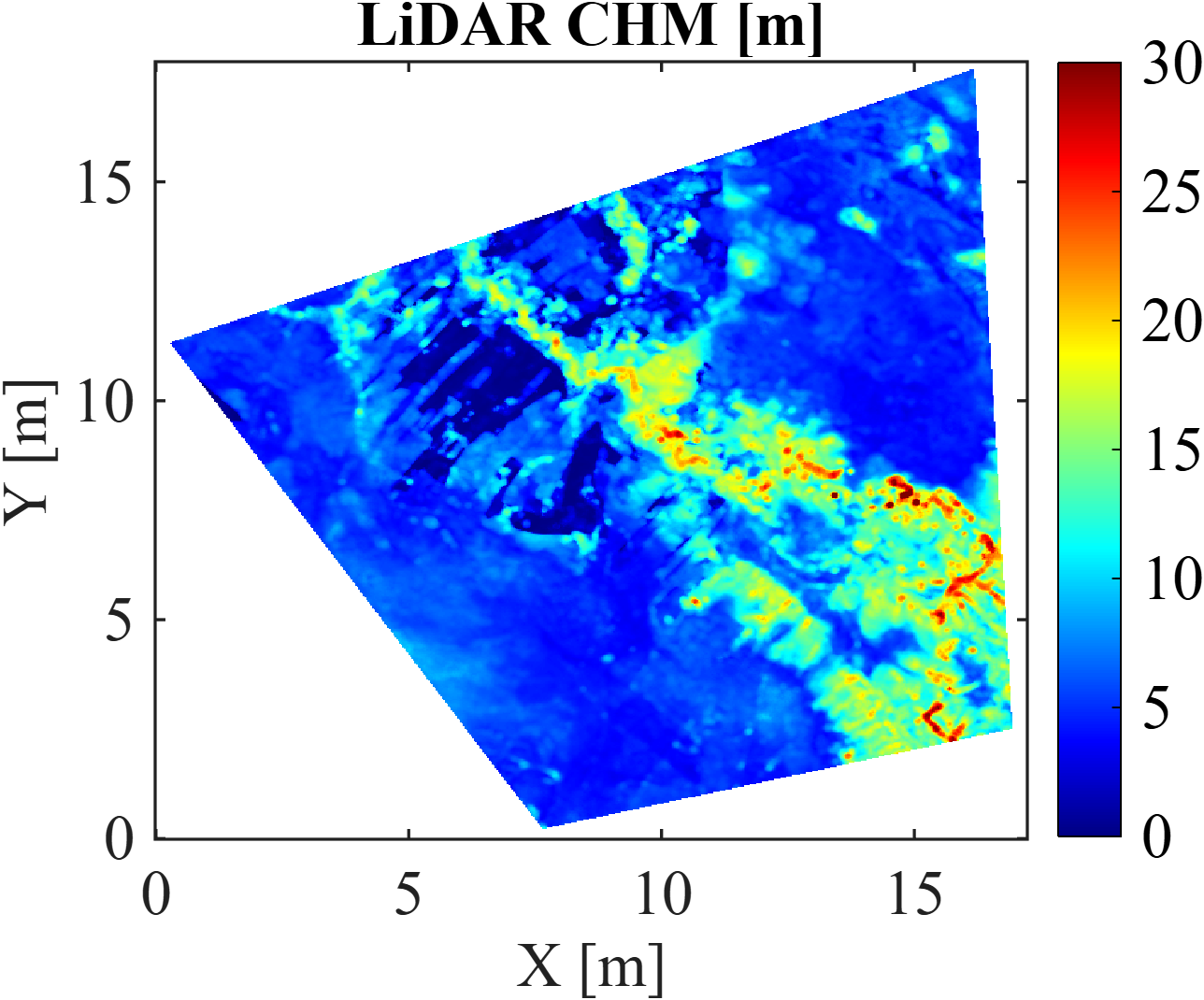}\label{fig_Paracu_brazil_CHM_lidar}}
\caption{Test sites and reference data. Top row: Sentinel-2 optical imagery. Middle row: LiDAR DTMs filtered with a \(150~\mathrm{m}\) Hamming window. Bottom row: LiDAR CHMs filtered with a \(150~\mathrm{m}\) \(90\)th-percentile filter.}
\label{fig_sites}
\end{figure*}
\begin{figure}[!t]
\centering
\includegraphics[width=2.5in]{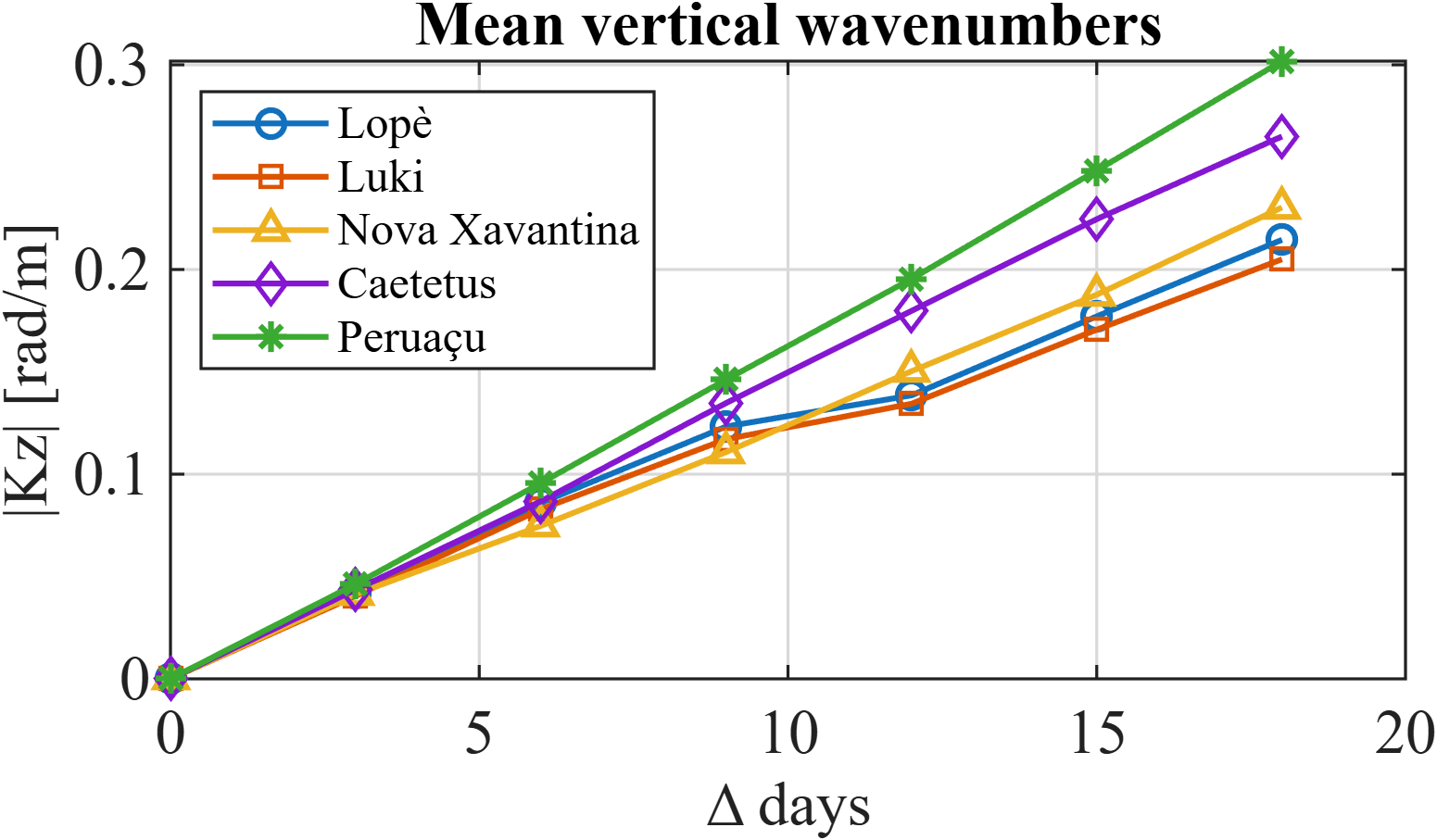}
\caption{Mean vertical wavenumbers of the selected BIOMASS stacks. Absolute values are shown to allow comparison between ascending and descending acquisitions.}
\label{fig:Kz_test}
\end{figure}

The terrain height difference is then estimated by complex beamforming. Let \(y_t\) denote the vector of terrain-referenced phase observations, with elements
\begin{equation}
y_t^{n}
=
\exp\left(i\widetilde{\varphi}_{t}^{n}\right),
\end{equation}
and let \(A(h)\) be the steering vector defined by
\begin{equation}
A^{n}(h)
=
\exp\left(i\Delta k_z^{n}h\right).
\end{equation}

The estimated terrain elevation difference is obtained by maximizing the beamforming response:
\begin{equation}
\widetilde{h}_t
=
\operatorname*{arg\,max}_{h}
\left|
A^{H}(h)\mathbf{y}_t
\right|^2.
\end{equation}
The estimated height difference \(\widetilde{h}_t\) is defined in SAR slant geometry. The final DTM is obtained by geocoding this quantity with respect to the reference DEM.

\section{Results}\label{sec:results}

BIOMASS data acquired during the tomographic phase were used for ground steering and small-scale DTM estimation. Each stack comprises seven Level-1A (L1A) acquisitions, downloaded from the MAAP server and processed using the standard calibration chain. This processing includes the default Faraday-rotation-based ionospheric correction applied to each image. No evidence of ionospheric scintillation was observed in any of the analyzed stacks. Phase calibration and georeferencing were performed using the global \(90~\mathrm{m}\) Copernicus DEM provided in DGED format.

\begin{figure}[!b]
\centering
\subfloat[]{\includegraphics[width=1.65in]{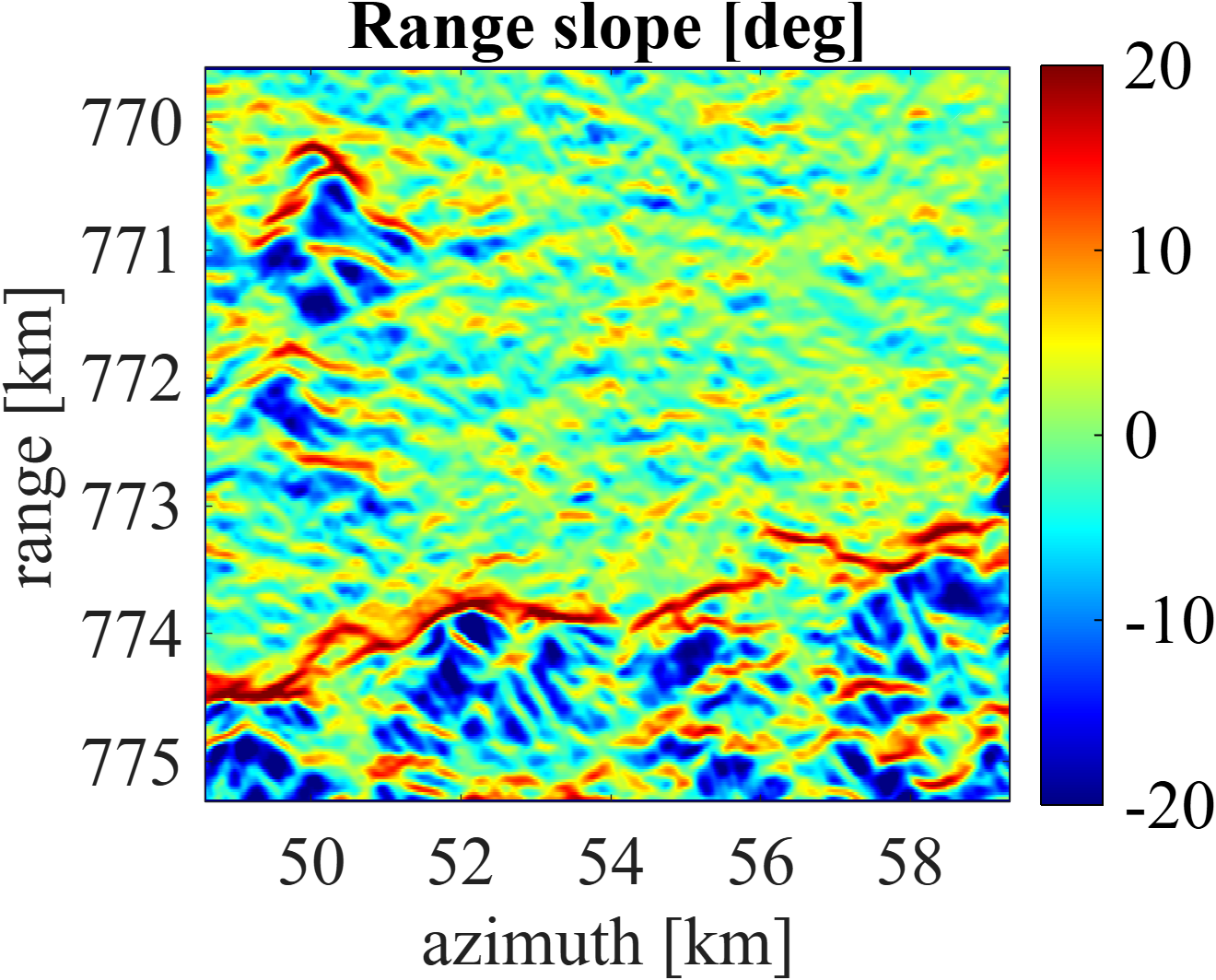}%
\label{fig_Range_slope}}
\subfloat[]{\includegraphics[width=1.53in]{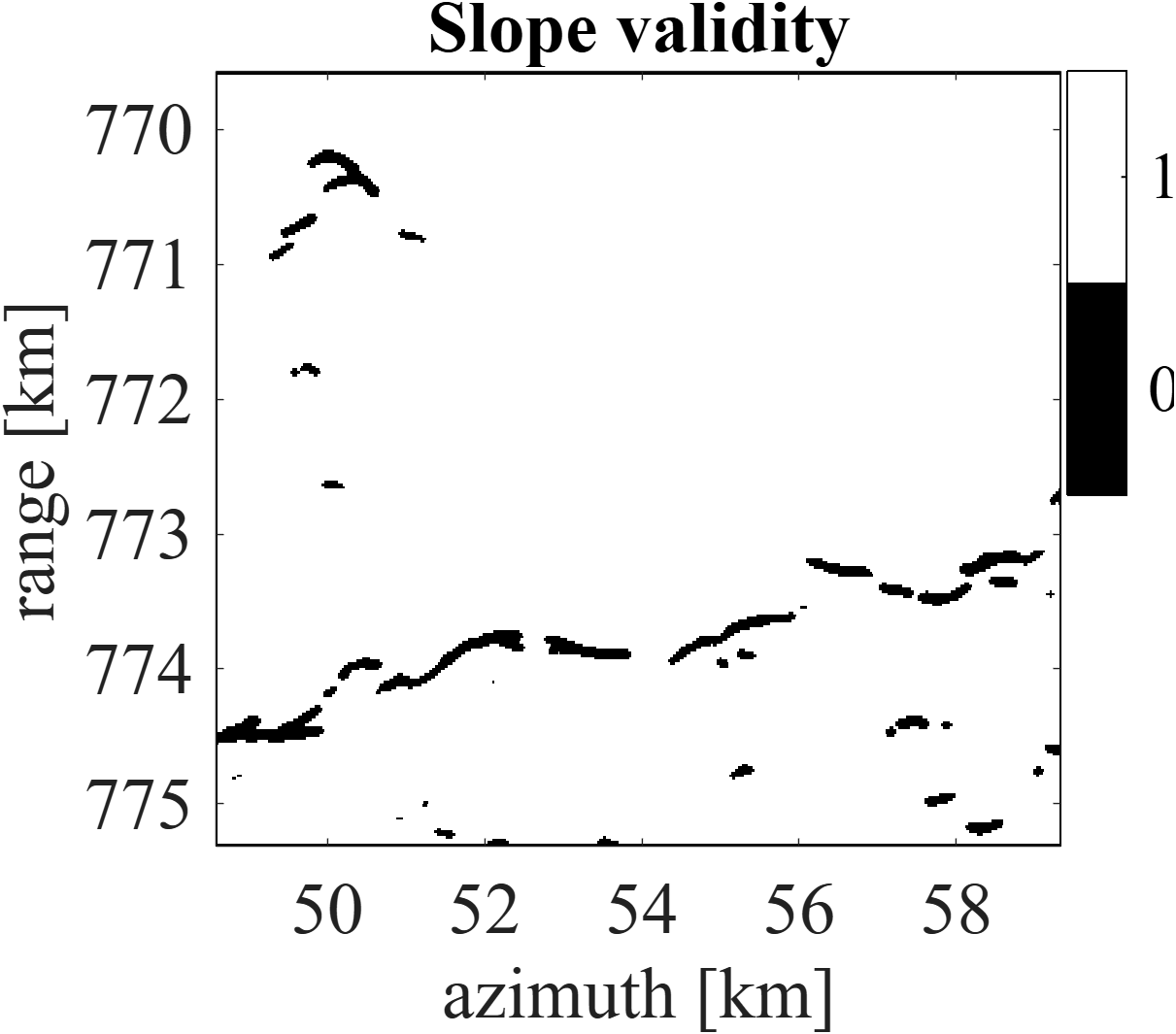}%
\label{fig_Slope_validity}}\\
\caption{Slope-based validity masking for the Lopè site, Gabon: (a) range slopes and (b) binary validity mask.}
\label{fig:lope_aux}
\end{figure}
Validation was performed against LiDAR reference measurements collected by airborne laser scanning (ALS), drawn mainly from the GEO-TREES international research initiative, which provides reference data for calibrating satellite-based forest biomass estimates \cite{Schepaschenko2019TheBiomass}. Additional LiDAR measurements were obtained from the AfriSAR 2016 campaign over Lopè, Gabon \cite{Fatoyinbo2021TheMissions}.

\begin{figure*}[!t]
\centering
\subfloat[]{\includegraphics[width=2.3in]{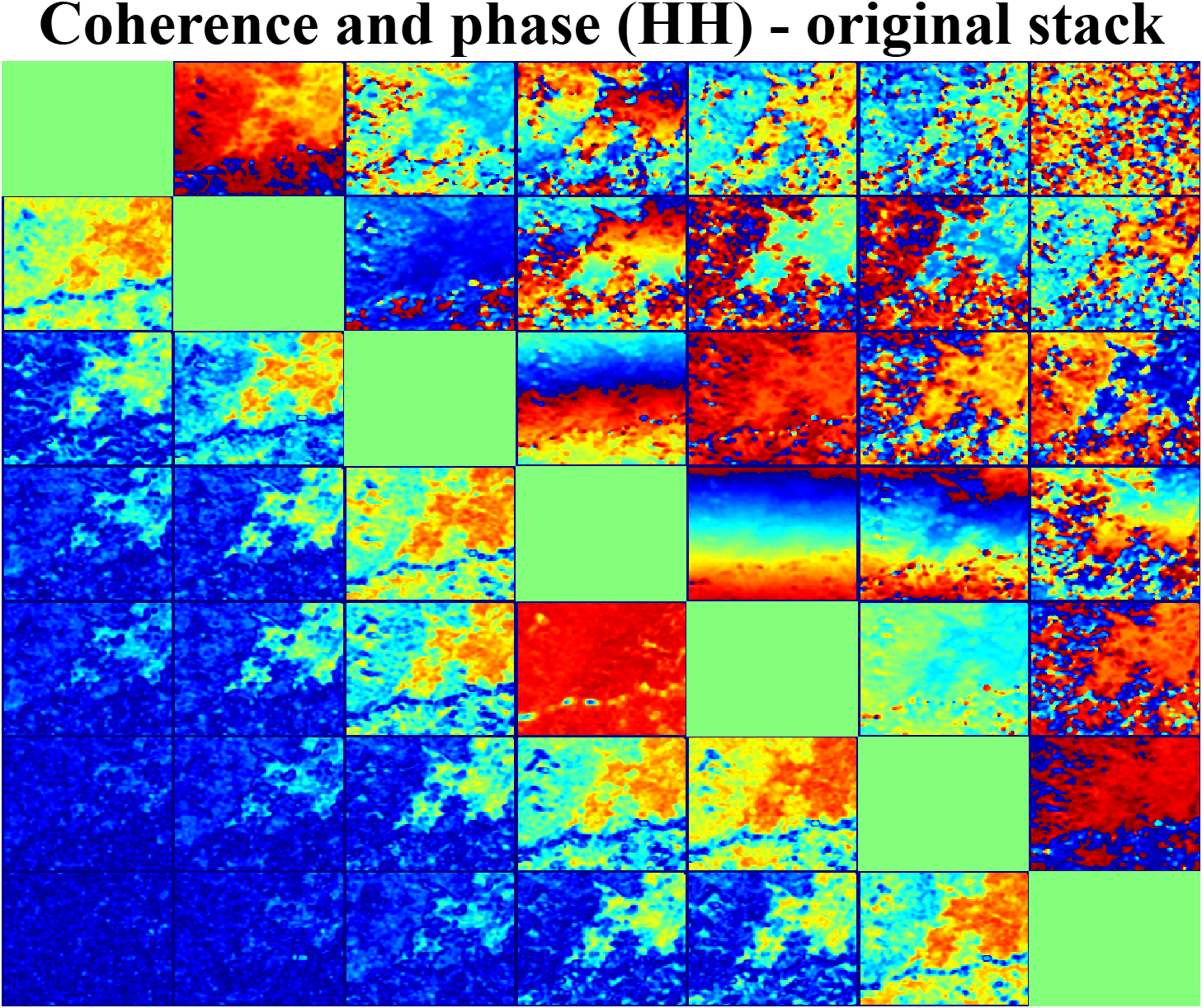}%
\label{fig_Lope_coherence_original}}\hfill
\subfloat[]{\includegraphics[width=2.3in]{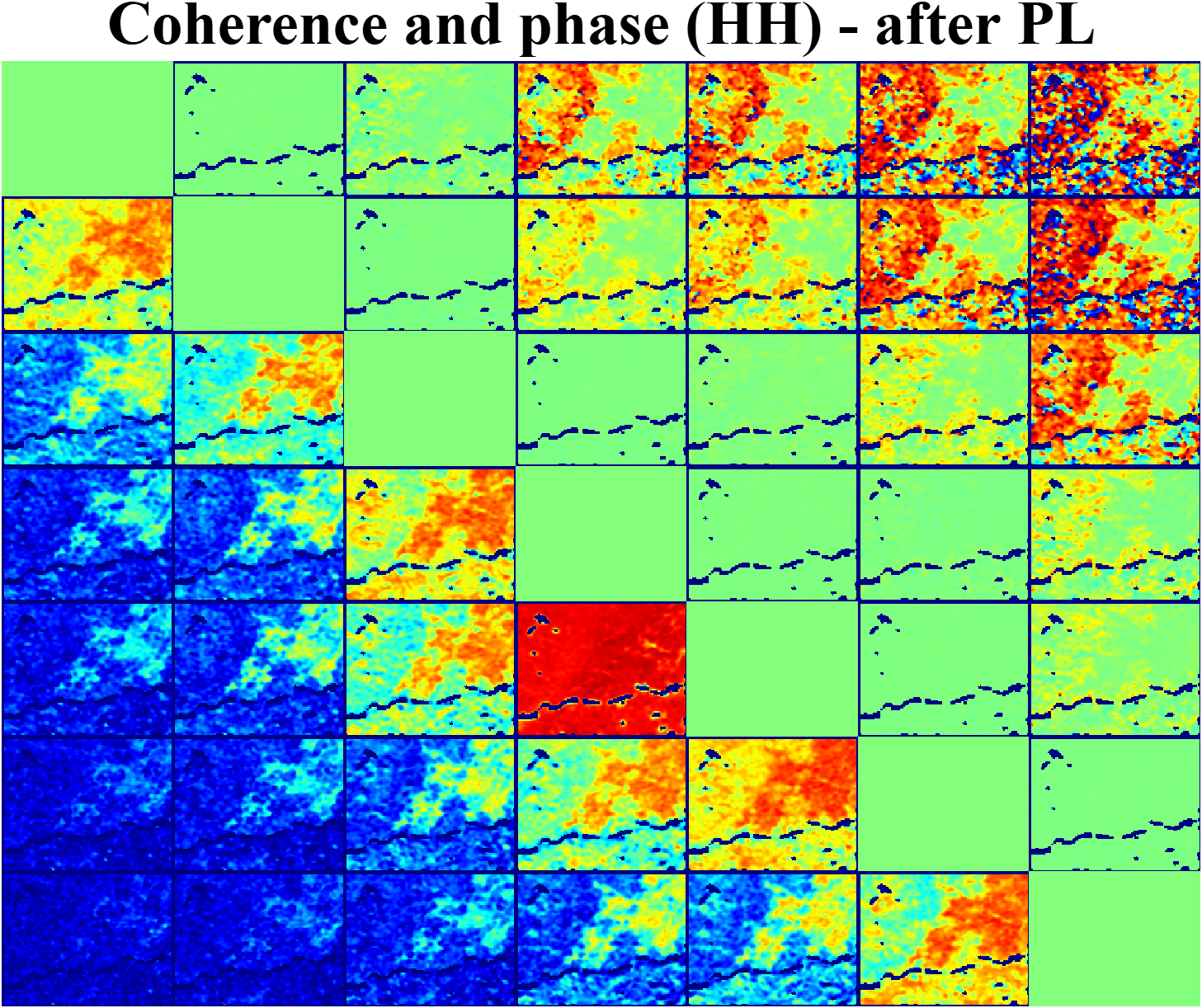}\label{fig_Lope_coherence_PL}}\hfill
\subfloat[]{\includegraphics[width=2.3in]{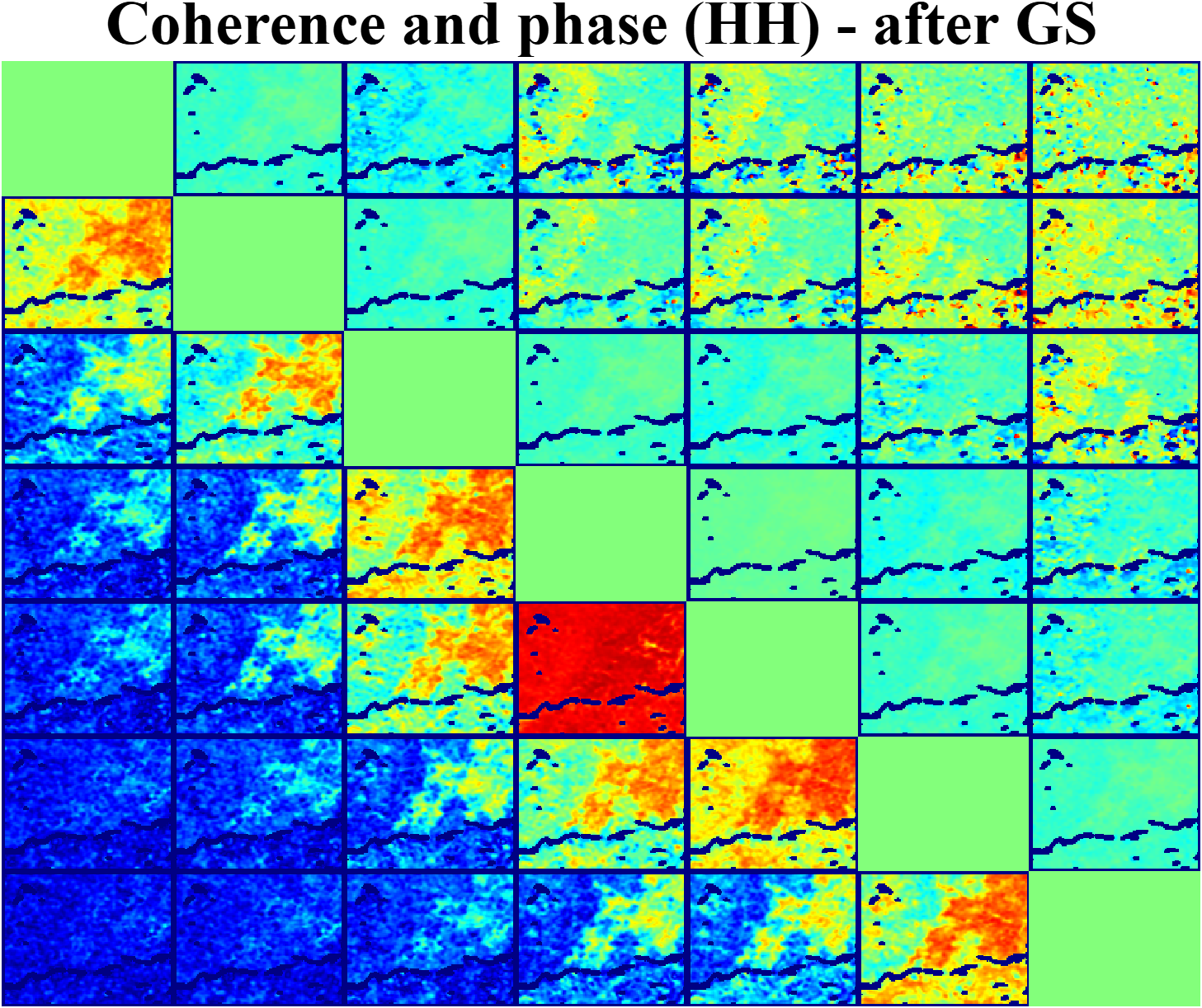}
\label{fig_Lope_coherence_GS}}\\
\subfloat[]{\includegraphics[width=2.3in]{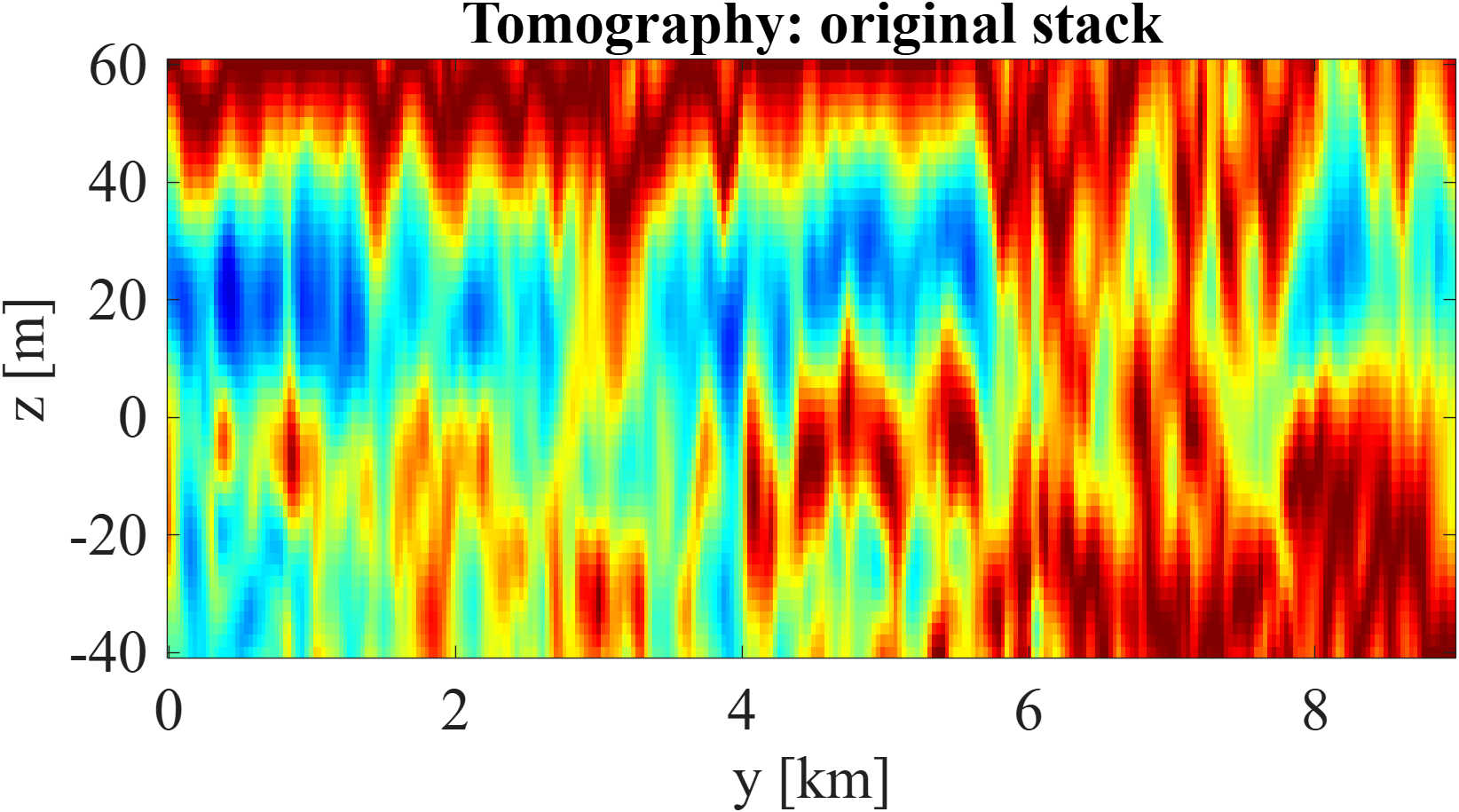}
\label{fig_Lope_original_tomo}}\hfill
\subfloat[]{\includegraphics[width=2.3in]{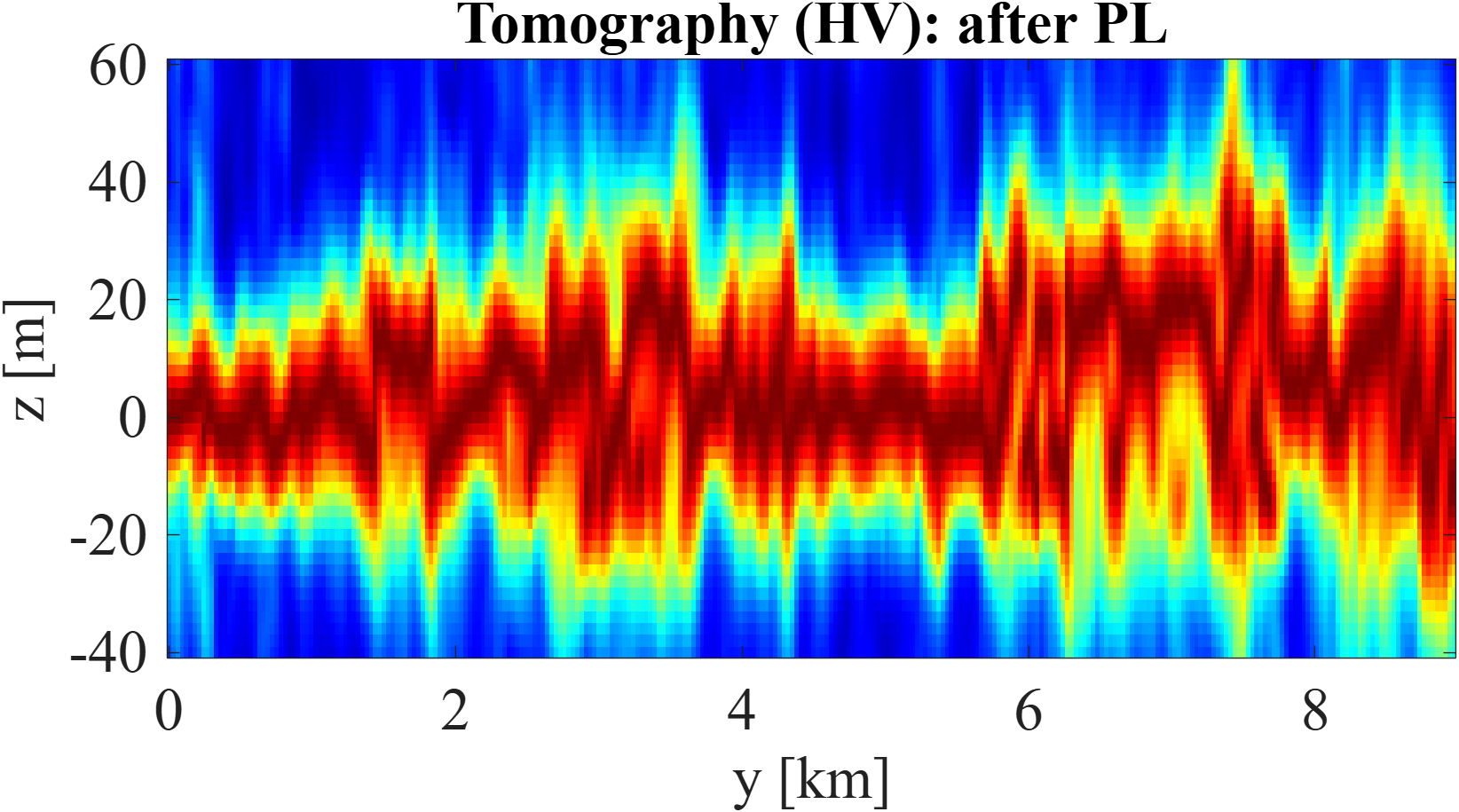}
\label{fig_Lope_PL_tomo}}\hfill
\subfloat[]{\includegraphics[width=2.3in]{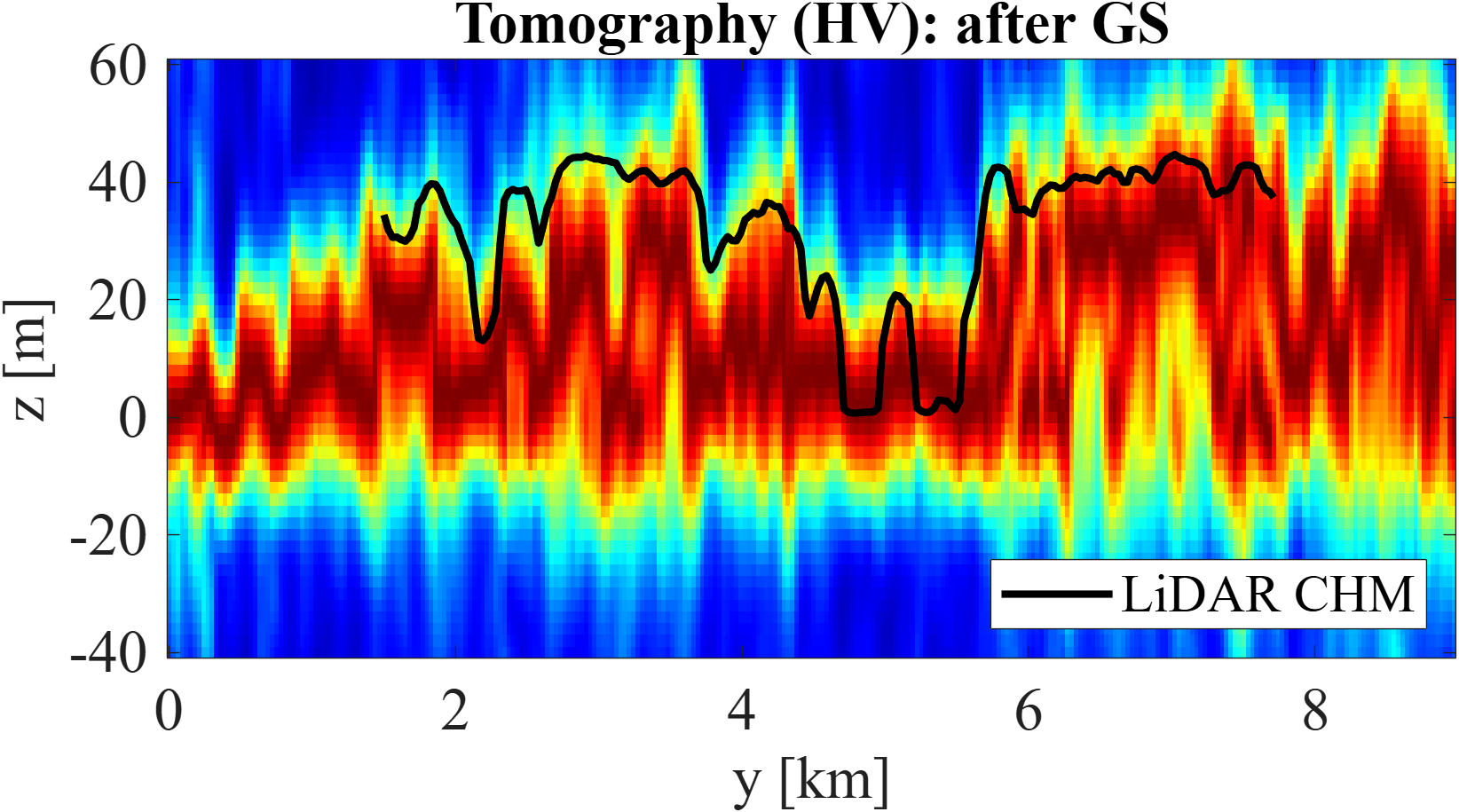}\label{fig_Lope_tomo_GS}}%
\caption{Lopè ground-steering results. Top row: HH coherence magnitude below the diagonal and interferometric phase above the diagonal, in radar coordinates, for (a) the original stack, (b) the stack after PL, and (c) the stack after GS. Bottom row: geocoded HV tomographic transects at \(x=5~\mathrm{km}\) for (d) the original stack, (e) the stack after PL, and (f) the stack after GS.}
\label{fig_lope_gs}
\end{figure*}
Five test sites were considered, two in the African rainforest region and three in Brazil; optical imagery of the sites is shown in the top row of Fig.~\ref{fig_sites}. The geographical coordinates, ALS coverage, and characteristics of the selected BIOMASS stacks are summarized in Table~\ref{tab:study_areas}, including the acquisition period and direction, together with the nominal vertical resolution computed from Eq.~\eqref{eq_tomo_res}. The corresponding mean vertical wavenumbers are shown in Fig.~\ref{fig:Kz_test}; absolute values are displayed to allow comparison between ascending and descending acquisitions.

The LiDAR reference data include a DTM and a canopy height model (CHM) for each site, both provided at a sampling interval of \(1~\mathrm{m}\). Since ground steering and DTM estimation were performed at \(150~\mathrm{m}\) spatial resolution, the LiDAR products were filtered using the same window before validation. The DTM was filtered with a Hamming window, consistent with the filtering used for SAR coherence estimation. a \(90\)th-percentile filter was applied to the CHM to retain a representative upper-canopy height within each window.

Fig.~\ref{fig_sites} presents the test sites and filtered LiDAR reference data. The top row shows Sentinel-2 optical imagery, while the middle and bottom rows show the LiDAR DTM and CHM, respectively. The selected sites cover a range of topographic conditions and forest structures, including different canopy heights and forest densities.

The impact of terrain slope on interferometric validity is illustrated for the Lopè site in Fig.~\ref{fig:lope_aux}. As the slope facing the sensor becomes steeper, the wavenumber shift increases. Large positive range slopes can therefore lead to geometric decorrelation and are unsuitable for tomographic processing. Pixels that did not satisfy the validity criteria in \eqref{eq_quality} were excluded from the subsequent analysis.

\subsection{Ground-steering results}\label{section:ground_steering}

The complete GS procedure was applied to the Lopè dataset, selected for this first demonstration because its diverse land cover includes both an extended forested region and large bare-soil areas. Fig.~\ref{fig_lope_gs} summarizes the different processing stages: the upper row shows the HH coherence matrices in radar coordinates, whereas the lower row presents the corresponding geocoded HV tomographic transects. The HV channel is used for the tomographic transects because of its greater sensitivity to volumetric scattering, which provides a clearer comparison with the LiDAR CHM.

The original coherence matrix in Fig.~\ref{fig_Lope_coherence_original} shows different phase trends and offsets across the interferograms, largely caused by residual ionospheric effects. Acquisitions four and five have similar vertical wavenumbers, as shown in Fig.~\ref{fig:Kz_test}, and consequently exhibit exceptionally high coherence. After PL, the phases along the first off-diagonal are equal to zero, as expected from Eq.~\eqref{eq_PL}, while the higher off-diagonals show a consistent phase progression with increasing vertical wavenumber.

\begin{figure}[!t]
\centering
\subfloat[]{\includegraphics[width=1.7in]{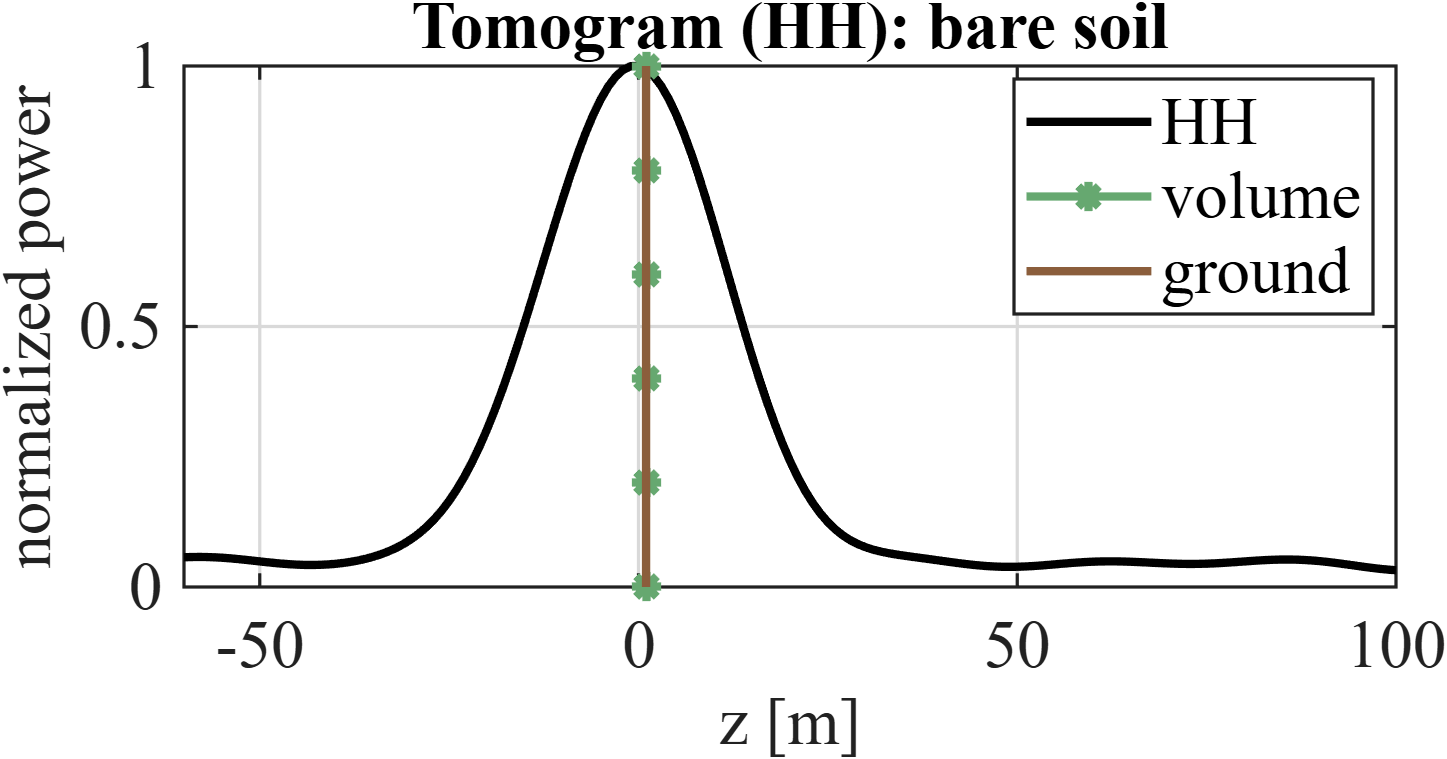}%
\label{fig_fit_tomo_bare}}\hfill
\subfloat[]{\includegraphics[width=1.7in]{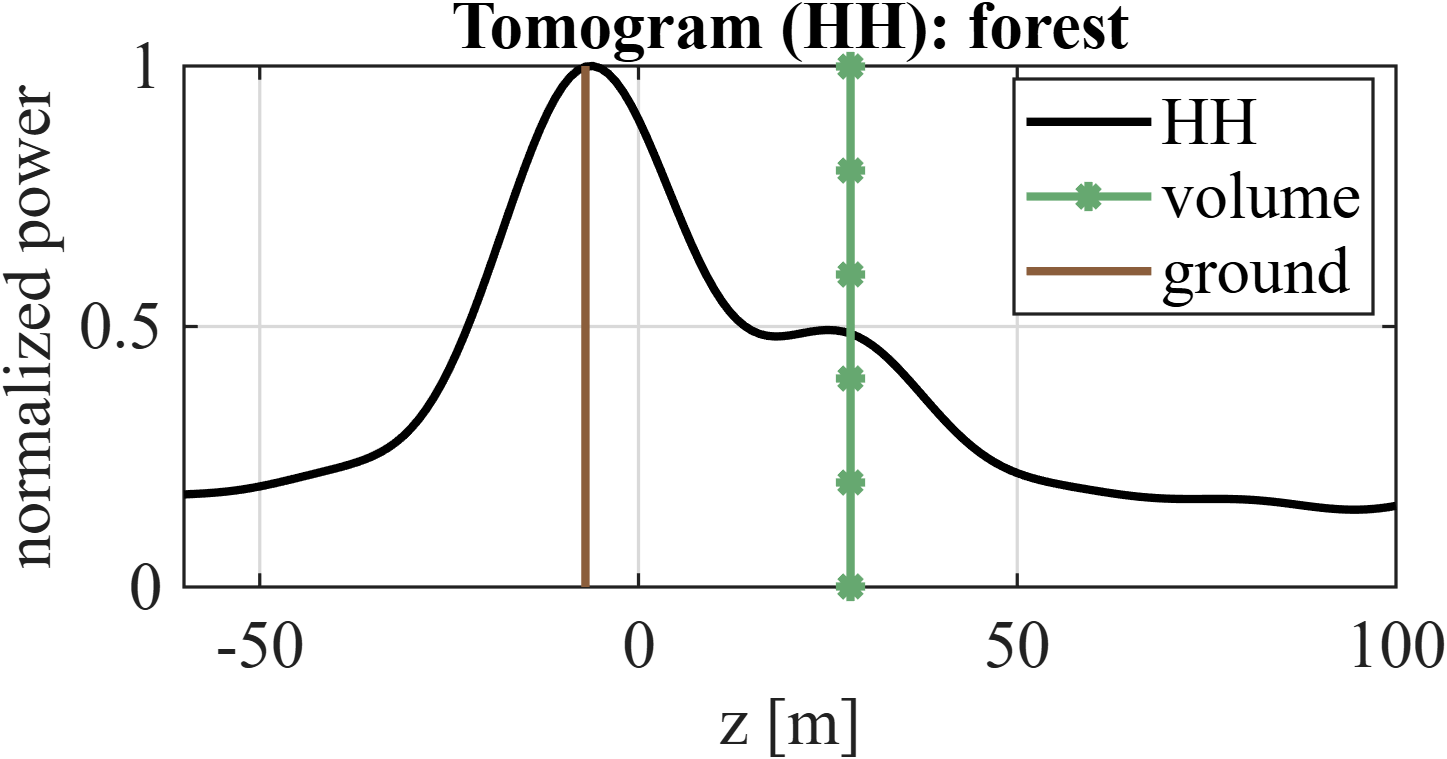}%
\label{fig_fit_tomo_forest}}\\
\subfloat[]{\includegraphics[width=1.7in]{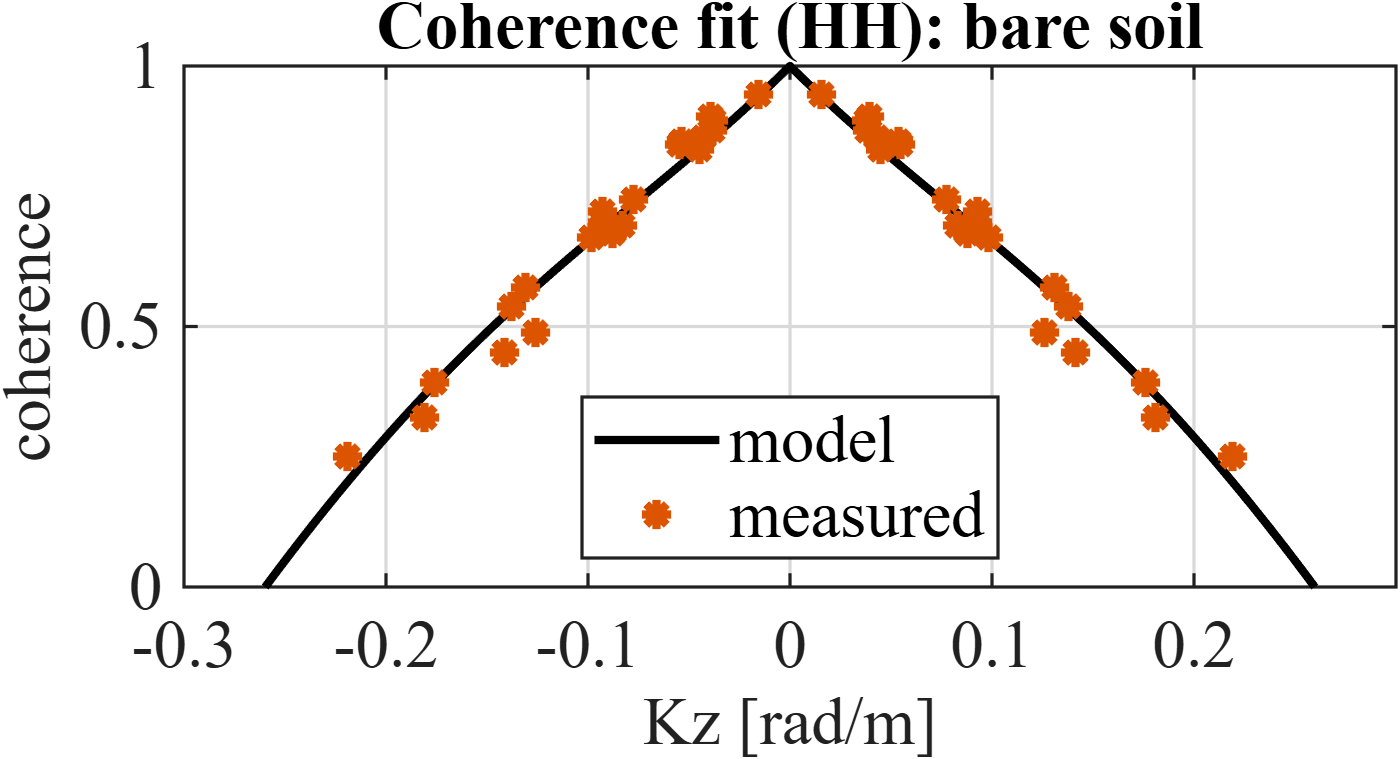}%
\label{fig_fit_coh_bare}}\hfill
\subfloat[]{\includegraphics[width=1.7in]{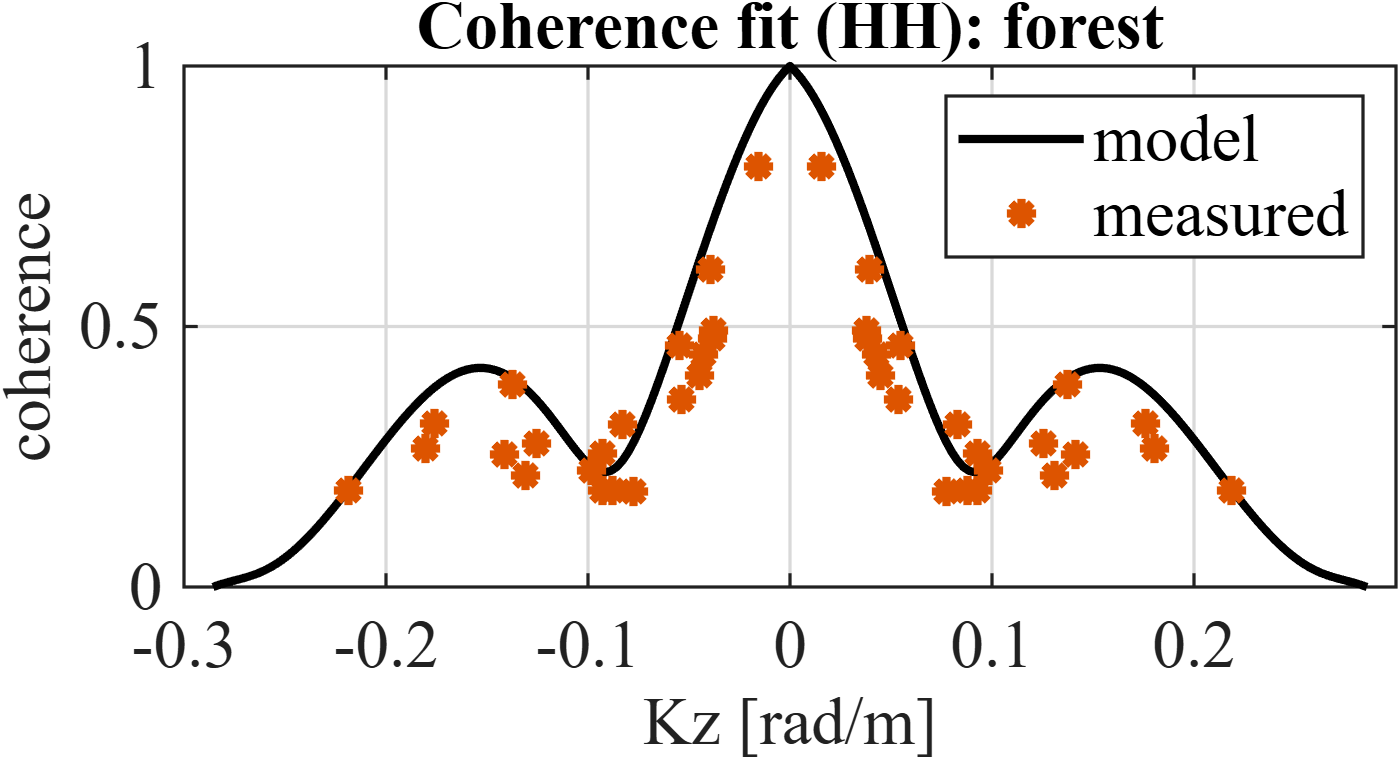}%
\label{fig_fit_coh_forest}}\\
\caption{Terrain-locking results for two representative pixels in the Lopè dataset: bare soil (left) and forest (right). Top row: focused tomograms after PL, with the estimated ground and equivalent-volume positions indicated by vertical lines. Bottom row: measured coherence samples for the available interferograms and the corresponding fitted two-Dirac-delta model, shown as a continuous black line.}
\label{fig:coherence_fit}
\end{figure}

Terrain-locking is then used to estimate the phase-center height through the two-Dirac-delta model described in Section~\ref{sec:TL}. Fig.~\ref{fig:coherence_fit} shows the model fit for two representative pixels, one over bare soil and one over forest. The focused tomographic profiles in the upper row reflect the different scattering conditions: the forested profile extends along the vertical axis because of volumetric scattering, whereas the bare-soil profile is concentrated close to the terrain. The vertical lines identify the estimated ground and equivalent-volume positions relative to the phase center. They coincide over bare soil and are separated in the forested case, as expected. The lower row compares the measured coherences from all interferograms with the corresponding fitted model, shown as a continuous black line.

\begin{figure}[!t]
\centering
\includegraphics[width=2.5in]{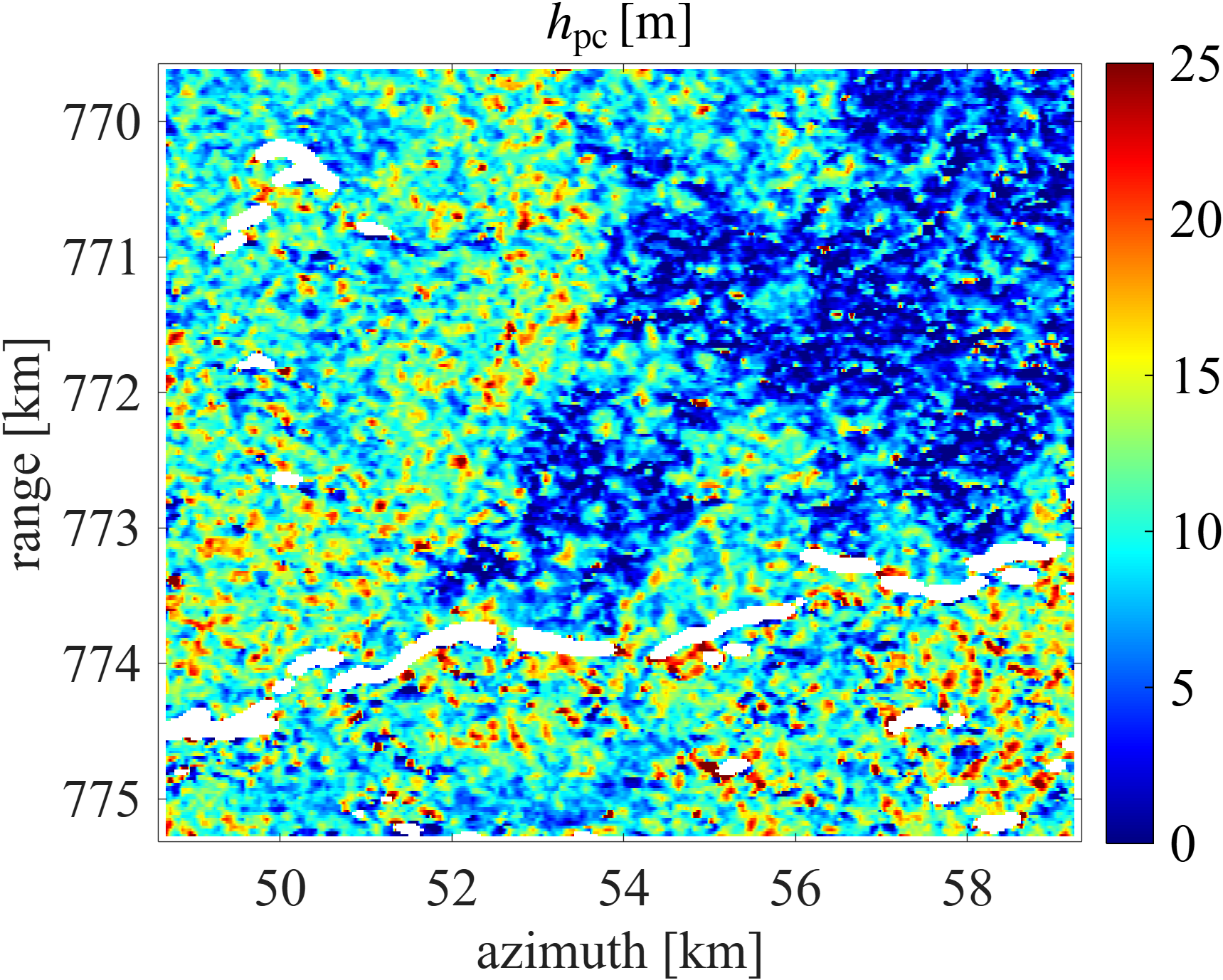}
\caption{Estimated phase-center height for the Lopè site, Gabon.}
\label{fig:Lope_phase_height}
\end{figure}

The estimated phase-center height over the complete scene is shown in Fig.~\ref{fig:Lope_phase_height}. As discussed in Section~\ref{sec_PL}, the phase-center height is close to the mean height of the vertical scattering distribution. At Lopè, it is approximately \(10~\mathrm{m}\), whereas the LiDAR CHM indicates canopy heights of approximately \(40~\mathrm{m}\), as shown in Fig.~\ref{fig_Lope_CHM_lidar}. This is consistent with a substantial contribution from ground and near-ground scattering mechanisms to the P-band HH response. The third coherence matrix in Fig.~\ref{fig_lope_gs}, obtained after terrain-locking, represents the complete GS result in radar coordinates.

\begin{figure}[!t]
\centering
\includegraphics[width=3.0in]{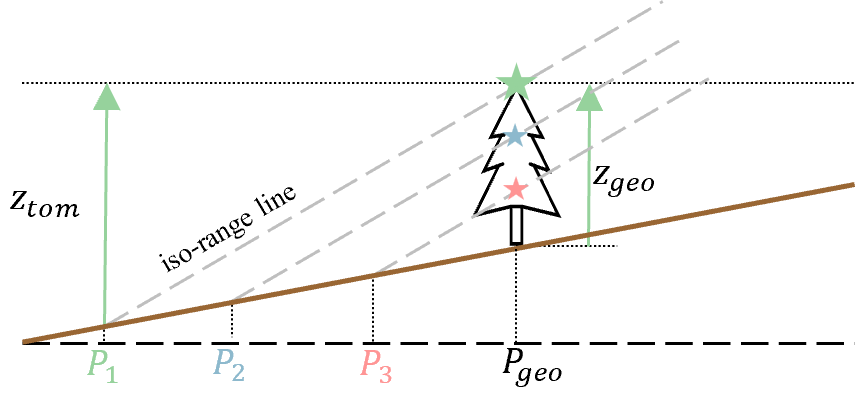}
\caption{Illustration of the SAR geocoding geometry.}
\label{fig:geocoding geometry}
\end{figure}

The tomographic cubes generated at each GS stage are geocoded before comparison with the LiDAR reference data. In SAR coordinates, the vertical axis follows a slanted geometry, as illustrated in Fig.~\ref{fig:geocoding geometry}. The geocoding procedure first determines the georeferenced coordinates of each point, assuming zero height above the reference surface. Each tomographic layer is then interpolated horizontally to compensate for the displacement introduced by the slanted geometry, mapping the points \(P_1\), \(P_2\), and \(P_3\) in Fig.~\ref{fig:geocoding geometry} to the common georeferenced position \(P_{geo}\). This operation produces non-uniform vertical sampling, which is subsequently interpolated onto a uniform vertical grid.

The lower row of Fig.~\ref{fig_lope_gs} shows the resulting geocoded HV tomographic transects. Before GS, the tomogram in Fig.~\ref{fig_Lope_original_tomo} is strongly defocused. After PL, the tomogram in Fig.~\ref{fig_Lope_PL_tomo} becomes well focused but remains referenced to the phase-center height rather than to the terrain. The complete GS result in Fig.~\ref{fig_Lope_tomo_GS} is instead referenced to the terrain and shows good agreement with the filtered LiDAR CHM.

The LiDAR CHM was acquired during an airborne campaign in 2016, approximately one decade before the BIOMASS data. The overall agreement suggests that forest structure remained largely stable over the analyzed region, while minor discrepancies may be attributed to temporal changes and retrieval errors.

\begin{figure}[!b]
\centering
\subfloat[]{\includegraphics[width=3.5in]{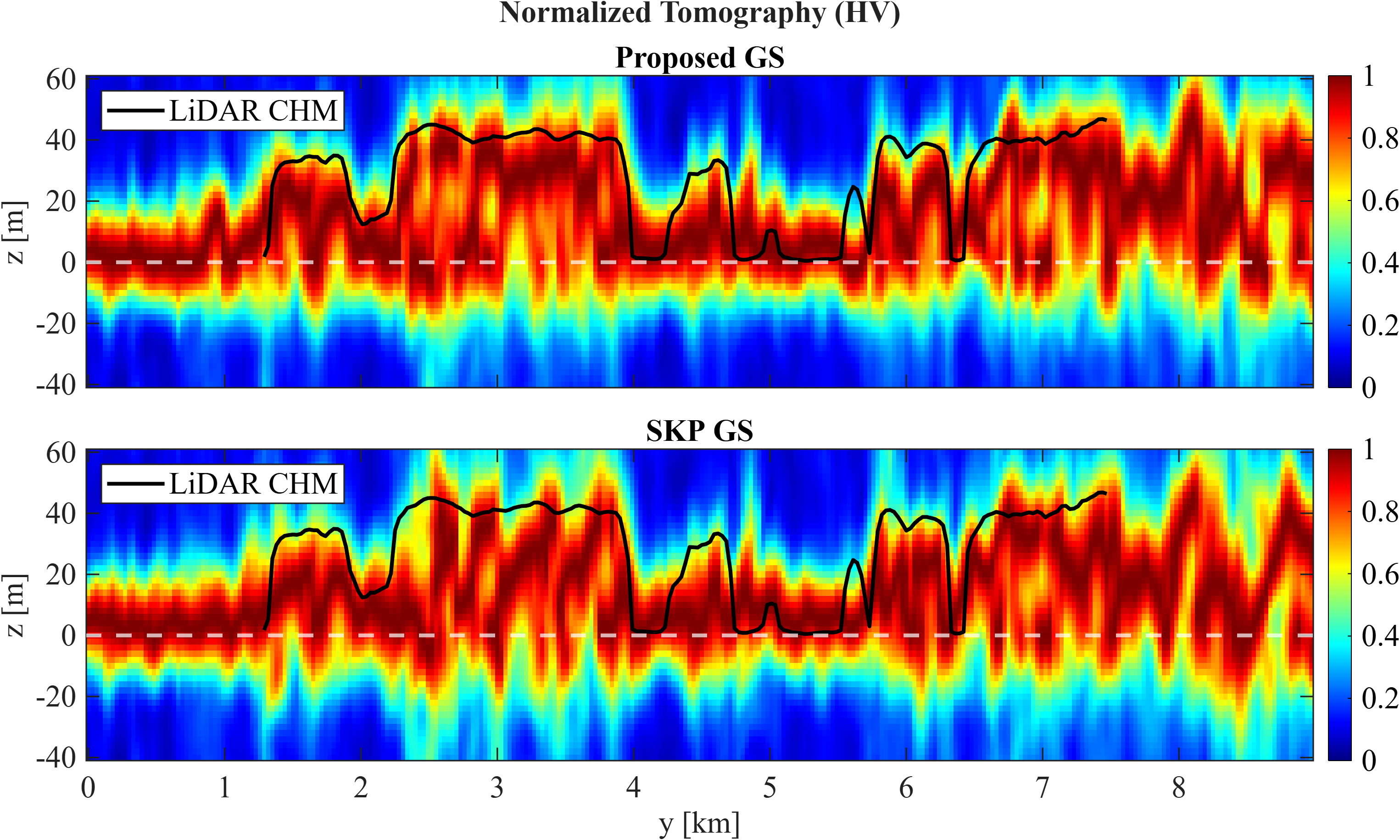}%
\label{fig_tomo_lope}}\\
\subfloat[]{\includegraphics[width=2.5in]{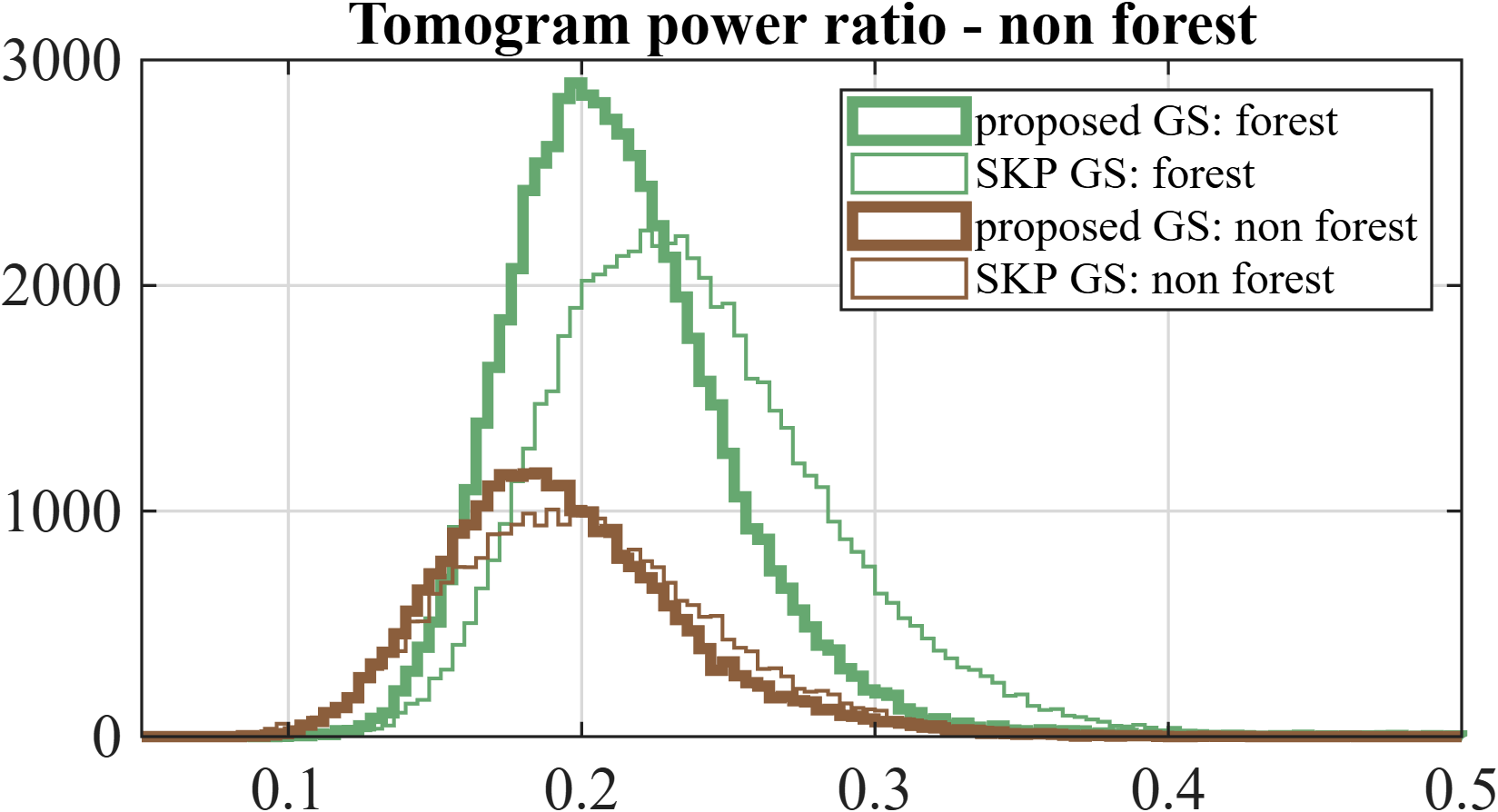}%
\label{fig_power_ratio}}
\caption{Comparison between the proposed GS procedure and SKP. (a) Tomographic transects at \(x=4.5~\mathrm{km}\): top, proposed GS; bottom, SKP-based GS. The LiDAR CHM profile is superimposed. (b) Ratio between the tomographic power reconstructed below the ground, at \(z<-10~\mathrm{m}\), and power reconstructed between \(-10~\mathrm{m}\) and \(50~\mathrm{m}\).}
\label{fig_tomo_GS}
\end{figure}
\begin{figure*}[!b]
\centering
\subfloat[Lopè]{\includegraphics[width=1.35in]{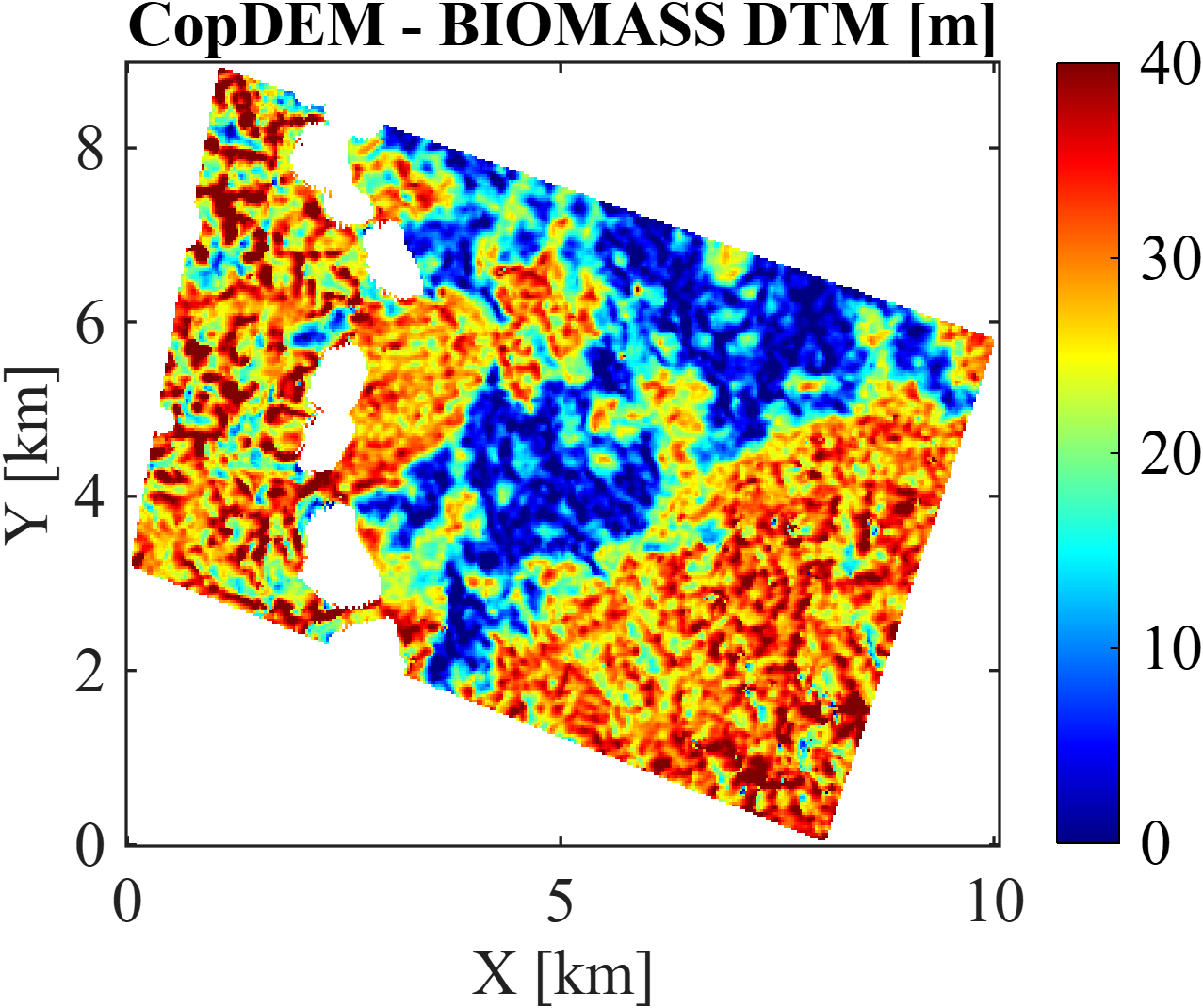}%
\label{fig_res_Lope_biomass}} \hfill
\subfloat[Luki]{\includegraphics[width=1.35in]{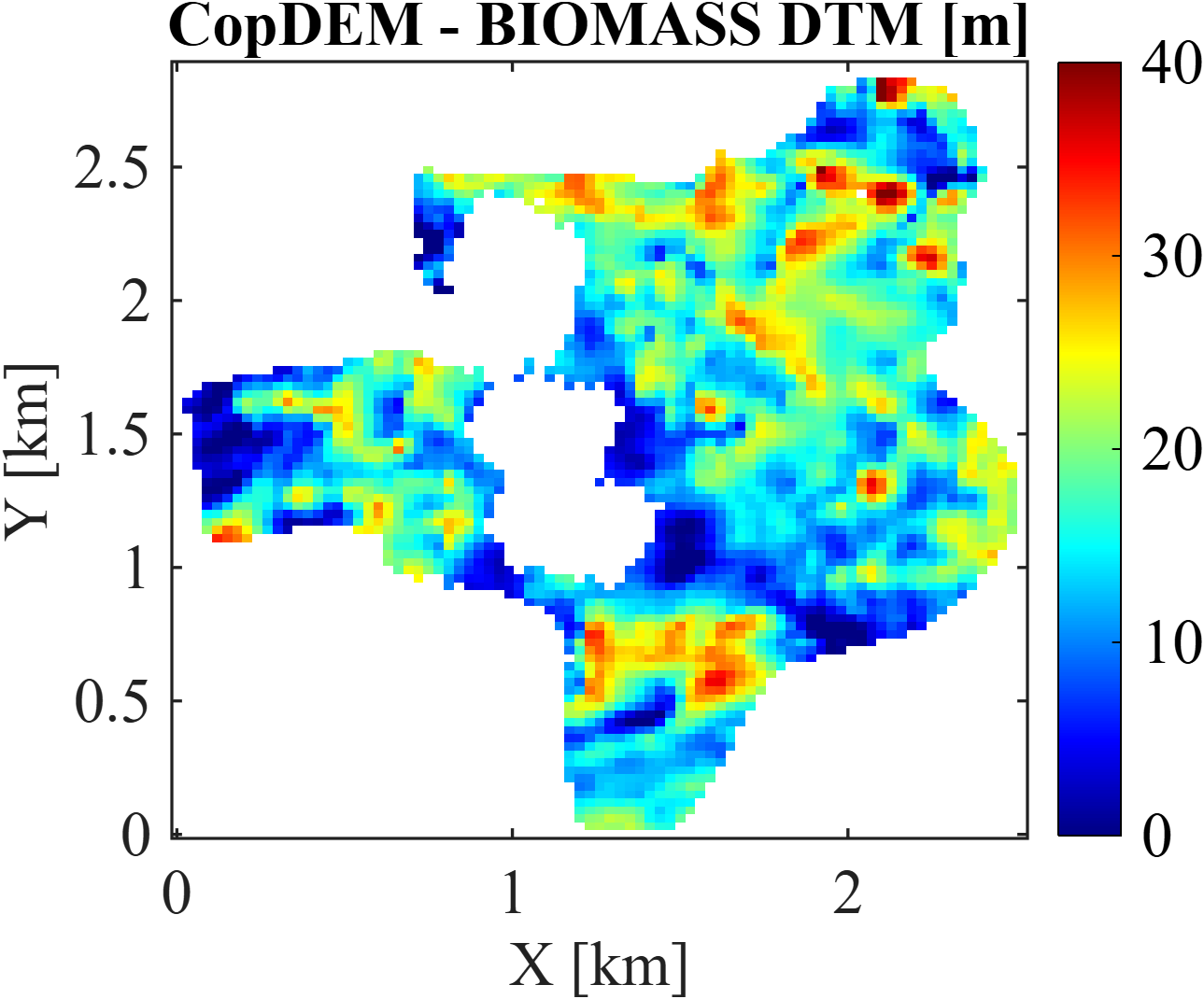}%
\label{fig_res_luki_biomass}} \hfill
\subfloat[Nova Xavantina]{\includegraphics[width=1.35in]{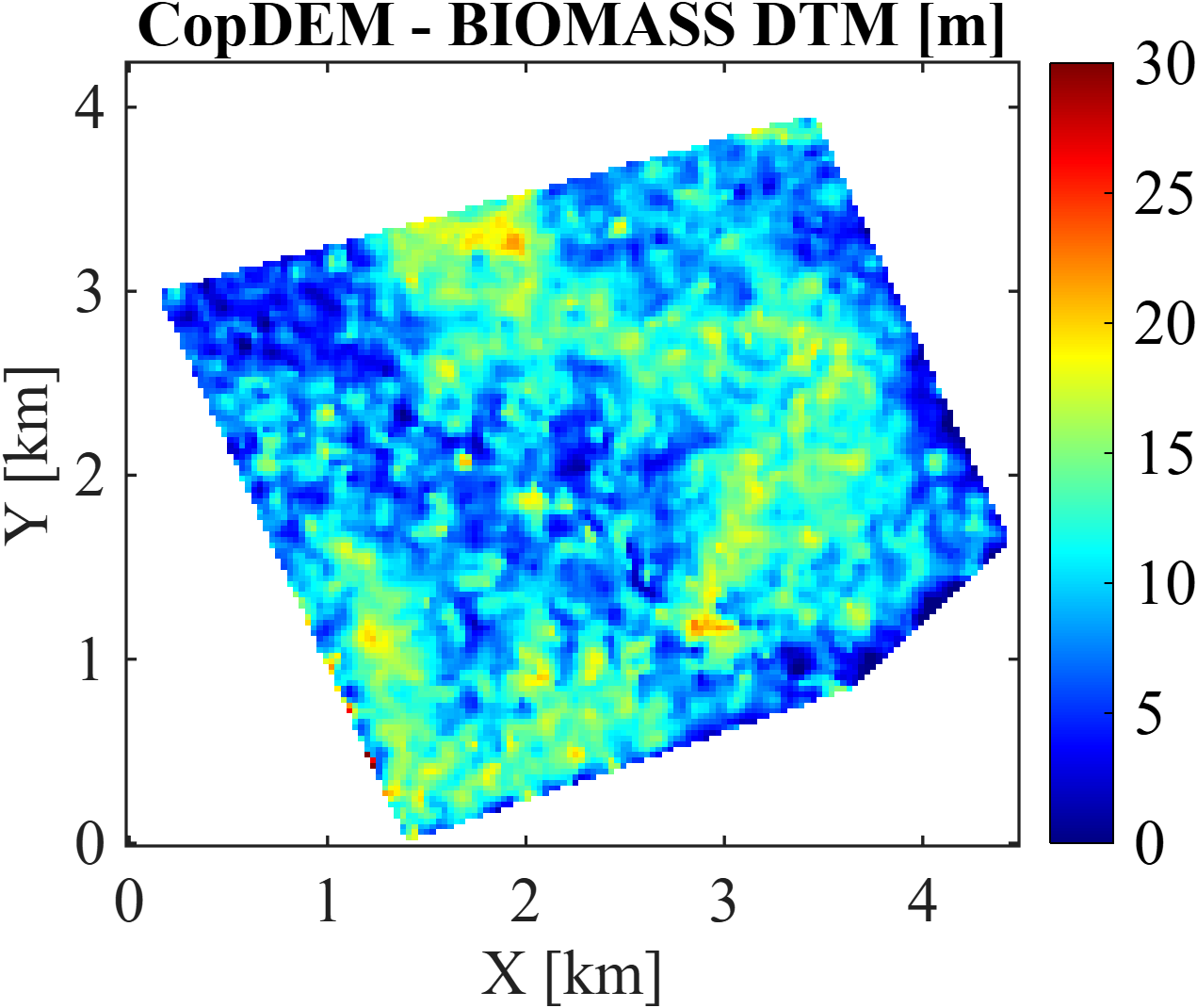}%
\label{fig_res_Nova_Xavantina2_biomass}}\hfill
\subfloat[Caetetus]{\includegraphics[width=1.35in]{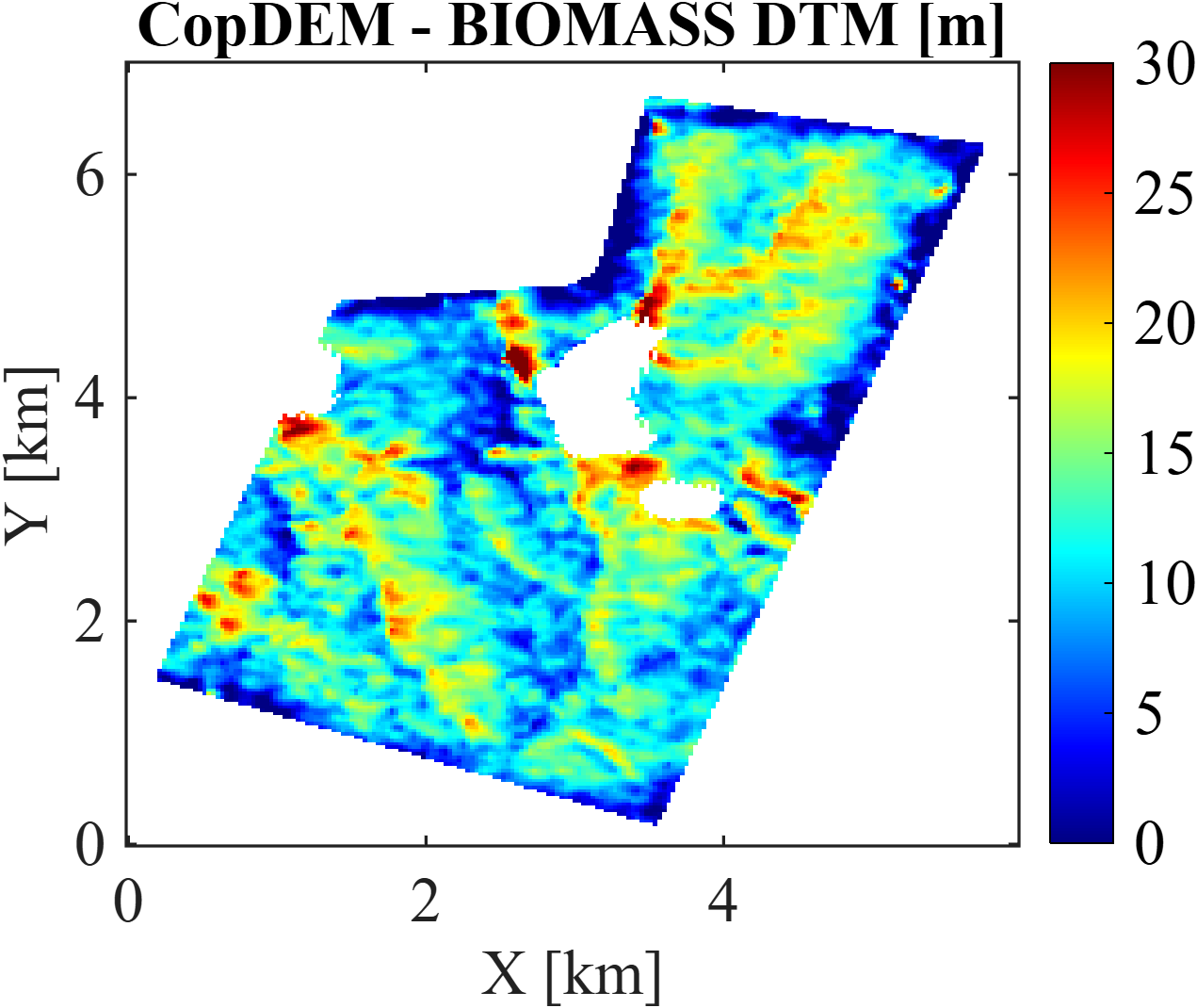}%
\label{fig_res_Caetetus_biomass}} \hfill
\subfloat[Peruaçu]{\includegraphics[width=1.35in]{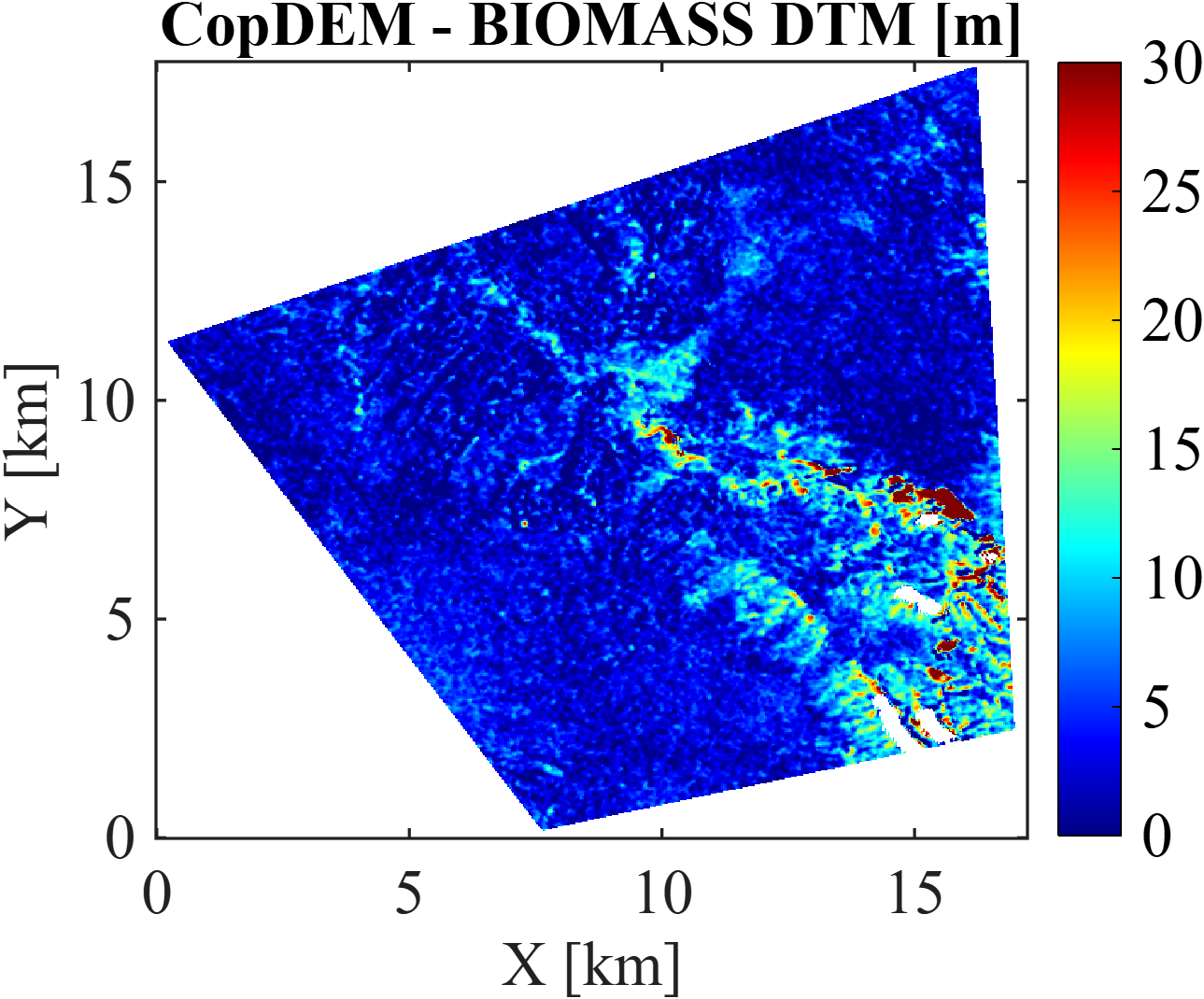}%
\label{fig_res_Paracu_biomass}}\\
\subfloat[]{\includegraphics[width=1.35in]{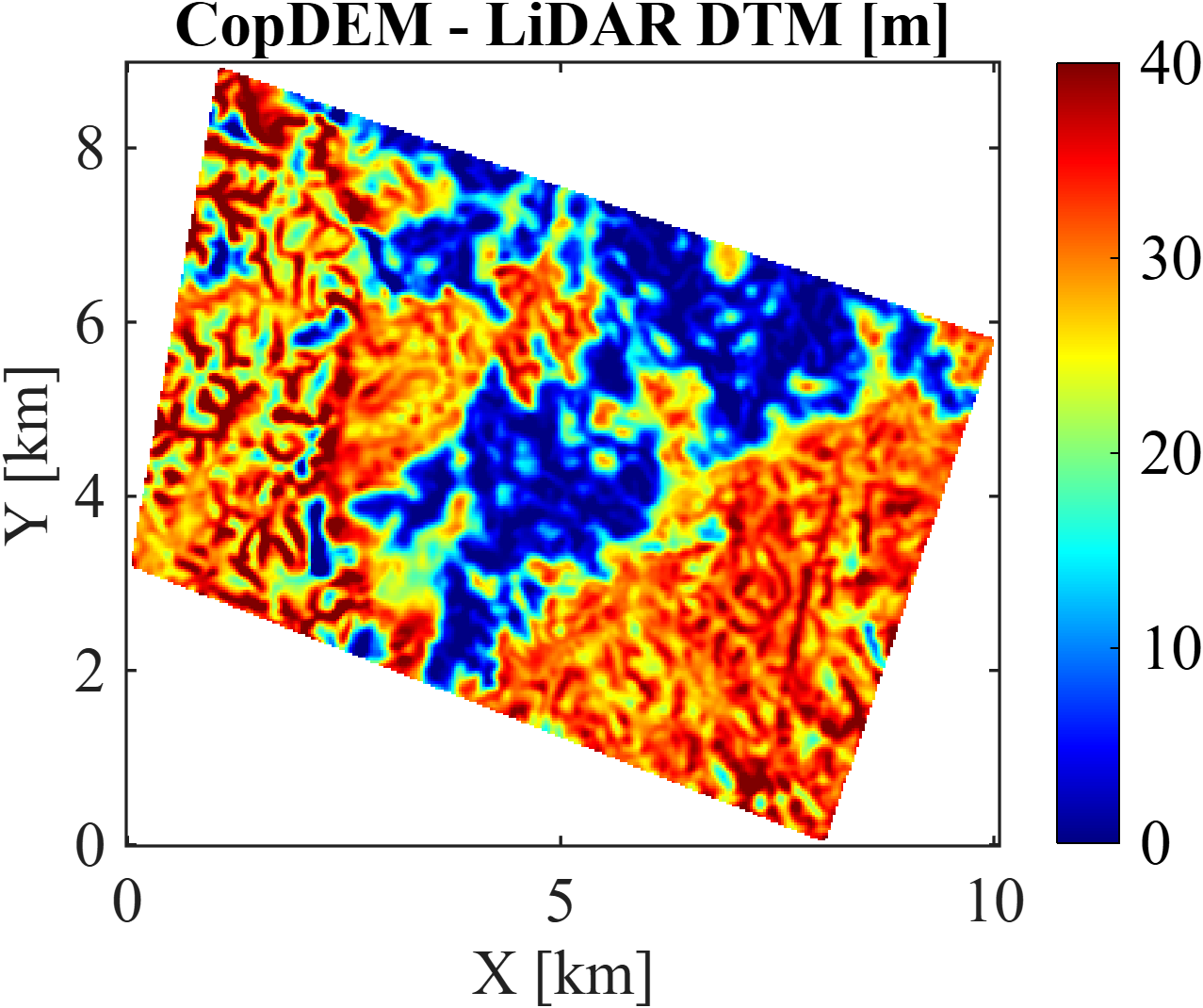}%
\label{fig_res_Lope_lidar}}\hfill
\subfloat[]{\includegraphics[width=1.35in]{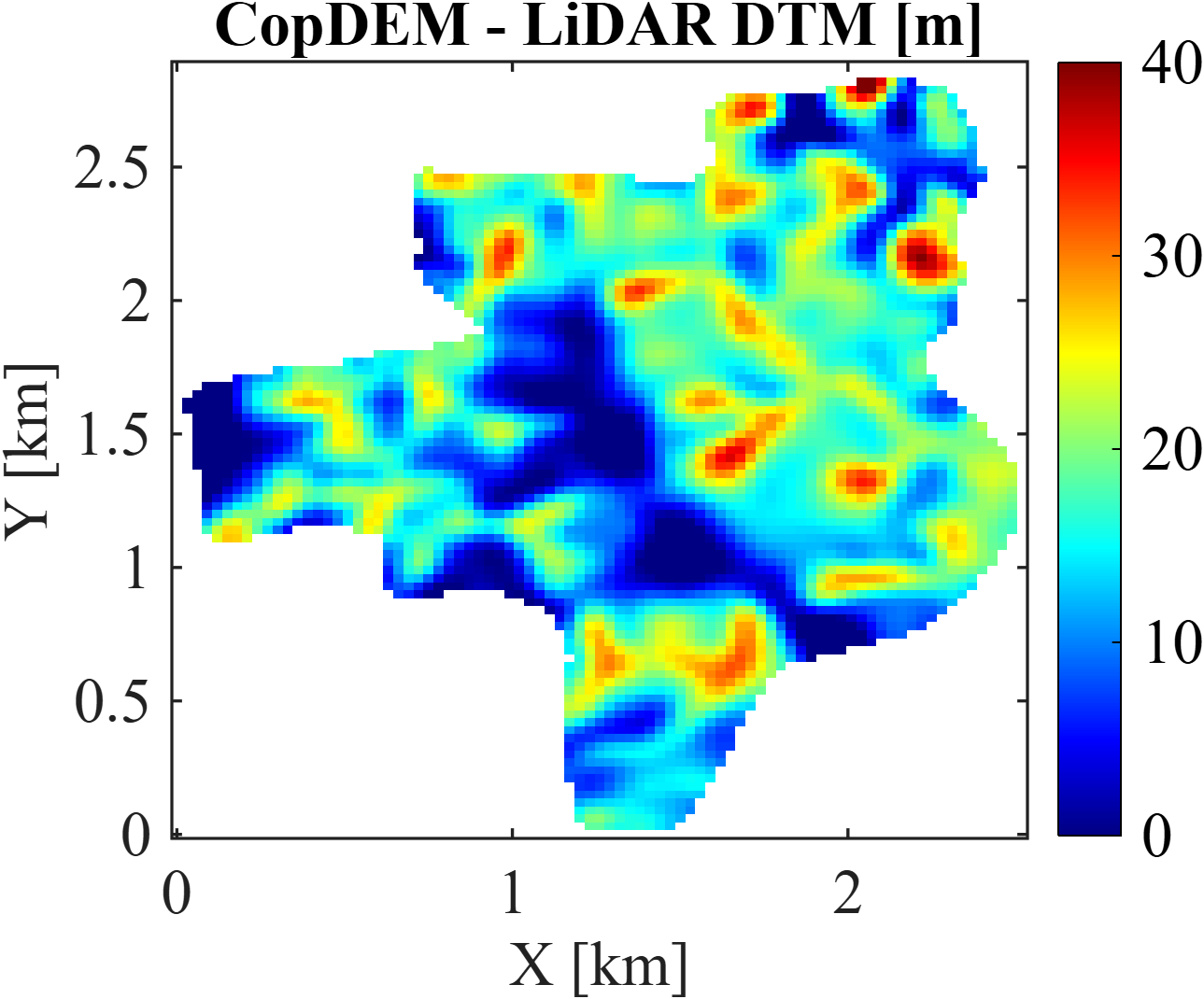}%
\label{fig_res_luki_lidar}}\hfill
\subfloat[]{\includegraphics[width=1.35in]{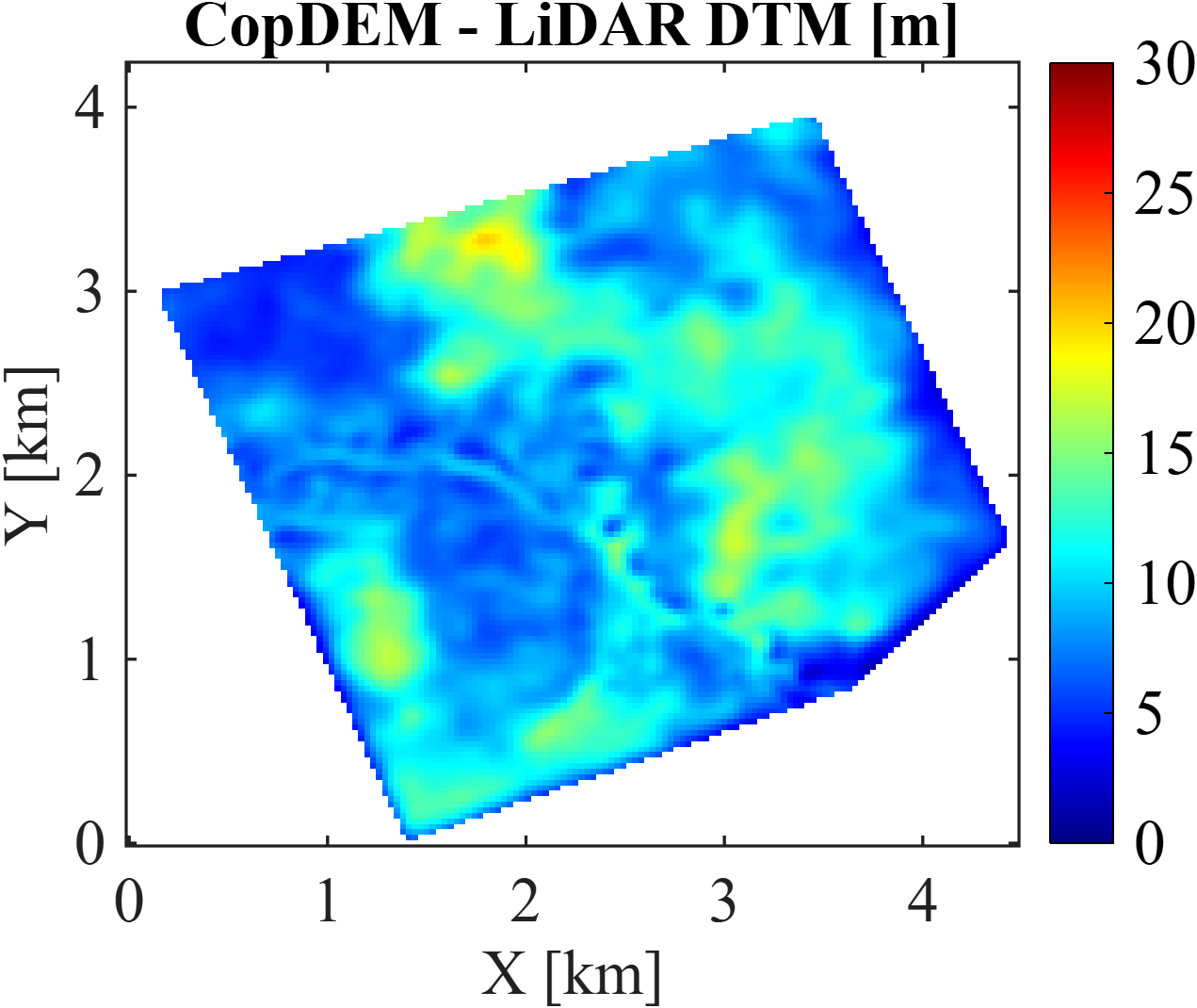}%
\label{fig_res_Nova_Xavantina2_lidar}}\hfill
\subfloat[]{\includegraphics[width=1.35in]{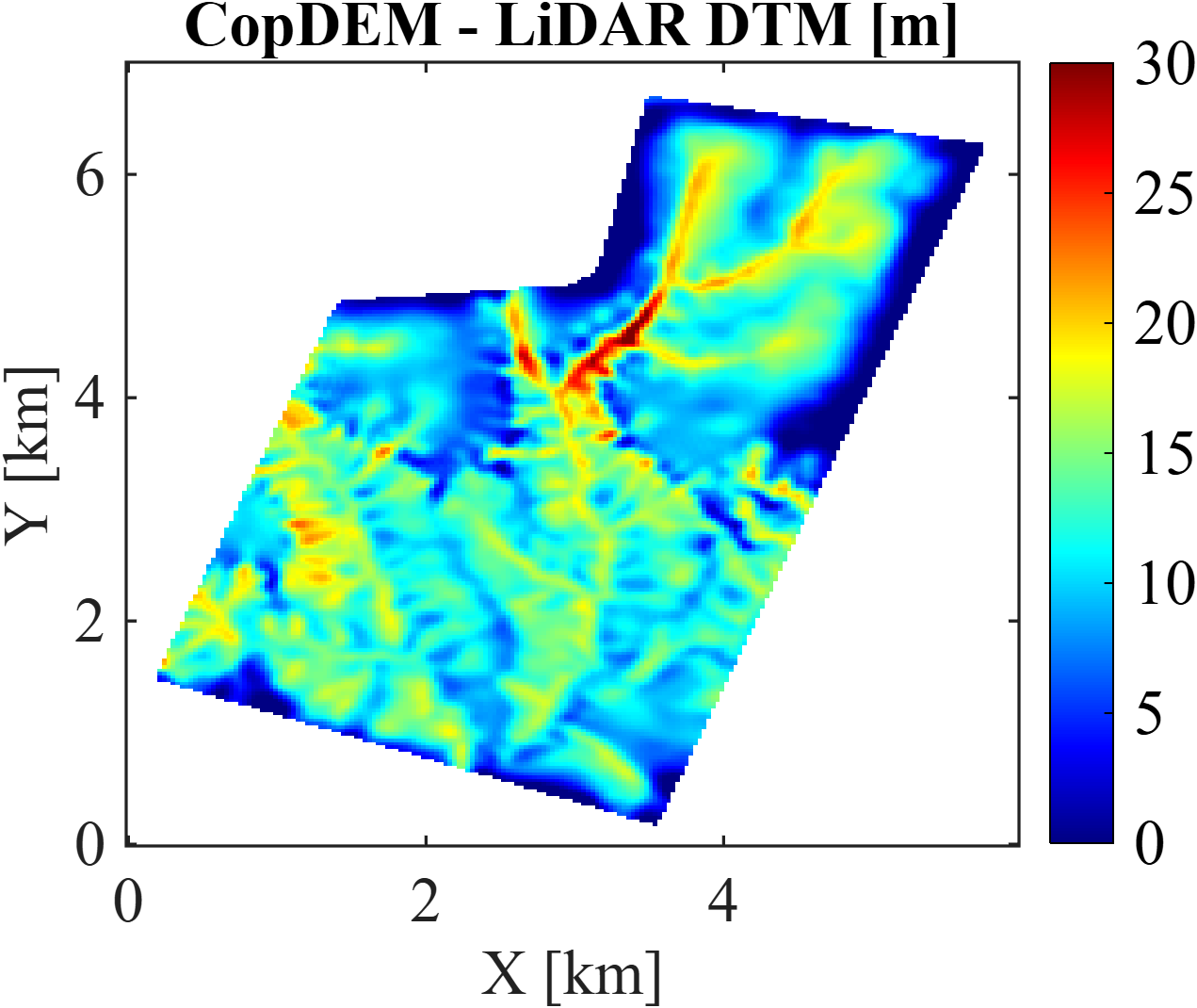}%
\label{fig_res_Caetetus_lidar}}\hfill
\subfloat[]{\includegraphics[width=1.35in]{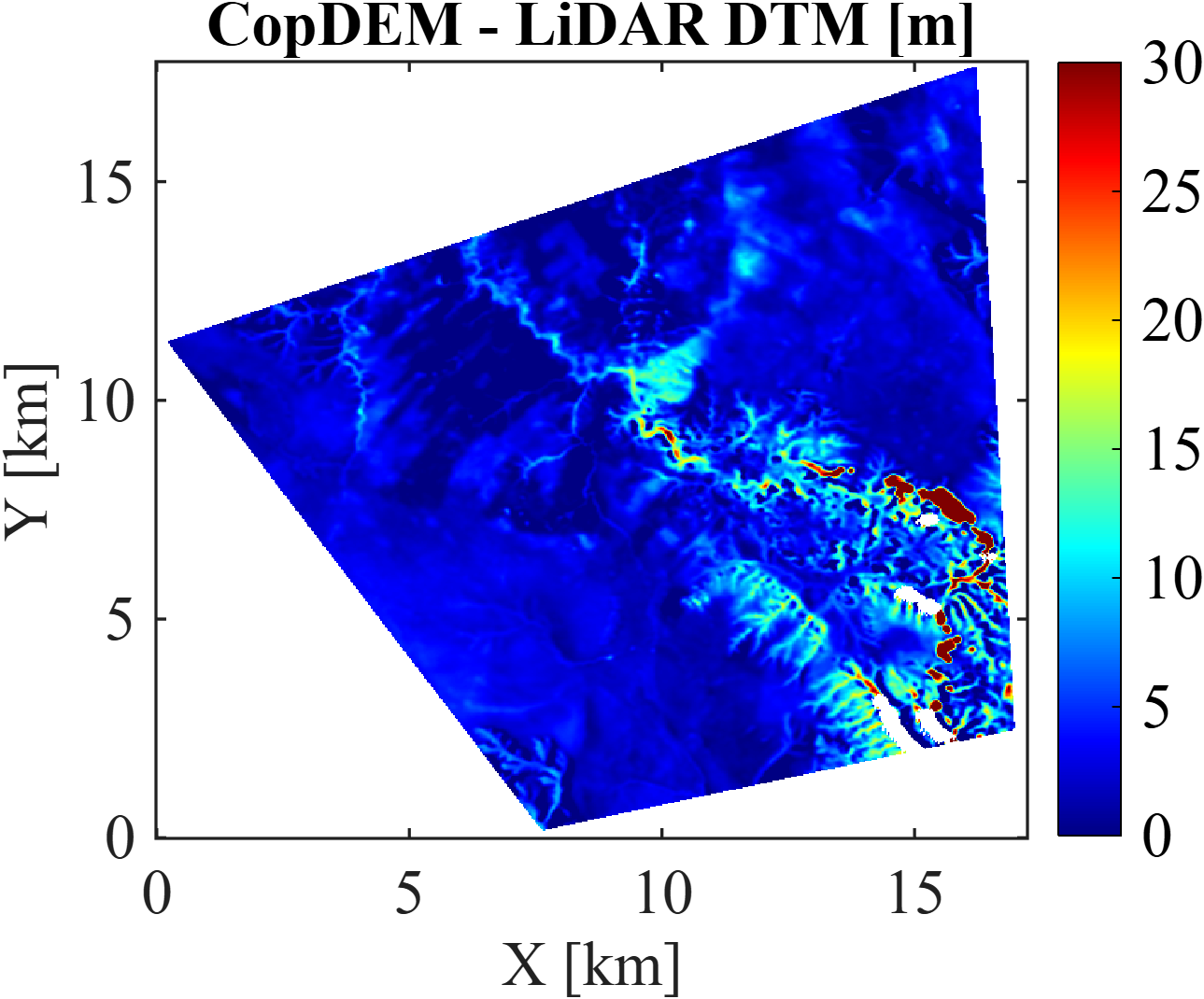}%
\label{fig_res_Paracu_ref}}\\
\subfloat[]{\includegraphics[width=1.35in]{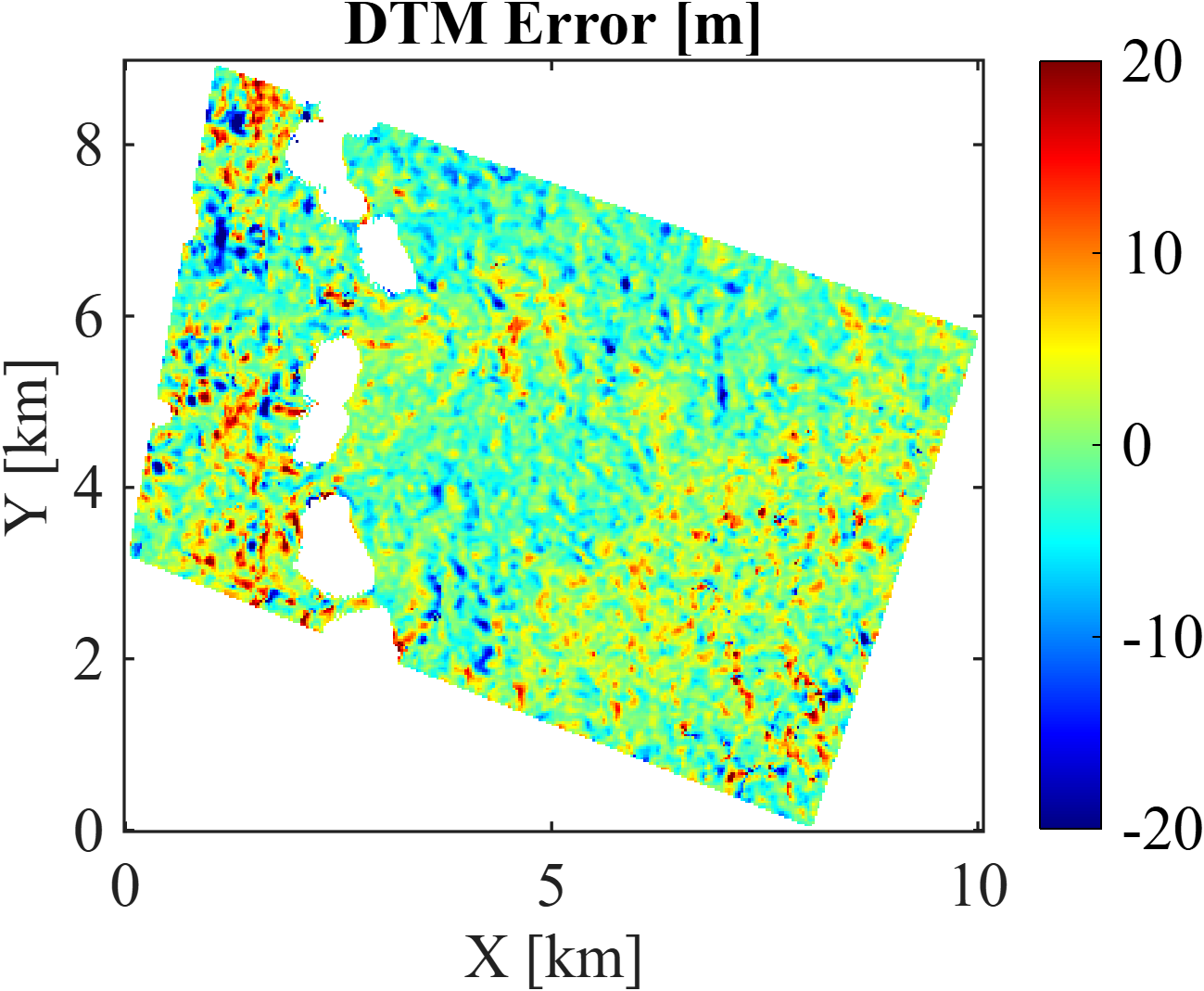}%
\label{fig_res_Lope_dtm}}\hfill
\subfloat[]{\includegraphics[width=1.35in]{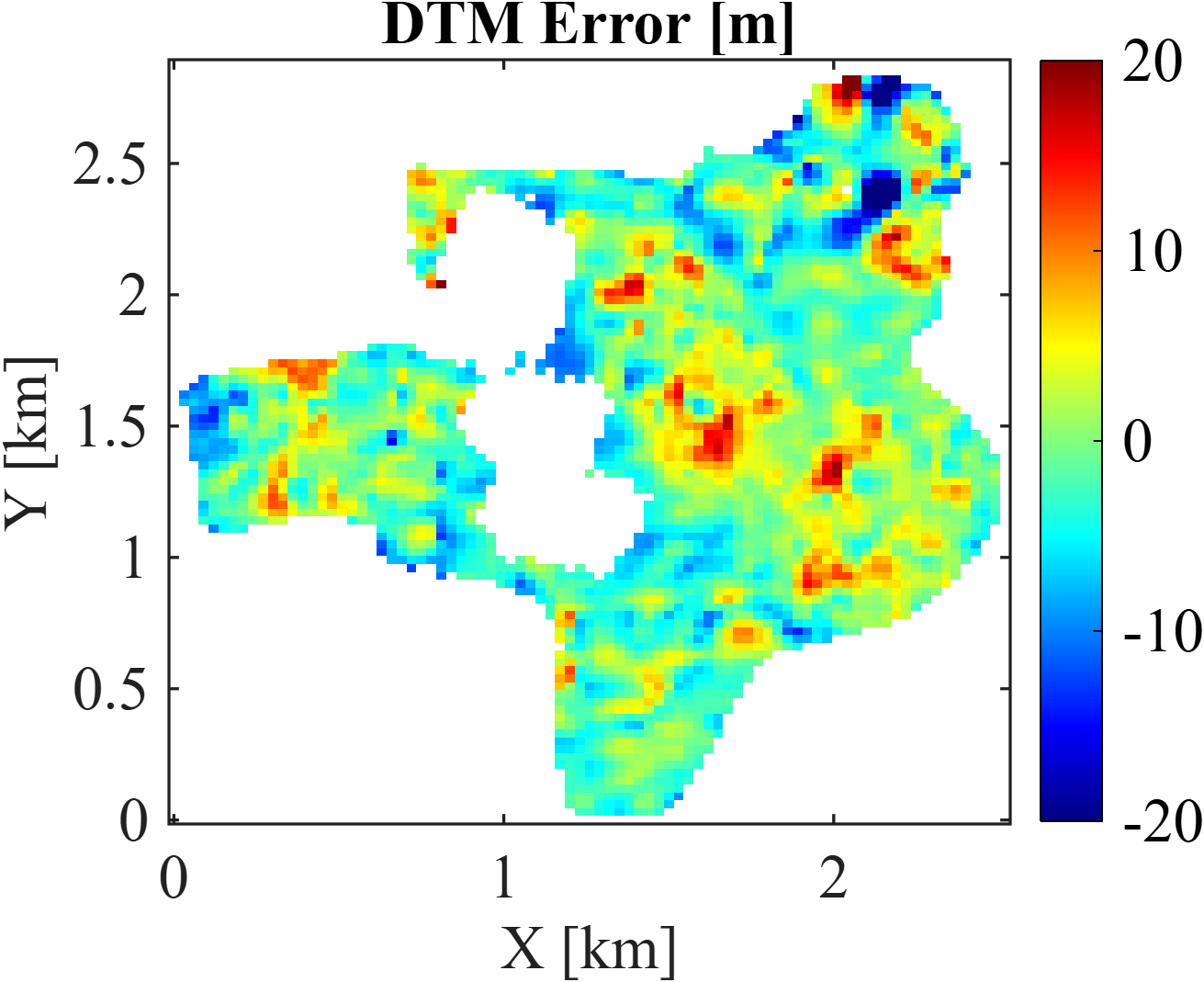}%
\label{fig_res_luki_dtm}}\hfill
\subfloat[]{\includegraphics[width=1.35in]{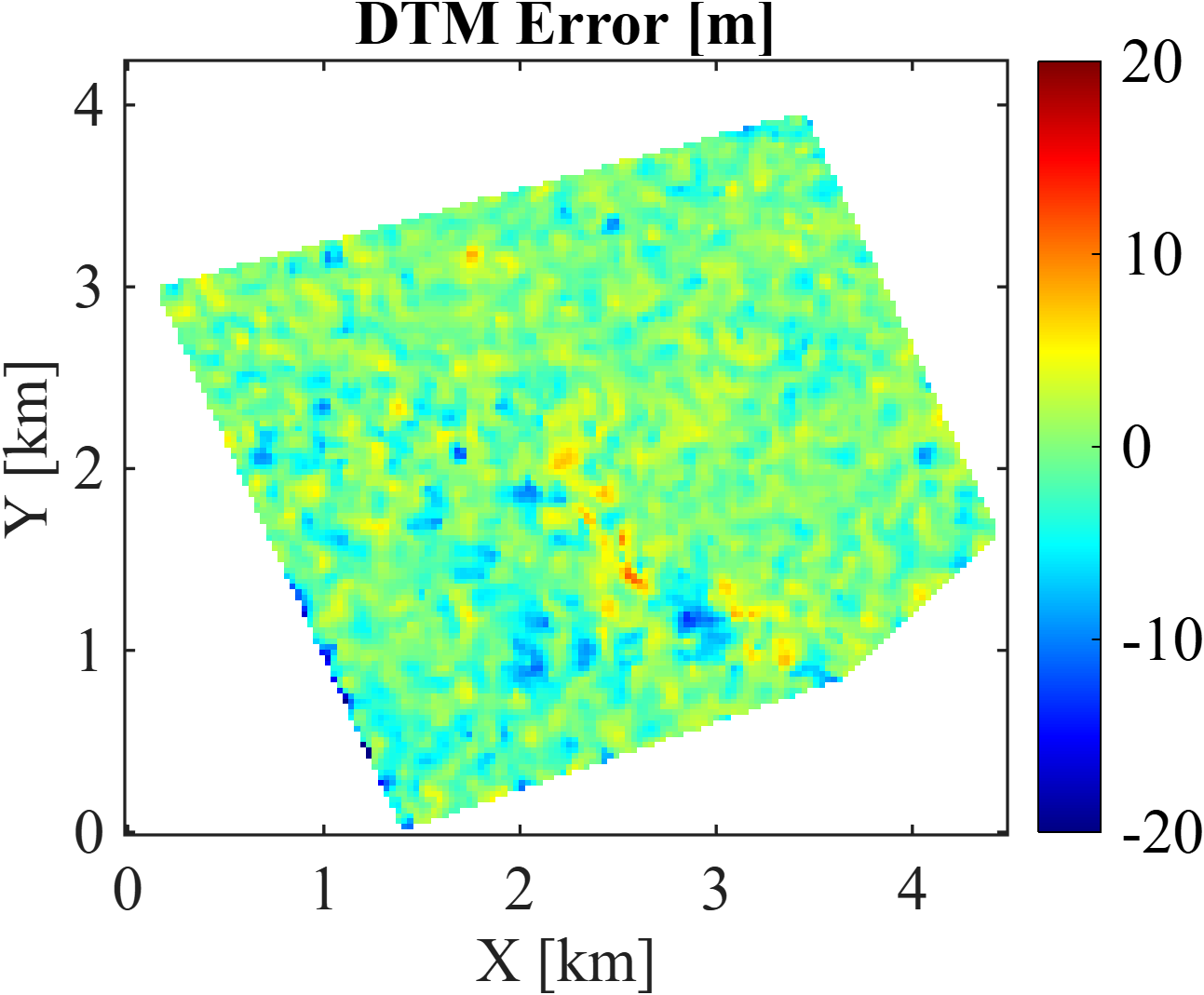}%
\label{fig_res_Nova_Xavantina2_dtm}}\hfill
\subfloat[]{\includegraphics[width=1.35in]{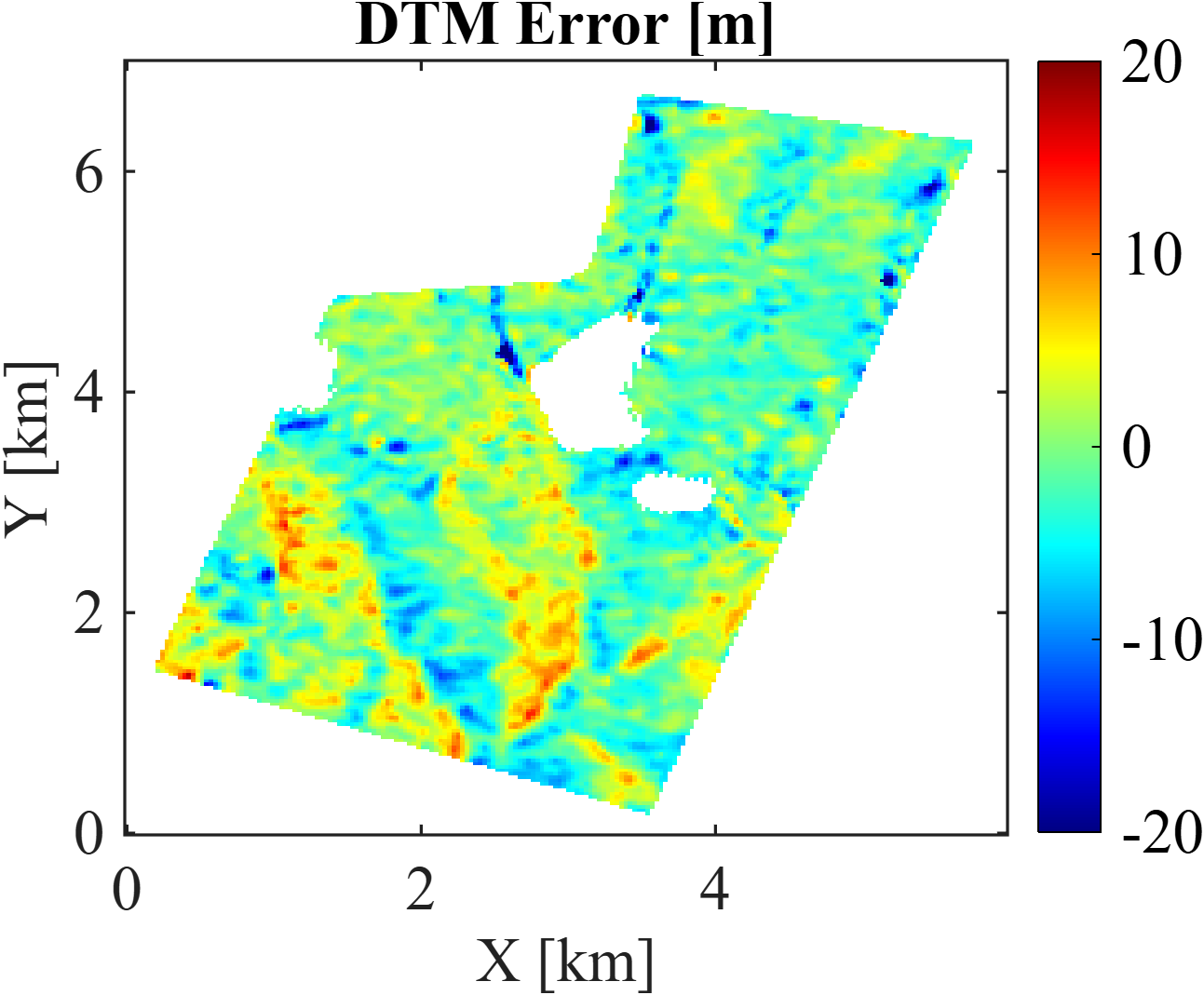}%
\label{fig_res_Caetetus_dtm}}\hfill
\subfloat[]{\includegraphics[width=1.35in]{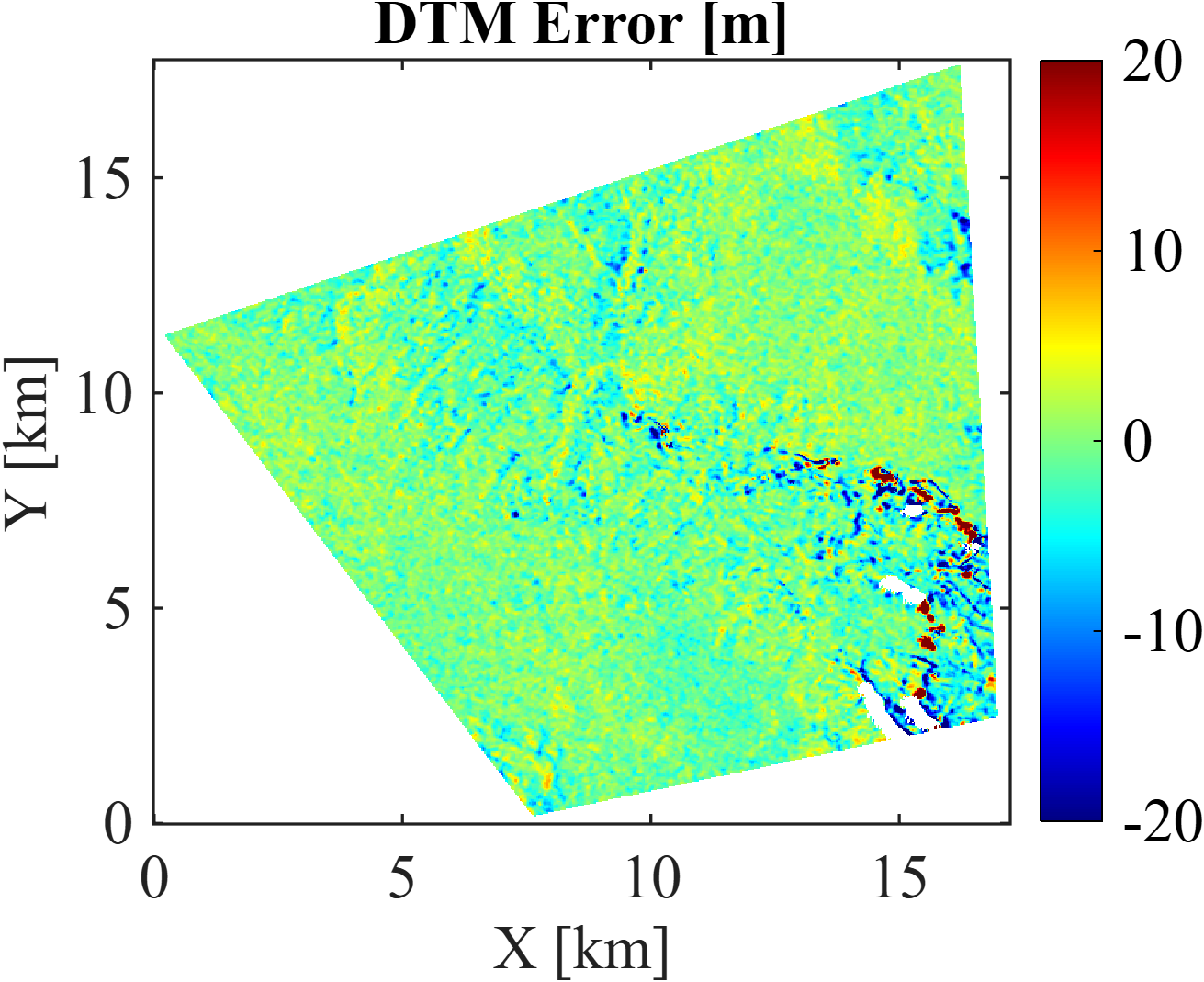}%
\label{fig_res_Paracu_dtm}}
\caption{BIOMASS DTM results for the five test sites, organized by columns. Top row: Copernicus DEM minus BIOMASS DTM. Middle row: Copernicus DEM minus LiDAR DTM. Bottom row: signed DTM error, computed as BIOMASS DTM minus LiDAR DTM.}
\label{fig_results_DTM}
\end{figure*}
\subsubsection{Comparison with SKP}

A tomographic transect at the constant coordinate \(x=4.5~\mathrm{km}\) is shown in the upper panel of Fig.~\ref{fig_tomo_lope}, together with the corresponding LiDAR CHM profile. The tomographic response follows the shape of the CHM, indicating that the proposed GS procedure correctly aligns the stack to the terrain and preserves the vertical forest structure.

The lower panel of Fig.~\ref{fig_tomo_lope} shows the same transect obtained using GS based on SKP. Although the overall tomographic profile remains similar, the SKP result is slightly noisier and shows stronger defocusing. These differences lead to a weaker agreement with the CHM profile.

A further comparison between the proposed GS procedure and SKP is provided in Fig.~\ref{fig_power_ratio}. The analysis evaluates the tomographic focusing quality by measuring the ratio between the power reconstructed below the ground and the power reconstructed above the ground:
\begin{equation}
    PR(x,y) =
    \frac{
    \int_{z=-40}^{z=-10} T(x,y,z)\,dz
    }{
    \int_{z=-10}^{z=50} T(x,y,z)\,dz
    },
\end{equation}
where \(T(x,y,z)\) is the tomographic power. After ground steering, the tomographic power is expected to be concentrated above the terrain, since no significant penetration is expected below the ground in the observed regions. A low value of \(PR(x,y)\) therefore indicates accurate ground referencing and good tomographic focusing.

The power-ratio results are evaluated separately over forested and non-forested areas. Over non-forested areas, the proposed GS procedure and SKP show similar behavior. Over forested areas, however, SKP tends to reconstruct a larger fraction of the power below the terrain. This effect indicates imperfect ground alignment and residual defocusing of the tomogram. The results therefore show that the proposed combination of PL and terrain-locking, based on the two-Dirac-delta model, provides improved GS performance with respect to SKP over dense forest.
\begin{figure*}[!t]
\centering
\subfloat[Lopè]{\includegraphics[width=1.35in]{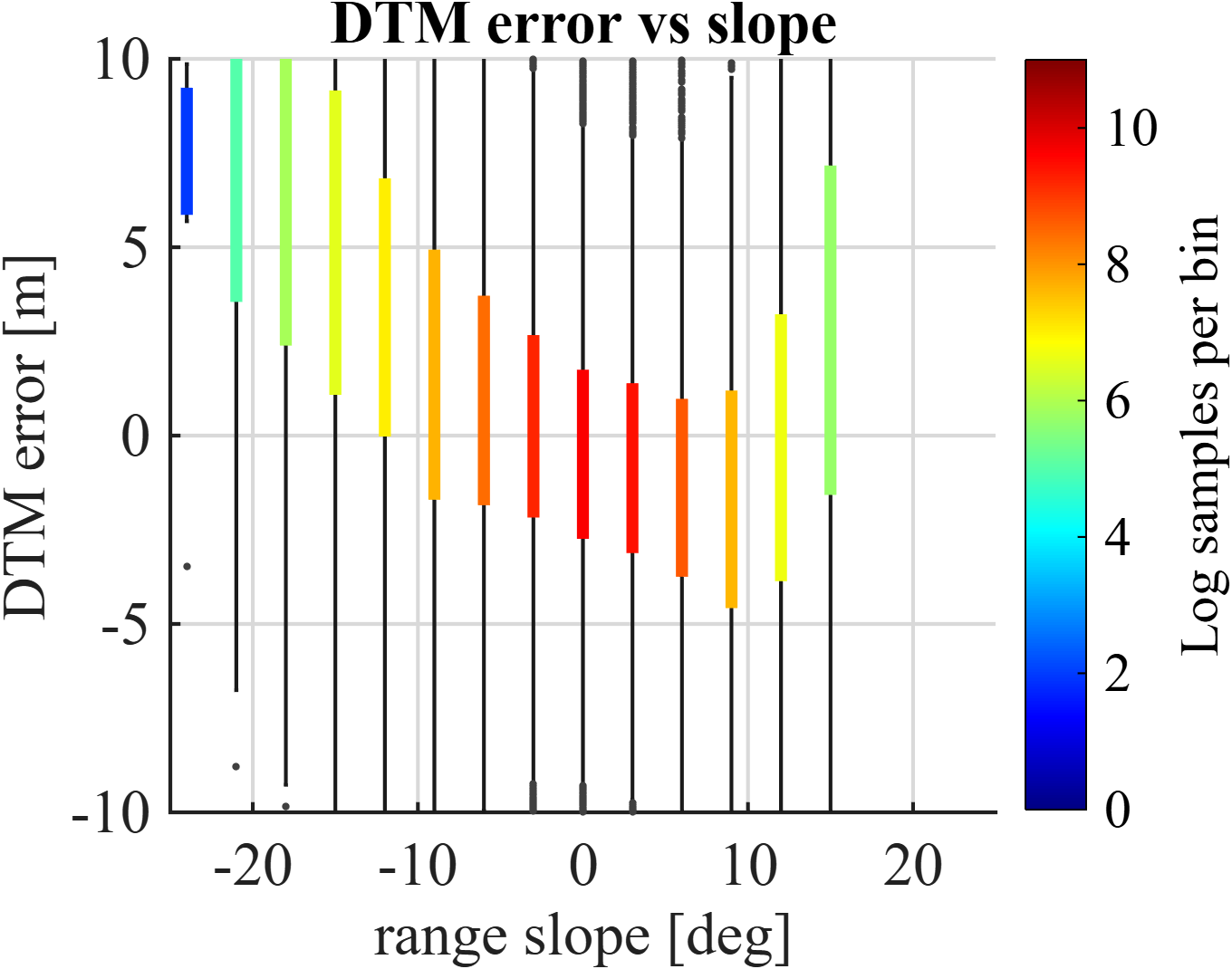}%
\label{fig_res_lope_slope}} \hfill
\subfloat[Luki]{\includegraphics[width=1.35in]{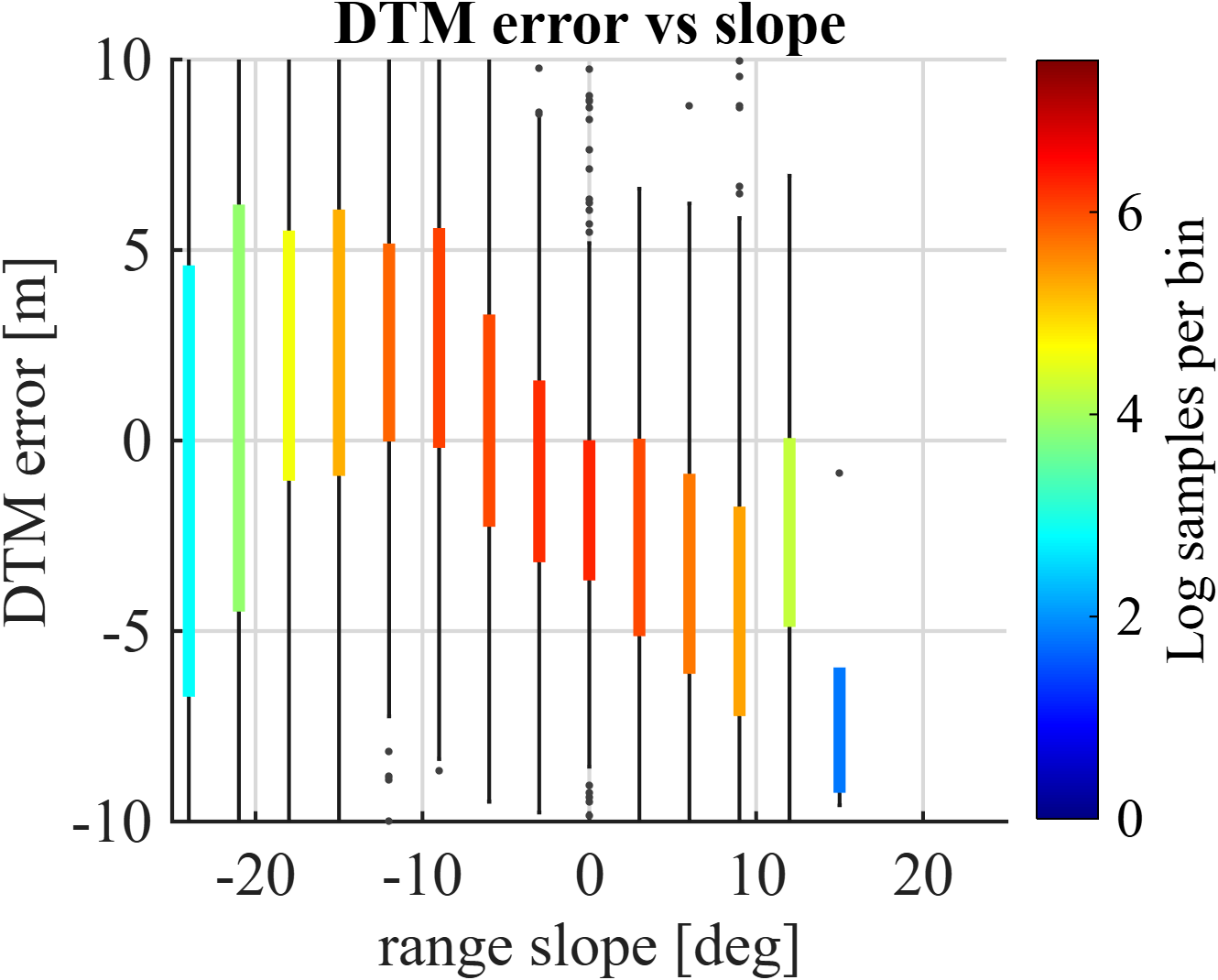}%
\label{fig_res_luki_slope}} \hfill
\subfloat[Nova Xavantina]{\includegraphics[width=1.35in]{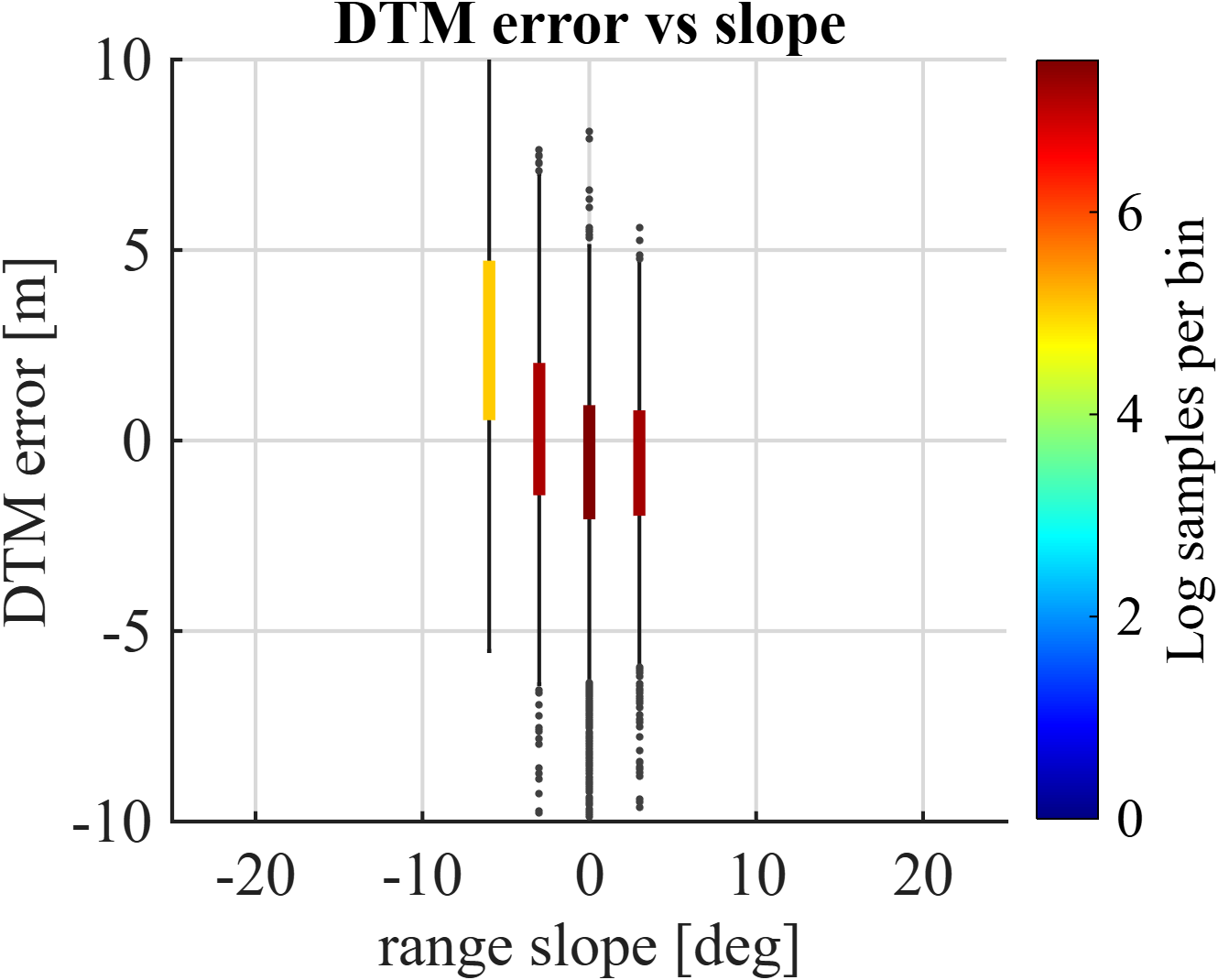}%
\label{fig_res_xavantina_slope}} \hfill
\subfloat[Caetetus]{\includegraphics[width=1.35in]{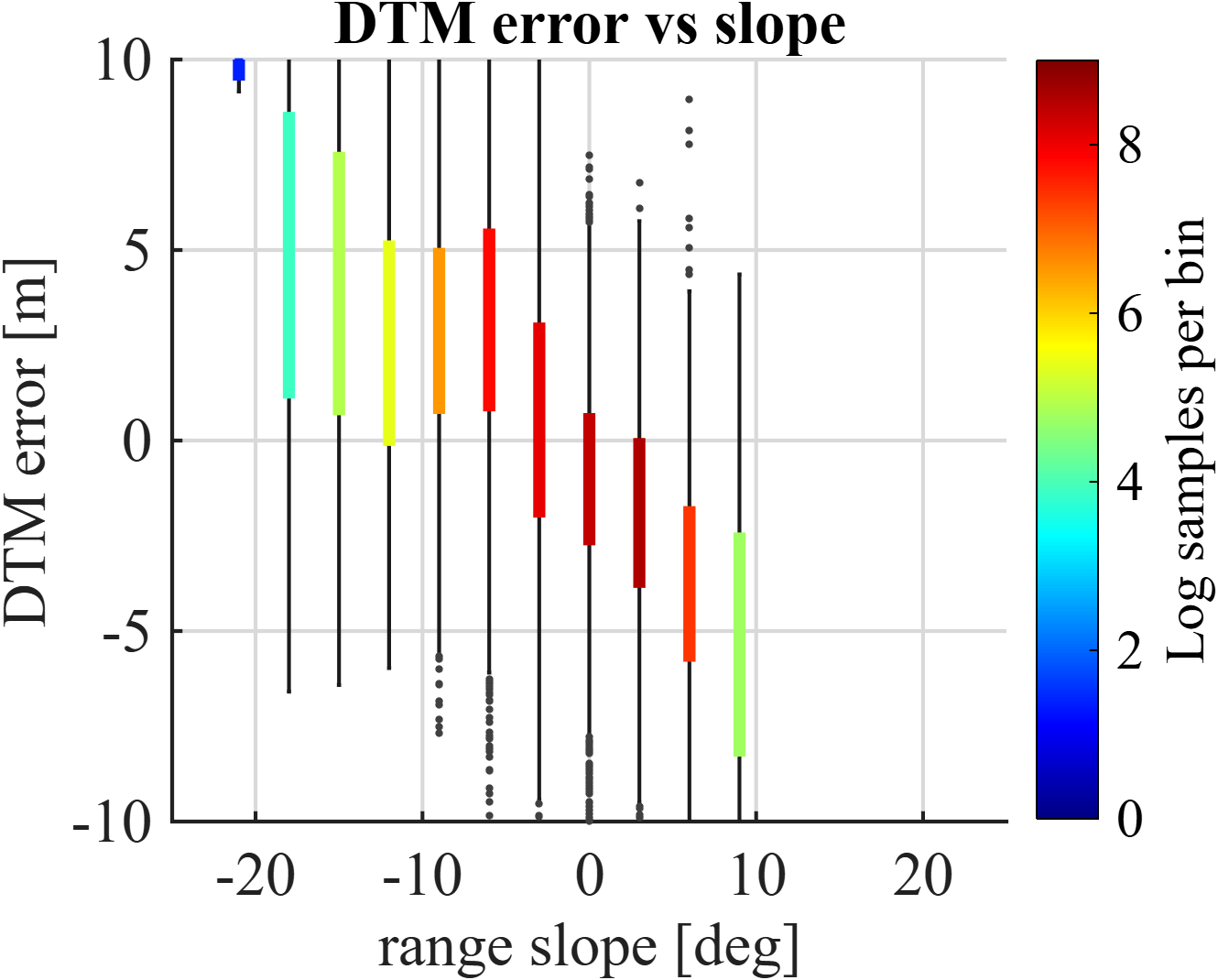}%
\label{fig_res_Caetetus_slope}} \hfill
\subfloat[Peruaçu]{\includegraphics[width=1.35in]{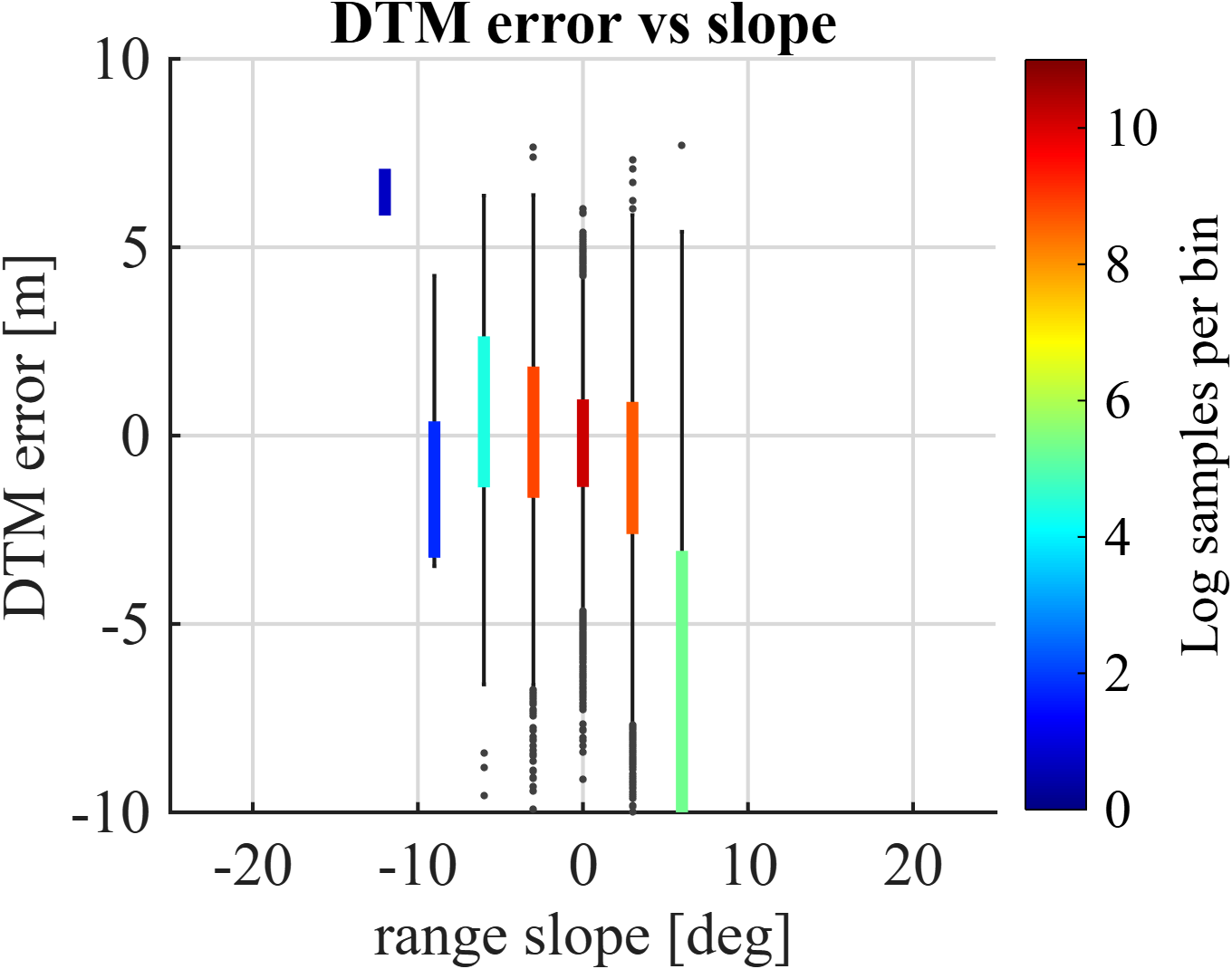}%
\label{fig_res_Paracu_slope}}
\caption{Signed BIOMASS DTM error with respect to the LiDAR DTM as a function of range slope. The bins correspond to the lower and upper quartiles, while their color represents the number of samples on a logarithmic scale.}
\label{fig_results_slope}
\end{figure*}
\subsection{Small-scale DTM estimation results}
The GS phases were used to estimate DTMs over limited areas, where the residual ionospheric contribution can be separated through the local interpolation procedure described in Section~\ref{sec:DTM}. However, residual range--azimuth misregistrations were identified for some of the resulting DTM products. To obtain the performance presented here, the corresponding \(\widetilde{h}_t\) maps were translated by a site-specific constant range/azimuth offset before geocoding. This correction consists of a single rigid shift applied to the complete map; no spatially varying adjustment or modification of the interferometric data was introduced.

Such offsets may arise from a residual displacement of the complete stack, for example due to uncompensated ionospheric effects in the reference acquisition or other geolocation errors. Because the displacement is common to all acquisitions, its impact on the interferometric phases is expected to be limited. The investigation and correction of these residual geolocation errors are outside the scope of this work.

Fig.~\ref{fig_results_DTM} shows the DTM results for the five test sites. The top row presents the difference between the Copernicus DEM and the BIOMASS-derived DTM, while the middle row shows the corresponding difference between the Copernicus DEM and the LiDAR DTM. Both quantities are close to zero over bare-soil areas and positive over forests, where the Copernicus DEM is generally associated with a phase center above the terrain. The bottom row shows the signed DTM error, computed as the difference between the BIOMASS and LiDAR DTMs.

The DTM accuracy statistics are summarized in Table~\ref{tab:results}. The standard deviation with respect to the filtered LiDAR DTM is up to \(5.5~\mathrm{m}\) for all sites, substantially smaller than the nominal BIOMASS vertical resolution of approximately \(25~\mathrm{m}\). This agreement confirms that the terrain response can be localized with sub-resolution accuracy through the forest canopy. The small bias values may partly reflect residual errors in the atmospheric-phase compensation and should therefore not be interpreted as a direct measure of DTM precision.

\begin{table}[!t]
\caption{BIOMASS DTM accuracy with respect to the filtered LiDAR DTM.}
\label{tab:results}
\centering
\begin{tabular}{lcc}
\hline
Study area & DTM bias [m] & DTM STD [m] \\
\hline
Lopè (Gabon) & -0.2 & 4.8\\
Luki (DRC) & -0.6 & 5.5 \\
Nova Xavantina (Brazil) & -0.6 & 2.6\\
Caetetus (Brazil) & -0.7 & 4.0\\
Peruaçu (Brazil) & -0.6 & 4.0\\
\hline
\end{tabular}
\end{table}
\begin{figure}[tb]
    \centering
    \includegraphics[width=0.7\linewidth]{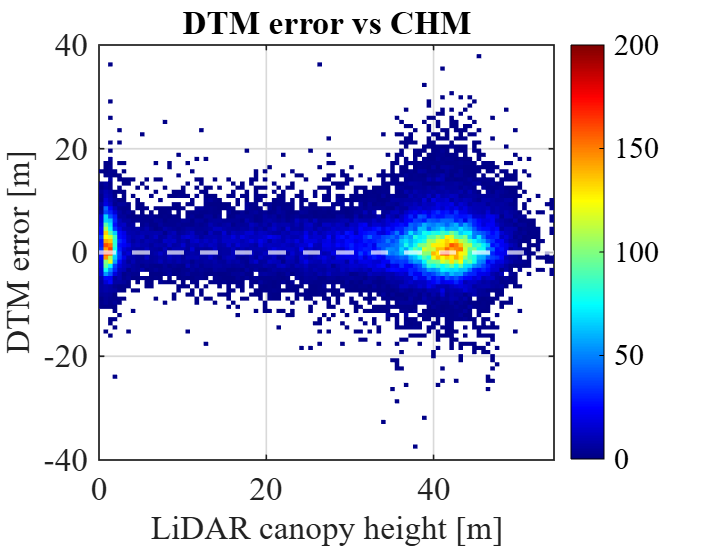}
    \caption{Distribution of DTM error as a function of the filtered LiDAR CHM for the Lopè dataset.}
    \label{fig:bias_chm}
\end{figure}

Residual discrepancies are more pronounced in areas with strong terrain slopes, as can be seen, for example, on the left side of the Lopè DTM error map. The adopted processing assumes that geometric parameters, including incidence angle and terrain slope, remain approximately constant within the \(150~\mathrm{m}\) processing window. Strong topographic variations within this window violate this assumption and can increase the DTM error. The lowest error dispersion is obtained at Nova Xavantina, which is characterized by relatively flat terrain, as shown in Fig.~\ref{fig_res_Nova_Xavantina2_dtm}.

Fig.~\ref{fig_results_slope} further analyzes the signed DTM error as a function of range slope. High positive slopes are excluded because they are masked by the validity criterion, as shown in Fig.~\ref{fig_Slope_validity}. For the remaining pixels, the error shows a negative trend with increasing range slope. This behavior may be related to a residual range co-registration offset or to another unmodeled data-related effect, and requires further investigation. Nevertheless, most of the error distribution remains concentrated within approximately \(\pm5~\mathrm{m}\), which is a notable result considering the nominal BIOMASS vertical resolution.

Finally, Fig.~\ref{fig:bias_chm} shows the DTM error for the Lopè dataset as a function of the filtered LiDAR CHM. As also shown in Fig.~\ref{fig_Lope_CHM_lidar}, most samples correspond either to bare soil or to areas with tall trees. In both cases, the DTM error is centered around zero, with no evident bias related to canopy height.

\section{Conclusion}\label{sec:conclusions}

This work demonstrated a ground-steering approach for BIOMASS tomographic data that accounts for the volumetric contribution to the interferometric phase. This contribution is particularly relevant at P-band, where the radar signal penetrates the forest canopy and interacts with scatterers distributed over a wide vertical extent. In addition, the changing observation geometry of the tomographic acquisitions produces baseline-dependent phase-center positions that must be considered for reliable ground steering.

The proposed method is composed of two steps. First, PL is applied using only interferograms between consecutive acquisitions, whose vertical wavenumbers are sufficiently small for the scattering volume to behave as an equivalent surface located at the mean height of the vertical scattering distribution. Second, terrain-locking exploits all coherent interferograms and models the ground and volume contributions as two equivalent Dirac delta functions. The phase-center height is then estimated and used to reference the complete stack to the terrain.

The resulting GS phases were evaluated through geocoded BIOMASS tomograms and LiDAR CHM reference data. The tomographic profiles were well focused after phase-linking and, following terrain-locking, correctly referenced to the terrain. A comparison with SKP-based ground steering showed a similar overall tomographic structure, while the proposed method produced lower residual defocusing and less energy below the terrain in forested areas.

The GS phases were further used to retrieve DTMs over limited areas, providing an absolute validation of the terrain reference. Residual ionospheric phase contributions were estimated from bare-soil areas and removed locally before height inversion. The BIOMASS-derived DTMs agree well with the filtered LiDAR reference data, with standard deviations between \(2.6~\mathrm{m}\) and \(5.5~\mathrm{m}\), substantially below the nominal BIOMASS vertical resolution of approximately \(25~\mathrm{m}\). These results confirm that the P-band signal retains sensitivity to the terrain beneath the forest canopy and that the terrain response can be localized with sub-resolution accuracy.

A dependence of the signed DTM error on range slope was observed, together with residual rigid range/azimuth shifts in some DTM products. These effects may be related to residual geolocation errors, ionospheric contributions, or other unmodeled data-related mechanisms and require further investigation. 

Extending DTM retrieval to large areas will require robust compensation of residual ionospheric phase contributions over extended forested regions. In contrast, BIOMASS applications, such as AGBD and forest-height retrieval, do not require the explicit separation of atmospheric and terrain phase terms; therefore, the proposed GS algorithm can therefore be applied directly at a large scale.

\section*{Acknowledgment}

The authors thank the GEO-TREES initiative for providing LiDAR reference data used in this study. BIOMASS data were provided by the European Space Agency (ESA).

\ifCLASSOPTIONcaptionsoff
  \newpage
\fi



\bibliographystyle{IEEEtran}
\bibliography{bibtex/bib/ieee-control,bibtex/bib/references}




\end{document}